\documentclass[twocolappendix, twocolumn, times]{aastex631}

\newcommand{\Mrange}{\ensuremath{\log M_{\star} \geq 9.66}}
\newcommand{\MrangeS}{\ensuremath{\log M_{\star} \geq 9.66}\ }

\newcommand{\lowmass}{\ensuremath{9.66 \leq \log M_{\star} < 10.5}}

\newcommand{\highmass}{\ensuremath{\log M_{\star} \geq 10.5}}
\newcommand{\highmassS}{\ensuremath{\log M_{\star} \geq 10.5}\ }

\newcommand{\zrange}{\ensuremath{0.1 \leq z \leq 1.0}}
\newcommand{\zrangeS}{\ensuremath{0.1 \leq z \leq 1.0}\ }

\newcommand{\zone}{\ensuremath{0.1 \leq z < 0.34}}
\newcommand{\ztwo}{\ensuremath{0.34 \leq z < 0.495}}
\newcommand{\zthree}{\ensuremath{0.495 \leq z < 0.645}}
\newcommand{\zfour}{\ensuremath{0.645 \leq z \leq 1.0}}

\newcommand{\zoneS}{\ensuremath{0.1 \leq z < 0.34}\ }

\newcommand{\zthreeS}{\ensuremath{0.495 \leq z < 0.645}\ }
\newcommand{\zfourS}{\ensuremath{0.645 \leq z \leq 1.0}\ }

\newcommand{\ms}{\ensuremath{M_{\star}}}
\newcommand{\msS}{\ensuremath{M_{\star}}\ }

\newcommand{\sersicS}{S\'ersic }
\newcommand{\angS}{\ensuremath{\text{\normalfont\AA}}\ }
\newcommand{\ang}{\ensuremath{\text{\normalfont\AA}}}

\newcommand{\logM}{\ensuremath{\log M_{\star}}}
\newcommand{\logMS}{\ensuremath{\log M_{\star} }}

\newcommand{\UGrestS}{\ensuremath{(U{-}g)_{rest}}\ }

\newcommand{\gradRate}{\ensuremath{\mathrm{mag\,dex^{-1}\,Gyr^{-1}}}}
\newcommand{\gradRateS}{\ensuremath{\mathrm{mag\,dex^{-1}\,Gyr^{-1}\ }}}

\usepackage{natbib}
\usepackage{hyperref}
\newcolumntype{P}[1]{>{\centering\arraybackslash}p{#1}}
\usepackage{hhline}
\usepackage{makecell}
\usepackage{amsmath}
\usepackage{breqn}
\usepackage{multirow}
\usepackage{ragged2e}
\usepackage{enumitem}
\usepackage[hang,flushmargin]{footmisc}
\usepackage{lipsum} 
\usepackage{afterpage}
\usepackage{xcolor}

\makeatletter
\renewcommand{\@makecaption}[2]{%
  \vskip\abovecaptionskip
  \small
  \noindent\textbf{#1.} #2\par
  \vskip\belowcaptionskip}
\makeatother

\begin{document}
\raggedbottom
\title{Tracing Quiescent Galaxy Stellar Halo Assembly in Field and Cluster Environments Through Extended Rest-frame Color Profiles}

\author[0009-0002-1526-0086]{Devin J. Williams}
\affiliation{Institute for Computational Astrophysics and Department of Astronomy \& Physics, Saint Mary's University, 923 Robie Street, Halifax, NS B3H 3C3, Canada}
\email{\textcolor{black}{Email:} devin.williams@smu.ca}

\author[0000-0003-4797-5246]{Ivana Damjanov}
\affiliation{Institute for Computational Astrophysics and Department of Astronomy \& Physics, Saint Mary's University, 923 Robie Street, Halifax, NS B3H 3C3, Canada}

\author[0000-0002-7712-7857]{Marcin Sawicki}
\affiliation{Institute for Computational Astrophysics and Department of Astronomy \& Physics, Saint Mary's University, 923 Robie Street, Halifax, NS B3H 3C3, Canada}
\affiliation{NRC Herzberg Astronomy and Astrophysics, 5071 West Saanich Road, Victoria, BC V9E 2E7, Canada}

\author[0000-0001-5079-1865]{Harrison Souchereau}
\affiliation{Department of Astronomy, Yale University, New Haven, CT 06511, USA}
\affiliation{Institute for Computational Astrophysics and Department of Astronomy \& Physics, Saint Mary's University, 923 Robie Street, Halifax, NS B3H 3C3, Canada}

\author{Lingjian Chen}
\affiliation{Institute for Computational Astrophysics and Department of Astronomy \& Physics, Saint Mary's University, 923 Robie Street, Halifax, NS B3H 3C3, Canada}

\author[0000-0001-8325-1742]{Guillaume Desprez}
\affiliation{Institute for Computational Astrophysics and Department of Astronomy \& Physics, Saint Mary's University, 923 Robie Street, Halifax, NS B3H 3C3, Canada}

\author[0009-0009-2742-7702]{Angelo George}
\affiliation{Institute for Astronomy and Astrophysics, Academia Sinica, No.1, Sec. 4, Roosevelt Rd, Taipei 106319, Taiwan}

\author[0000-0001-8221-8406]{Stephen Gwyn}
\affiliation{NRC Herzberg Astronomy and Astrophysics, 5071 West Saanich Road, Victoria, BC V9E 2E7, Canada}

\author{St\'ephane Arnouts}
\affiliation{Aix Marseille Universit\'e, CNRS, CNES, LAM, 38 rue Fr\'ed\'eric Joliot-Curie, Marseille 13388 cedex 13, France}

\author[0000-0002-8053-8040]{Marianna Annunziatella}
\affiliation{INAF -- Istituto di Astrofisica Spaziale e Fisica Cosmica, Via Alfonso Corti 12, I-20133 Milano, Italy}

\author[0000-0001-9002-3502]{Danilo Marchesini}
\affiliation{Department of Physics and Astronomy, Tufts University, 574 Boston Avenue, Medford, MA 02155, USA}

\author[0000-0002-1917-1200]{Anna Sajina}
\affiliation{Department of Physics and Astronomy, Tufts University, 574 Boston Avenue, Medford, MA 02155, USA}

\begin{abstract}
Galaxy stellar haloes preserve signatures of the external processes driving galaxy stellar mass growth and morphological evolution. Radial rest-frame color measurements trace variations in stellar population properties that arise from different merger histories and environmental processes. We investigate extended $(U-g)_{rest}$ color profile evolution over $0.1\leq z\leq1.0$ using a mass-complete CLAUDS+HSC-SSP sample of 90,572 quiescent galaxies (QGs) with $\log M_{\star}\geq9.66$. We measure integrated colors and radial gradients within inner galaxy ($R<2R_e$) and stellar halo ($2{-}10R_e$) regions. We isolate environmental effects by comparing cluster QGs with $M_{\star}+z$-matched field samples. Cluster QGs are redder than field QGs at all radii, and cluster-field color offsets increase over time, particularly at lower $M_{\star}$. Unlike inner region gradients, stellar halo color gradients exhibit strong stellar mass, redshift, and environmental dependencies. High-mass QGs ($\log M_{\star}\geq10.5$) show reduced reddening (i.e., increases in $(U-g)_{rest}$ over time) toward larger radii and increasingly negative stellar halo color gradients with time, consistent with minor-merger-driven assembly through accretion of younger and/or lower-metallicity stars and potentially merger-induced star formation. Conversely, low-mass cluster QGs redden more in their outskirts than in their inner regions and develop more positive stellar halo color gradients over time, consistent with environmentally driven outside-in stellar stripping and/or star formation suppression. These interpretations agree with simulation predictions for different merger histories and stellar age and metallicity gradient constraints from simple stellar population modeling. Using an unprecedentedly large sample of QGs with extended stellar halo color measurements, we demonstrate that environmental influences on stellar halo assembly depend strongly on host galaxy $M_{\star}$.
\end{abstract}

\section{Introduction}\label{main-sec:intro}

Galaxy stellar mass growth, morphological evolution, and changes in stellar population properties over cosmic time are governed by internal (secular) processes and external (environment-driven) interactions \citep{Hickson1997_nature, Cook2010-2phase, Lucia2019_nature, Shi2024_nature}. Growth through in situ star formation depends on gas availability and conditions for its cooling, collapse, and fragmentation, which can be internally regulated by feedback from active galactic nuclei (AGN) and supernovae (e.g., \citealt{Bergin2007-AA, McKee2007-AA, Fabian2012_AA}). Following quenching, galaxies continue to evolve through passive stellar aging and secular dynamical processes (e.g., disk heating, bar-driven redistribution of stars, and bulge growth), gradually altering their colors, sizes, and morphologies (e.g., \citealt{Kormendy1993-bulge, Franx2000-passiveEVO, Merrifield2001-diskheat, Kormendy2004, Geron2024-bar}). Interactions with other galaxies or the surrounding intergalactic medium (IGM) can substantially alter galaxy structure and stellar content through the accretion, removal, or redistribution of stellar material, while also replenishing or depleting gas available for in situ star formation (e.g., \citealt{White1991, Boylan-Kolchin-mergers, Bell-drymergers, Blanton2009}).

At $z\lesssim 1$, cluster galaxy populations exhibit higher quiescent fractions, redder colors, and more early-type galaxy (ETG) morphologies than their field counterparts (e.g., \citealt{Dressler1984, Dokkum-2001-PB, vanderwel_2010, Rodriguez2024}), partly reflecting environmental effects on galaxy assembly and quenching. In clusters, galaxies share a gravitational potential and interact with the hot, dense intracluster medium (ICM; see \citealt{Kravtsov2012_AA_ICM_clusters} and references therein). Hydrodynamical interactions with the ICM can suppress star formation without directly disturbing existing stellar populations by removing cold gas via ram-pressure stripping (RPS; e.g., \citealt{Abadi-RPS, Boselli2006, Boselli-RPS}) or restricting fresh gas accretion \citep{Peng2015_strangulation, Trussler2020}. Gravitational interactions with neighboring galaxies and the cluster potential can instead remove loosely bound stars and gas from galaxy outskirts through tidal stripping and repeated high-speed encounters (fly-bys; \citealt{Moore1996, Moore-1998-harassment, Gnedin2003, Read2006}). Low-mass satellite galaxies are particularly susceptible to environmental stripping given their shallower gravitational potentials. The preferential removal of stars from cluster galaxy outskirts contributes to diffuse intracluster light (ICL; \citealt{Contini2018_ICLsim, Contini2021_ICL_AA, Golden-Marx2023, Golden-Marx2025}) and alters the radial distributions of stellar population properties.

Galaxy mergers drive stellar mass growth and morphological evolution. The nature and extent of these changes depend on the progenitors' mass ratio and gas content. Major mergers contribute substantial stellar mass and often induce significant structural transformations, producing remnants with dispersion-dominated elliptical or irregular morphologies. Minor mergers generally induce subtler morphological changes and preferentially deposit accreted stars into the outskirts of the more massive galaxy \citep{Lambas(2012), Hilz2013, Ownsworth(2014), Jackson(2022)}. Gas-rich (wet) mergers can trigger episodes of star formation and AGN activity, whereas gas-poor (dry) mergers primarily add stellar mass without increasing the cold gas supply \citep{Nipoti2009, Trujillo(2011), Ellison2013, Ellison2020, Ellison2025_merger_SFR}. Observations of massive ($\log M_{\star}\geq11$) quiescent galaxies (QGs) and ETGs at $0<z<2$ suggest that dry major mergers dominate their stellar mass assembly, particularly toward $z\sim2$ (e.g., \citealt{Bell-drymergers, vanDokkum(2010), Bernardi2011}). However, the rapid size growth observed in QGs since $z\sim1{-}2$ (e.g., \citealt{Daddi2005-sizeevo, Trujillo2012, vanderWel(2014), Damjanov2019, Angelo2024}) has been attributed to an increasing contribution from dry minor mergers, which produce greater size growth relative to stellar mass growth than major mergers ($R_e\propto M^{2{-}2.5}$; \citealt{Bezanson(2009), Naab(2009)}). The relative contributions of different merger types to galaxy assembly and how they evolve with redshift remain open questions.

Galaxy outskirts are sensitive probes of externally driven galaxy evolution. Cosmological simulations predict that galaxy stellar haloes, the extended distributions of stars surrounding the main bodies of galaxies, form largely through successive accretion events, with the relative contribution of ex situ stars increasing toward larger radii \citep{Cooper2010, Cooper2013, Cook(2016), Rodriguez(2016), Cannarozzo2023}. Deep imaging of galaxy stellar haloes has revealed evidence of past gravitational interactions in the form of low surface brightness (LSB) tidal features (e.g., tails, streams, and shells; \citealt{Bell1995-shellstream, Delgado2008-shellstream, Delgado2015-shellstream, Desmons2026}). Extended stellar halo emission is commonly studied using galaxy surface brightness ($\mu$) profiles, which trace the radial distribution of stellar light from galaxy centers to their faint outskirts (e.g., \citealt{Tal(2011), Dsouza2014, Buitrago(2017), Wang2019-profiles, Gilhuly(2022)}). Galaxy simulations demonstrate that these $\mu$ profiles encode signatures of stellar accretion, in situ star formation, and environmental stripping and quenching, making them valuable probes of the physical processes driving stellar halo assembly (e.g., \citealt{Mastropietro2005, Hopkins2010-sizemass, Hilz2013, Cook(2016), Pfeffer2022}). While detailed observations of individual stellar haloes provide insights into specific galaxy assembly histories (e.g., \citealt{Iodice2016, Iodice2017, Iodice2020-exsitu, Spavone2017, Spavone2020, Spavone(2021), Spavone2022}), large statistical samples are needed to establish population-level trends in stellar halo assembly and distinguish environmental effects from those associated with galaxy properties and cosmic evolution \citep{Huang(2018), Devin_P1, Devin_P2}.

Galaxy color profiles provide complementary constraints on assembly histories by probing radial variations in stellar population properties. Bluer colors generally reflect younger stellar ages and/or lower metallicities, although their interpretation is complicated by dust attenuation and the age--metallicity degeneracy \citep{Silva1994_degen, Worthey1999_degen, Strateva2001-colors}. Cosmological simulations demonstrate how color and stellar population property gradients can constrain merger histories and distinguish accretion-driven growth from in situ star formation \citep{Hirschmann(2015), Belli(2018), Monachesi2019, Cannarozzo2023}. For example, negative color gradients (i.e., bluer outskirts) in QGs may arise from minor-merger accretion of younger and/or lower-metallicity stars or from sustained or rejuvenated star formation at large radii. Major mergers are instead expected to flatten pre-existing color and stellar population property gradients via efficient mixing of progenitor stellar populations \citep{LaBarbera2005_colorgrad, Lambas(2012), Suess2020_colorgrad, Cheng2024, Clausen2025_colorgrad}. Beyond merger-driven evolution, color gradients can also trace environmental quenching. Outside-in suppression of star formation can preferentially redden galaxy outskirts and drive color gradients toward more positive values (e.g., \citealt{Cramer2024}). Observations across a broad redshift range generally reveal small negative color gradients in the inner regions of QGs ($R\lesssim2R_e$), although their reported dependencies on stellar mass, environment, and redshift vary \citep{Saglia2000, Barbera2010_colorgrad_inner, Jiang2011, Marian2018, Miller2023, Martorano2026}.

While both observations and theory have mapped out the key physical mechanisms at play, the relative contributions of these processes to the stellar mass and morphological evolution of cluster galaxies remain an active area of research. High velocity dispersions in clusters, particularly in central regions, are thought to suppress mergers between cluster members \citep{Omori2023, Sureshkumar2024, Yoon2024}. Observations at $z\lesssim0.15$ have identified merger activity in clusters through tidal features and close companions \citep{Iodice2017, Ribeiro2023_cluster_mergers, Edwards2024_cluster_mergers, Kim2024_cluster_mergers}. Studies at $0.75<z<1.2$ also suggest that dry mergers preferentially occur in high-density environments (e.g., \citealt{Lin2010}). Accelerated size growth in cluster ETGs has been attributed to enhanced minor-merger accretion \citep{Noordeh2021, Afanasiev2023}, although other studies find no environmental dependence on size evolution (e.g., \citealt{Matharu2020_cluster_QG_sizes, Figueira2024_cluster_QG_sizes, angelo_p2_final}). While environmental quenching is well established at lower redshifts (e.g., \citealt{Peng-2010, Wetzel2012, Wang2022}), less is known about the relative contributions of specific environmental processes to galaxy assembly and how they evolve with redshift \citep{Taylor2023, Hasan2023, Cramer2024}. To investigate environmental effects on stellar halo assembly, we focus on QGs, which dominate cluster galaxy populations at $z\leq1$ \citep{Vulcani2011_clusterSMF, Annunziatella2014_clusterSMF, van_der_Burg2020_clusterSMF} and can be reliably identified as cluster members using photometric redshifts and red sequence selection \citep{Gladders2000, Gladders2005, redmapper_2014}.

Large statistical studies of extended galaxy color profiles and stellar halo color evolution are limited by the challenges of measuring LSB emission. Such studies require deep imaging over large areas to measure faint galaxy outskirts for statistically significant samples. Using such imaging, we previously investigated galaxy stellar halo assembly through the evolution of extended rest-frame $g$-band surface brightness profiles \citep{Devin_P1, Devin_P2}, identifying strong stellar mass and environmental dependencies in QG stellar halo growth. In the present work, we build on these studies by investigating the processes driving QG stellar halo assembly through extended color profile evolution over \zrange. We use deep multiband imaging from the CFHT Large Area U-band Deep Survey (CLAUDS, \citealt{Sawicki(2019)}) and the Hyper Suprime-Cam Subaru Strategic Program (HSC-SSP, \citealt{Aihara(2018)-survey, Aihara(2022)}) for a mass-complete sample (\Mrange) of 88,441 field and 2,131 cluster QGs (Section \ref{main-sec:data}). We extract rest-frame $U{-}g$ color profiles extending to $10R_e$ and construct median profiles across stellar mass and redshift bins (Section \ref{main-sec:methods}). We quantify the evolution of integrated colors and radial color gradients within inner galaxy and stellar halo regions and their dependence on stellar mass, redshift, and environment (Section \ref{main-sec:results}). We compare our measurements with predictions of stellar halo color gradient evolution from cosmological simulations of galaxies with different merger histories to investigate which merger types dominate QG stellar halo assembly. We also use simple stellar population (SSP) models to identify combinations of stellar age and metallicity gradients that reproduce observed color gradients across QG subsamples (Section \ref{main-sec:discussion}). We summarize our main conclusions in Section \ref{main-sec:conclusions}. Throughout this work, we adopt AB magnitudes and a $\Lambda$CDM cosmological model with $\Omega_M$ = 0.3, $\Omega_{\Lambda}$ = 0.7, and $H_0$ = 70 km s$^{-1}$Mpc$^{-1}$.

\section{Datasets and Galaxy Sample}\label{main-sec:data}
\subsection{Photometric Data and Galaxy Catalogs}\label{sec:data_catalogues}
We use the combined datasets and photometric catalogues of the CLAUDS and HSC-SSP surveys. HSC-SSP $grizy$-band images ($\sim 4000{-}10000\ang$) are drawn from the Deep and UltraDeep layers of the third Public Data Release (PDR3), which span four widely separated extragalactic fields (XMM-LSS, E-COSMOS, ELAIS-N1, and DEEP2-3), helping alleviate the effect of cosmic variance \citep{Driver-cosmic-var}. Images were processed using the HSC-SSP pipeline's \citep{Bosch(2018)} global sky subtraction procedure, which better preserves faint emission in galaxy outskirts \citep{Aihara2019-PDR2, Aihara(2022)}. The CLAUDS survey provides observations taken with two ultraviolet (UV) broadband filters ($u$ and $u^*$, $\sim 3000{-}4100\ang$) over the same Deep and UltraDeep fields as HSC-SSP. Throughout this text, we use ``$U$-band" to refer to both (or either) of the $u$ and $u^*$ MegaCam filters (as described in \citealt{Sawicki(2019)}). The additional UV data from CLAUDS improves the star-forming galaxy (SFG)/QG classification and accuracy of galaxy photometric redshift ($z_{phot}$) measurements out to $z\sim0.75$ \citep{Sawicki(2019), Desprez2023}, and enables the extraction of galaxy rest-frame $U{-}g$ color profiles (Section \ref{sec:methods_single_colorprof}) at $z\leq 0.35$. 

We select galaxies for our sample from the CLAUDS+HSC-SSP photometric catalogs of \citealt{Desprez2023} (\texttt{hscPipe}/\texttt{Phosphoros} versions), which cover a combined $\sim$18 deg$^2$ over the four Deep+UltraDeep fields. Additional data used in the construction of these catalogs include VIRCAM near-IR wavelength coverage ($Y$, $J$, $H$, and $K_s$ bands) from the VIDEO \citep{Jarvis2013-VIDEO} and UltraVISTA surveys \citep{UltraVISTA}, and IRAC 3.6$\mu$m and 4.5$\mu$m data from the SHIRAZ Survey \citep{spitzer_mass_data}. Galaxy magnitudes in the catalogs are derived from Galactic extinction-corrected \texttt{hscPipe cmodel} fluxes, and $z_{phot}$ are computed via spectral energy distribution (SED) fitting using \texttt{Phosphoros} \citep{phosphoros}. Average errors on $z_{phot}$ at $m_i \leq 25$ are $\sigma_{(1+z)} \sim 0.04$, with poorer precision and larger outlier fractions ($\eta$) measured at fainter magnitudes ($\sigma \sim 0.03$ at $m_i \leq 22.5$ and $\sim 0.09$ at $m_i \leq 26$; $\eta$ increases from $\sim 4\%$ to $\sim 29\%$; \citealt{Desprez2023}). 

We adopt the updated stellar mass (\ms) estimates for CLAUDS+HSC-SSP galaxies from \cite{LJ_PHD}, derived using \texttt{LePhare} \citep{LEPHARE_1_1999, LEPHARE_2_2006} SED fitting. The authors combine $Ugrizy$ photometry with VISTA $JHKs$ data in the XMM-LSS field and IRAC Ch1 and Ch2 data in the remaining fields. The additional IR data provide tighter constraints on stellar masses by better tracing the older stellar populations that dominate the \msS budget in galaxies, while also constraining the long-wavelength dust emission associated with star formation (e.g., \citealt{Zibetti2009, Wen2013, Kouroumpatzakis2023}). During these \texttt{LePhare} runs, redshifts are fixed to the $z_{phot}$ values from \cite{Desprez2023}. Galaxy models are constructed from SED templates of \cite{Bruzual-stellar-pop} assuming a \cite{Chabrier2003} initial mass function (IMF) and exponentially decaying star formation histories (SFHs; $\mathrm{SFR}\propto e^{-t/\tau}$ with $\tau = 0.01{-}3$ Gyr), and dust extinction is modeled using a range of attenuation laws following the approach of \cite{Moutard(2016)}. Typical uncertainties $(\sigma)$ on individual \msS values, characterized by the 68\% range of the \msS probability distributions, are $\sim0.11$ dex across the full \ms- and $z$-range of our sample.

\subsection{Sample Selection and Quiescent Classification}\label{sec:data_quality_cuts_QG_selection}
We use the same galaxy sample introduced in \cite{Devin_P2}, briefly summarizing the relevant selection criteria here. Quality cuts on CLAUDS+HSC-SSP catalog parameters (Section 2.2 in \citealt{Devin_P2}) are applied to exclude misclassified point sources and galaxies with unreliable photometric measurements due to failed \texttt{cmodel} magnitudes or image defects (e.g., bright star masks or satellite trails). Approximately $5\%$ of galaxies passing these cuts are further excluded due to failed light profile extractions (e.g., due to image artifacts or masking issues) or unreliable profile measurements in either the rest-frame $U-$ or $ g-$band. 

We restrict our sample to galaxies with $m_i \leq 25$ AB due to increasing $z_{phot}$ uncertainties at fainter magnitudes. We adopt a stellar mass limit of \MrangeS based on the redshift-dependent \msS completeness limit of the CLAUDS+HSC-SSP datasets \citep{LJ_PHD}, derived using the method of \cite{Pozzetti2010}. Our final sample spans \zrange, excluding lower redshifts due to large relative $z_{phot}$ uncertainties and higher redshifts to ensure rest-frame $g$-band coverage for all galaxies (Section \ref{sec:methods_single_colorprof}).

Selection of QGs in the CLAUDS+HSC-SSP catalogs is based on a modified $NUVrK$ color-color diagram selection \citep{Arnouts(2013), Moutard(2018), Moutard(2020)}, described in detail in \cite{LJ_PHD} and \cite{LJ_prep}. In this method, any dependence on stellar mass (\ms) and redshift ($z$) in selecting QGs is accounted for by computing an optimal separation boundary parametrized as

\begin{equation}
\begin{split}
    NUV-r &> (c_{1}z + c_{2}\log M_{\star} + c_{3})[(r-K) + c_{4}] \\
    NUV-r &> c_{5}.
\end{split}
\label{eq:NUVRK}
\end{equation}

The constants ($c_{1}{-}c_{5}$) in Eq. \ref{eq:NUVRK} are determined empirically by calibrating with the COSMOS2020 catalog from \cite{COSMOS2020_2022}, where galaxies with $\log$sSFR $<-11$ were taken to be quiescent. Equation \ref{eq:NUVRK} is optimized to reduce contamination from SFGs while increasing completeness in the QG sample \citep{angelo_p2_final, LJ_PHD}.

In summary, our mass-complete sample comprises 90,572 QGs of \MrangeS at \zrangeS across the four Deep+UltraDeep fields. Section \ref{sec:data_final_sample_selection} describes the separation into cluster and field samples and further subdivisions by stellar mass and redshift.

\subsection{Cluster and Field Galaxy Subsamples}\label{sec:data_final_sample_selection}
Cluster member galaxies are identified through an initial selection based on proximity to spectroscopically confirmed cluster centers in projected position and redshift space, followed by refinement with the red sequence method (e.g., \citealt{Gladders2000, Gladders2005, redmapper_2014, Oguri2014}). Section 2.3 in \cite{Devin_P2} provides full details of the cluster member-finding algorithm we employ. To account for $z_{phot}$ uncertainties when assigning cluster membership, the algorithm is run on 100 realizations of galaxy $z_{phot}$ drawn from their probability distribution functions (PDFs), which yields a membership probability ($P_M$) for each galaxy. We restrict our final sample of cluster galaxies to those with $P_M\geq0.5$ to reduce contamination from redshift interlopers, similar to previous studies (e.g., \citealt{George2011_clustercode, Rozo2015_clustercode, Sohn2021_hectomap_all, angelo_p2_final}).

To further reduce contamination in the cluster sample from field interlopers, we restrict cluster galaxies to projected separations within 2$R_{200}$ of their host cluster and within $1 \sigma$ of their cluster's fitted red sequence in a rest-frame color-magnitude diagram $(U{-}g$ vs. $m_i)$. We also exclude brightest cluster galaxies (BCGs) from our sample as their unique properties and assembly histories are expected to be different from the general cluster member galaxy population studied in this work. Our final cluster sample comprises 48 galaxy clusters with 2,131 QG members. Our field galaxy sample comprises all QGs that pass the catalog quality cuts (Section \ref{sec:data_quality_cuts_QG_selection}), satisfy \MrangeS and \zrange, and were not selected in any iteration of the cluster member-finding algorithm (i.e., field galaxies require $P_M=0$). In total, our field galaxy sample contains 88,441 QGs.

To study color profile and stellar halo evolution across galaxy subpopulations, we divide our cluster and field QG samples into stellar mass and redshift bins (Table \ref{table:MZ_table}). Our four redshift bins are defined to contain equal numbers of galaxy clusters (12 each). We separate galaxies into low-mass (\lowmass) and high-mass (\highmass) subsamples based on the pivot mass ($\log (M_p/M_{\odot}) \sim 10.5 \pm 0.3$) of observed galaxy size–stellar mass relations (e.g., \citealt{Lange-pivot, Mowla-pivot, Kawin2021, Damjanov2022-pivot-PB, Angelo2024}). This pivot mass marks a transition to a steeper size–stellar mass relation slope at higher masses, attributed to increased merger-driven accretion based on predicted ex situ stellar mass fractions in cosmological simulations (e.g., \citealt{Rodriguez(2016), Tacchella2019, Davison2020, Husko2023}). Varying the cutoff between low- and high-mass galaxies within the $1 \sigma$ confidence interval of the pivot mass does not affect our overall trends or conclusions.

In summary, our final CLAUDS+HSC-SSP sample comprises 88,441 field QGs and 2,131 cluster QGs. Table \ref{table:MZ_table} provides the number of galaxies in each stellar mass and redshift subsample.

\begin{deluxetable}{lcc}
\tablenum{1}
\tablecaption{Number of field and cluster QGs in each \msS and $z$ bin combination (i.e., subsample).}
\label{table:MZ_table}
\tablehead{
  \colhead{Redshift Bins} & \colhead{Cluster QGs} & \colhead{Field QGs}}
\startdata
\multicolumn{3}{c}{\textbf{Low-Mass Galaxies (\lowmass)}} \\
\zone   & 163 & 4372 \\
\ztwo   & 467 & 8698 \\
\zthree   & 229 & 6996 \\
\zfour   & 149 & 18972 \\
\textbf{Total:} & \textbf{1008} & \textbf{39038} \\
\hline
\multicolumn{3}{c}{\textbf{High-Mass Galaxies (\highmass)}} \\
\zone   & 171 & 3451 \\
\ztwo   & 519 & 10006 \\
\zthree   & 156 & 6698 \\
\zfour   & 277 & 29248 \\
\textbf{Total:} & \textbf{1123} & \textbf{49403} \\
\enddata
\end{deluxetable}

\section{Methods for Extracting and Analyzing Galaxy Color Profiles}\label{main-sec:methods}

In this section, we describe our procedures for applying image corrections and extracting individual galaxy $\mu$ profiles (Section \ref{sec:methods_image_corrections_galprime}). In Section \ref{sec:methods_single_colorprof}, we outline our methodology for deriving rest-frame $U$- and $g$-band light profiles ($\mu_U$ and $\mu_g$) and constructing $(U{-}g)_{rest}$ color profiles across our redshift bins (Table \ref{table:MZ_table}). Finally, we describe our methods for quantifying and comparing median color profile evolution between cluster QGs and stellar mass- and redshift-matched field QGs (Sections \ref{sec:methods_median_colorprof} and \ref{sec:methods_MZmatch}).

\subsection{Image Corrections and Light Profile Extractions}\label{sec:methods_image_corrections_galprime}
In this work, we implement image corrections and extract galaxy light profiles using \texttt{GalPRIME} \citep{new-harrison}, a parallelized Python suite for automated galaxy image analysis and nonparametric light profile extractions. As galaxy outskirts are characterized by low $\mu$, accurate measurements require correcting for light contamination from foreground and background sources as well as residual background emission following sky-subtraction \citep{Szomoru2012, Trujillo2016, Gilhuly(2022)}. To address this, we correct galaxy images by applying the source masking and 2D background subtraction procedures implemented in \texttt{GalPRIME} prior to profile extraction. We further correct for filter-dependent point spread function (PSF) effects using a forward-modeling procedure, which corrects for the suppression of central $\mu$ levels and the redistribution of galaxy light toward larger radii \citep{Trujillo-PSF-2001, Dejong2008, Borlaff2017}. Detailed descriptions of these three procedures are provided in \cite{Devin_P1} and \cite{new-harrison}.

\begin{figure*}[ht]
\centering
\includegraphics[width=0.85\textwidth]{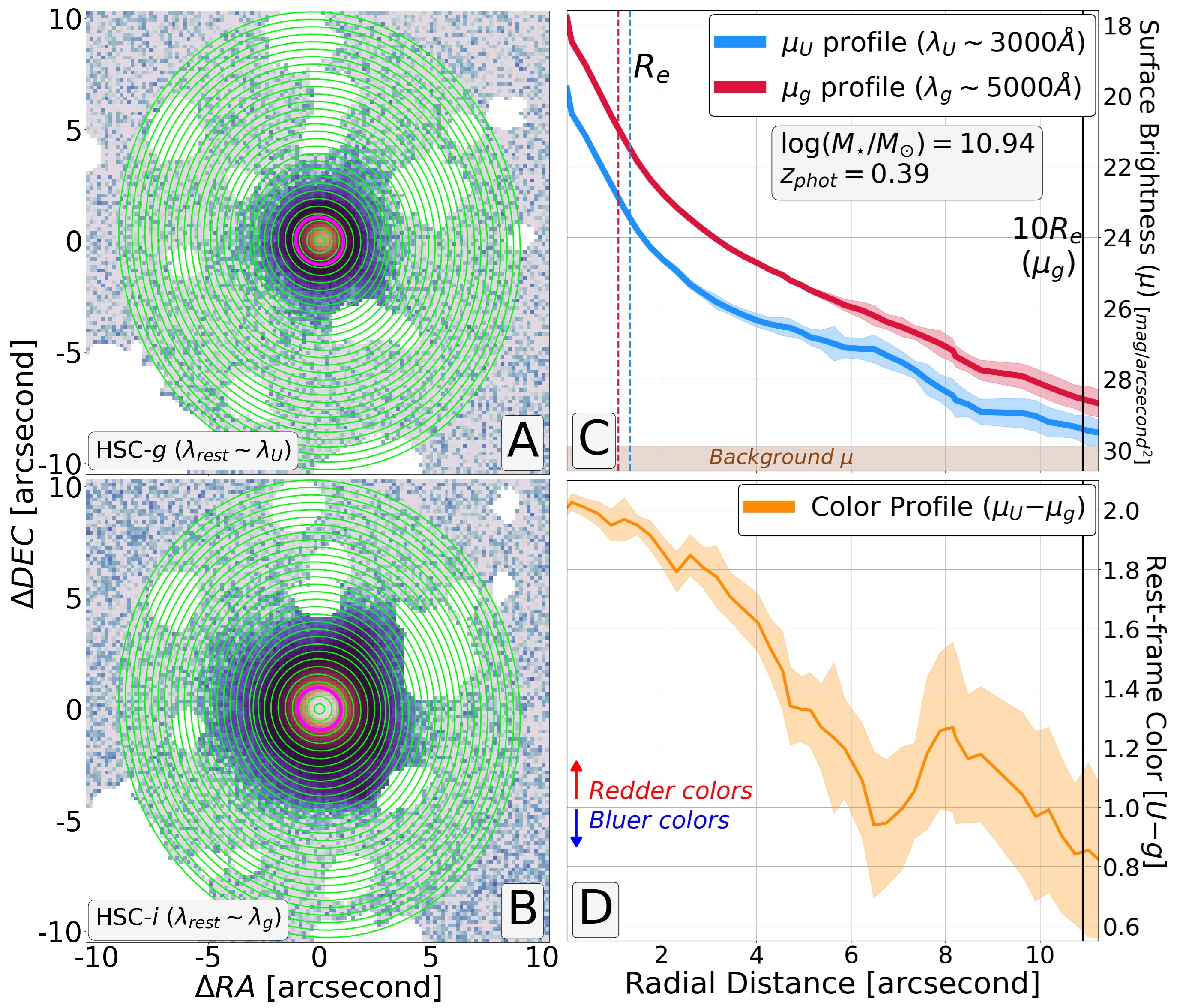}
\caption{Demonstration of \texttt{GalPRIME}'s isophotal-fitting methodology and the extracted rest-frame surface brightness ($\mu$) and color profiles for a $z_{phot}\sim 0.39$ CLAUDS+HSC-SSP galaxy. Panels A-B: Masked (white regions), PSF-corrected, and background-subtracted HSC-$g$ and HSC-$i$ images (rest-frame $U$- and $g$-band wavelengths, $\lambda_{rest} \sim 3000$\angS and $5000$\ang) with fitted isophotes (green) and effective radius ($R_e$; pink). The number of isophotes shown has been reduced for visual clarity, but in practice, isophotes are more finely spaced. Panel C: Rest-frame $U$- and $g$-band light profiles ($\mu_U$, $\mu_g$), with shaded $\pm1\sigma$ uncertainties. Vertical lines mark $R_{e,U}$ (blue), $R_{e,g}$ (red), and the profile limit of $10R_{e,g}$ (black). Panel D: Rest-frame $U{-}g$ color profile derived from $\mu_U{-}\mu_g$.
\label{fig:METHODS_single_galaxy}}
\end{figure*}

Galaxy $\mu$ profiles are extracted from the corrected images using \texttt{GalPRIME}'s implementation of elliptical isophote analysis \citep{Jedrzejewski(1987)}, illustrated in Figure \ref{fig:METHODS_single_galaxy} for a single QG from our sample. Unlike conventional \sersicS model fitting, \texttt{GalPRIME} measures radial light distributions non-parametrically through consecutive isophotal fits (green ellipses in panels A-B), allowing their geometric properties such as ellipticity and position angle to vary with radius. This flexibility enables measurements of complex radial light distributions without imposing a fixed analytical form, recovering faint structural and color variations far into galaxy outskirts (e.g., $R\sim 10R_e$, Fig. \ref{fig:METHODS_single_galaxy}). The resulting 1D light profiles (red and blue in panel C) contain azimuthally-averaged $\mu$ values that increase the signal-to-noise ratio (SNR) in the faint outskirts of galaxies. 

Extracted $\mu$ values in profiles (AB magnitudes/arcsecond$^2$) are corrected for cosmological surface brightness dimming ($\mu\propto (1+z)^{-3}$ when using AB magnitudes; \citealt{Whitney2020}). We use absolute solar magnitudes in $grizy$ bands obtained from \cite{sun-filters} to convert $\mu$ values into $L_{\odot}/$pc$^2$ units. Typical uncertainties on individual $\mu$ values (shaded regions in panel C) range from $\sim 0.05$ mag/arcsec$^{2}$ in inner regions ($\leq 1R_e$) to $\sim 1$ mag/arcsec$^{2}$ in the outermost regions of profiles ($\geq10R_e$). We also convert the major axis profiles produced by \texttt{GalPRIME} into circularized profiles via $R=\sqrt{ab}$, where $a$ and $b$ represent the semi-major and semi-minor axes, respectively \citep{Graham(2005)}. 

The source masking, 2D background subtraction, and PSF correction procedures have each been tested and optimized on both simulated data and HSC-SSP observations \citep{Devin_P1, Devin_P2, new-harrison}. In particular, simulation-based tests of our profile extraction procedure in dense environments confirm we can reliably recover faint $\mu$ levels out to $10R_e$ in cluster galaxies, demonstrating adequate removal of excess emission in their outskirts due to ICL.

\subsection{Individual Galaxy Rest-frame \texorpdfstring{$U{-}g$}{U-g} Color Profiles}\label{sec:methods_single_colorprof}
In this work, we trace the \UGrestS color profiles of QGs (orange profile in panel D of Figure \ref{fig:METHODS_single_galaxy}) across our full redshift range (\zrange). We select these wavelength ranges because they probe emission from different stellar populations. Rest-frame $U$-band emission is particularly sensitive to younger, hotter, and more massive stars and thus to recent star formation, whereas rest-frame $g$-band emission more closely traces the older, lower-mass stellar populations that constitute the bulk of a galaxy's stellar mass \citep{Bruzual-stellar-pop, Spavone2017, Spavone(2021), Huang(2018), Gilhuly(2022)}.

We measure galaxy \UGrestS profiles by subtracting their rest-frame $g$-band surface brightness profiles ($\mu_g$) from their rest-frame $U$-band profiles ($\mu_U$, panel C in Figure \ref{fig:METHODS_single_galaxy}). As in our previous work \citep{Devin_P1, Devin_P2}, we obtain galaxy rest-frame $\mu$ profiles by extracting profiles from images in different $Ugrizy$ filters depending on a galaxy's redshift ($z$) to shift observed wavelengths ($\lambda_{obs}$) into a desired rest-frame wavelength range ($\lambda_{rest}$) following $\lambda_{rest}$ = $\lambda_{obs}\cdot (1+z)^{-1}$. For each galaxy, we select the observed-frame filters with effective wavelengths closest to rest-frame $3000$\angS and $5000$\angS to extract the rest-frame $U$- and $g$-band profiles, respectively. For example, at $z=0.55$, the HSC $g$- and $i$-band images trace rest-frame $U-$ ($\sim2600{-}3500$\ang) and $g-$band ($\sim4450{-}5500$\ang) emission, respectively. 

Although the selected filters closely match the target rest-frame wavelengths, differences in filter bandpasses require a $K$ correction (e.g., \citealt{Hogg(2002), kcorrect_package, huertas_kcorr, Chilingarian2010-kcorrect}). We calculate galaxy-specific $K$ corrections for the two selected filters using the \texttt{kcorrect} Python package and SEDs fitted to integrated galaxy photometry. These corrections are applied uniformly across the corresponding $\mu_U$ and $\mu_g$ profiles before subtracting them to obtain rest-frame $U{-}g$ color profiles. Hereafter, we use the term ``reddening'' to describe an increase in \UGrestS color over time, irrespective of its physical origin.

\subsection{Analyzing Median Color Profile Evolution}\label{sec:methods_median_colorprof}
\begin{figure}[ht]
\centering
\includegraphics[width=0.47\textwidth]{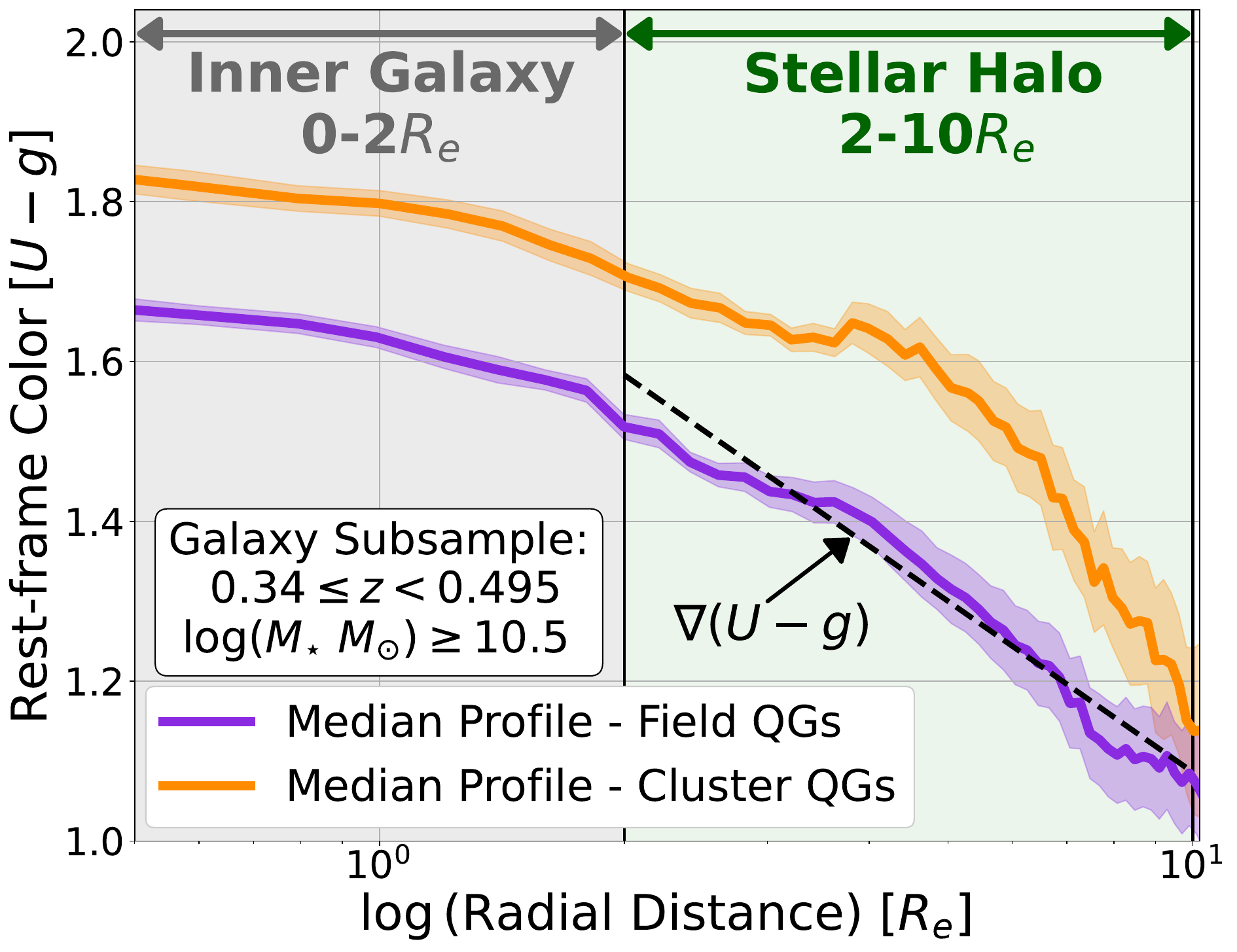}
\caption{Median \UGrestS profiles and 1$\sigma$ uncertainties for field and cluster QGs of \highmassS at \ztwo. Shaded green and grey regions highlight our defined stellar halo ($2{-}10R_e$) and inner galaxy ($0{-}2R_e$) regions. We measure logarithmic color gradients ($\nabla(U{-}g)$, Eq. \ref{eq:colorgrad}) as the slope of a linear fit to the color profile data within a particular radial interval (black dashed line).
\label{fig:METHODS_median_profile}}
\end{figure}

We aim to investigate the stellar halo color evolution in cluster and field QG populations. To do so, we divide our sample into bins of stellar mass, redshift, and environment (Table \ref{table:MZ_table}) and construct median \UGrestS color profiles for each subsample. Figure \ref{fig:METHODS_median_profile} illustrates this approach by comparing the median profiles of field (purple) and cluster QGs (orange) in one of our subsamples (\highmassS and \ztwo). We estimate $1\sigma$ uncertainties on the median profiles using a Monte Carlo resampling procedure that incorporates the $\mu$ uncertainties of individual galaxies (described in Section 3.3 of \citealt{Devin_P2}). As in our previous studies \citep{Devin_P1, Devin_P2}, we limit our analysis of median \UGrestS profiles to $R \leq 10R_e$ for all subsamples. This limit ensures robust detections of extended stellar halo light, with both $\mu_U$ and $\mu_g$ profiles (Section \ref{sec:methods_single_colorprof}) remaining more than $2\sigma$ brighter than the average background $\mu$ level (with larger offsets in lower-mass subsamples).

To maintain consistency with our previous work on galaxy stellar haloes \citep{Devin_P1, Devin_P2}, we define the stellar halo region in galaxies to span $2{-}10 R_e$ (green region in Figure \ref{fig:METHODS_median_profile}). This stellar halo definition (i.e., $R\geq 2R_e$) is motivated by previous theoretical studies of simulated galaxy stellar haloes (e.g., \citealt{Pillepich2014, Hirschmann(2015), Cook(2016), Merritt2020}). For thoroughness, in Appendix \ref{appendixA} we demonstrate that our main conclusions remain unchanged when restricting the stellar halo region to larger galactocentric radii ($4{-}10R_e$). We refer to the region within $2R_e$ as simply the \emph{inner galaxy} (grey shaded region in Figure \ref{fig:METHODS_median_profile}). Depending on the galaxy, this inner galaxy region may encompass multiple morphological components, including bars, bulges, quiescent disks, and inner stellar haloes (e.g., \citealt{Conselice2014-AA, Chan2021, Zhu2022, Cui2024}).

We measure logarithmic color gradients defined as
\begin{equation}
    \nabla (U{-}g) = \frac{d(U{-}g)_{rest}}{d \log(R/R_e)}, 
    \label{eq:colorgrad}
\end{equation}
calculated as the slope of a linear fit (using \texttt{SciPy}'s \texttt{curve_fit} function) to the profile data points within a particular radial region (e.g., over $R=2{-}10R_e$), similar to previous color profile studies (e.g., \citealt{Krick2007, Barbera2009, Gonzalez-Perez2011, Marian2018, Liao2023}). The effective radius ($R_e$) values used in these calculations are median circularized radii for a given QG subsample, based on individual galaxy $R_e$ calculated from circularized $\mu_g$ profiles via the curve-of-growth procedure \citep{Devin_P1}.

Within a given radial range, changes in color gradients do not reveal whether the evolution is driven by colors changing more near the inner radii, the outer radii, or both. We therefore measure the integrated color within a particular radial region following 
\begin{align}
    U_{(R_1-R_2)} = \int_{R_1}^{R_2} \mu_U(R)2\pi RdR,\notag\\
    g_{(R_1-R_2)}  = \int_{R_1}^{R_2} \mu_g(R)2\pi RdR,\notag\\
    (U{-}g)_{(R_1-R_2)} = -2.5 \log_{10} \left( \frac{U_{(R_1-R_2)}}{g_{(R_1-R_2)}} \right),
    \label{eq:integrated_color}
\end{align}
\noindent
where $\mu_U$ and $\mu_g$ represent rest-frame surface brightnesses (in $L_{\odot}/pc^2$ units), $R$ represents radial distance (in parsecs), $R_1$ and $R_2$ define the radial region to integrate, and the $2\pi RdR$ factor is the surface area element. 

We also define the change in integrated color over our full redshift range (\zrange) as the difference between the integrated colors (Eq. \ref{eq:integrated_color}) of the lowest (\zone) and highest redshift bins (\zfour), following
\begin{align}
    A = (U{-}g)_{R_1{-}R_2,\ z\sim 0.22},\notag\\
    B = (U{-}g)_{R_1{-}R_2,\ z\sim 0.82},\notag\\
    \Delta (U{-}g)_{R_1{-}R_2,\ \sim 4.3 Gyr} = A - B
    \label{eq:color_change}
\end{align}

The subscript $\sim4.3$ Gyr represents the cosmic time interval between the midpoints of the lowest- and highest-redshift bins (i.e., $z\sim0.22$ and $z\sim0.82$, respectively).

\subsection{Isolating Environmental Effects via Matched Field Control Samples}\label{sec:methods_MZmatch}
Differences in the color profiles between cluster and field subsamples may be affected by underlying differences in the stellar mass and redshift distributions of cluster and field QGs. As many galaxy properties that affect global colors (e.g., star formation rates (SFRs), metallicity) depend on both \msS and $z$, accounting for these dependencies is essential when assessing environmental effects (e.g., \citealt{Ellison2009_MZmatch, Guo2009_MZmatch, Bahe2015_MZmatch, Nantais2016_MZmatch, Vaughan2020_MZmatch, Chen2024_MZmatch}). Following the methodology established in \cite{Devin_P2} (summarized below), we construct an $M_{\star}+z$-matched field galaxy control sample to isolate the effects of dense environments on the color profiles and stellar halo evolution in QGs. 

For each cluster galaxy, we randomly select 10 field galaxies matched within $\pm 1 \sigma$ in \msS and $z$ to add to the control sample. We repeat this procedure 1000 times, drawing 10 new control galaxies for each cluster galaxy in each iteration (with replacement across iterations). The mean offsets between matched cluster and field control galaxies are $\Delta\log M_{\star}\sim0.05$ and $\Delta z\sim0.02$ across all iterations, corresponding to $\sim 0.5 \sigma$ on individual galaxy \msS and $z_{phot}$ measurements. For each realization of an $M_{\star}+z$-matched field control sample, we calculate a new median color profile (Section \ref{sec:methods_median_colorprof}) and take the average profile from the 1000 $M_{\star}+z$-matched medians as the final profile for a given field QG subsample (bins in Table \ref{table:MZ_table}). 

In summary, we construct an $M_{\star}+z$-matched field QG control sample to account for dependencies in stellar mass and redshift and isolate the effect of cluster environments on our results. Throughout Section \ref{main-sec:results}, we compare the median color profile evolution of cluster QGs to this matched field control sample.

\section{Color Evolution in Field and Cluster Quiescent Galaxies Over \zrange}\label{main-sec:results}

In this section, we present the evolution of extended rest-frame $U{-}g$ colors in cluster and field QGs over \zrange. Section \ref{sec:results_median_profiles} examines the redshift evolution in median \UGrestS profiles across our stellar mass and environmental subsamples. In Section \ref{sec:results2}, we investigate the evolution of color gradients within inner galaxy regions ($R<2R_e$; Section \ref{sec:results2_inner}) and stellar haloes ($2{-}10R_e$; Section \ref{sec:results2_halo}).

\subsection{Median \texorpdfstring{\UGrestS}{U-g rest-frame }Color Profile Evolution}\label{sec:results_median_profiles} 
\begin{figure*}
\centering
\includegraphics[width=0.99\textwidth]{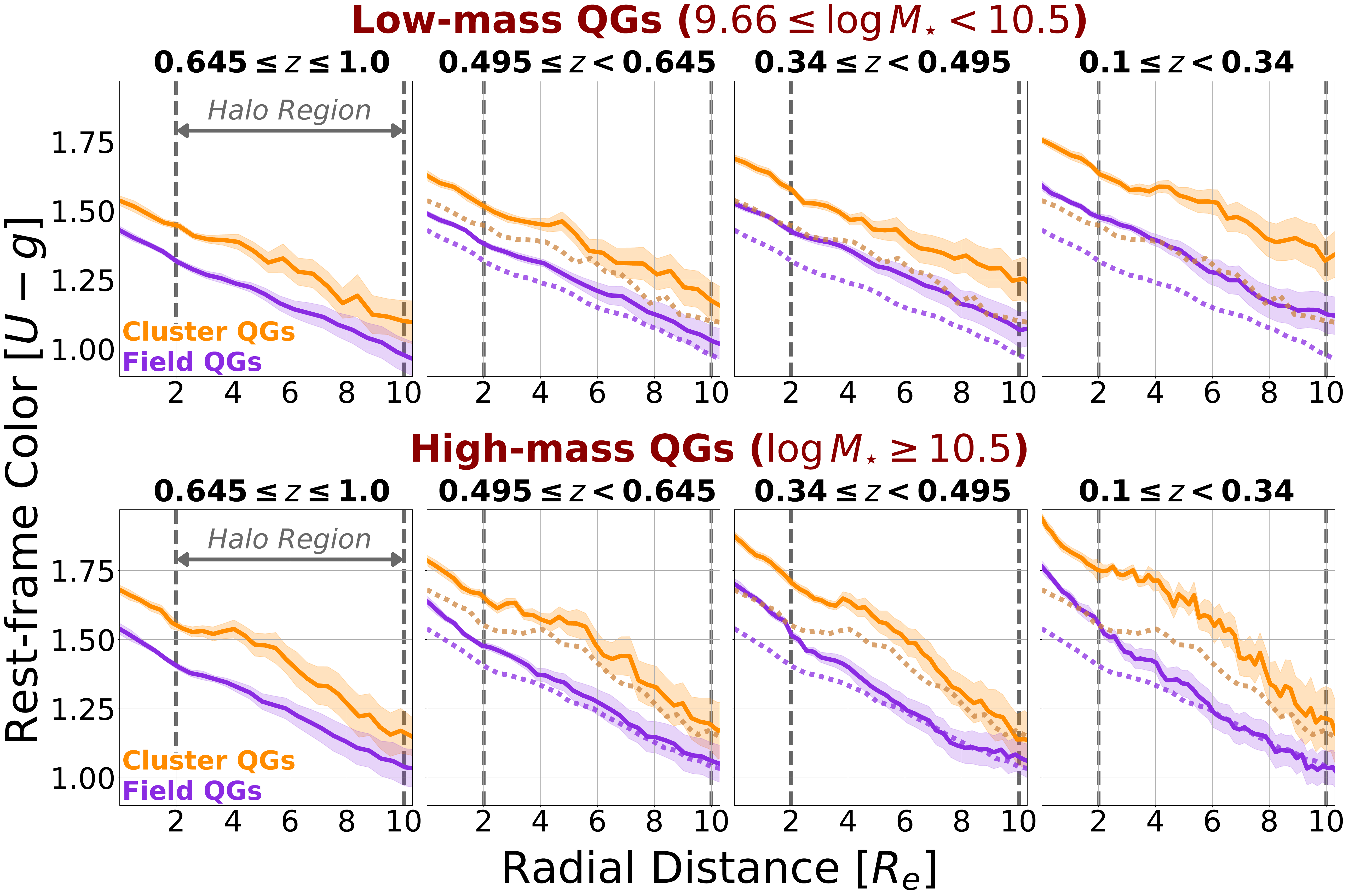}
\caption{Median \UGrestS color profiles and 1$\sigma$ uncertainties (shaded regions) of cluster QGs (orange) and \ms+$z$-matched field QGs (purple). Columns show decreasing redshift from left to right (ranges labeled in each panel), while the top and bottom rows show low- and high-mass QGs, respectively. Dotted profiles in the second through fourth columns show the \zfourS median profiles (first column) to facilitate comparisons and highlight profile evolution over cosmic time. Grey vertical dashed lines at 2 and 10 $R_e$ mark the boundaries of our defined stellar halo region (Section \ref{sec:methods_median_colorprof}).
\label{fig:RESULTS_colorprof_matrix}}
\end{figure*}

Using the methodology described in Section \ref{main-sec:methods}, we compute median \UGrestS color profiles extending to $10R_e$ for our cluster and \ms+$z$-matched field QG samples across stellar mass and redshift bins. Figure \ref{fig:RESULTS_colorprof_matrix} shows the resulting median color profiles of the cluster (orange) and matched field (purple) subsamples, with each panel representing a different stellar mass and redshift bin combination. Dotted profiles in the second through fourth columns show the \zfourS median profiles (first column) to highlight the evolution across redshift intervals. Across all subsamples, median color profiles exhibit redder colors in their inner regions ($R<2 R_e$) than in stellar halo regions ($2{-}10 R_e$), indicating typical field and cluster QGs exhibit negative color gradients (i.e., bluer outskirts) at these redshifts. We examine the evolution of color gradients in Section \ref{sec:results2}.

Comparing the low- and high-mass samples at fixed redshift (top and bottom rows of Figure \ref{fig:RESULTS_colorprof_matrix}), high-mass QGs generally exhibit redder \UGrestS colors than low-mass QGs in both environments, with integrated color offsets (over $0{-}10R_e$; Eq. \ref{eq:integrated_color}) of $0.13\pm0.01$ mag and $0.11\pm0.01$ mag in the cluster and field samples, respectively. This mass dependence is consistent with previous large-sample studies of rest-frame UV–optical colors in field QGs at both $z<0.1$ and higher redshifts ($z>1$; e.g., \citealt{Bell2004, Chang2006, Taylor2009, Moresco2010, Darvish2015}). Our median profiles (Figure \ref{fig:RESULTS_colorprof_matrix}) also show that cluster QGs are redder than their matched field counterparts at all radii in both mass bins, with slightly larger color offsets in the high-mass sample (Section \ref{sec:results_median_profiles_s1_enviro}).

In both environments, low-mass QGs exhibit progressively redder median color profiles toward lower redshifts (solid versus dotted profiles in the top row of Figure \ref{fig:RESULTS_colorprof_matrix}). Reddening is more pronounced in the inner regions of field QGs and at larger radii in cluster QGs. Consequently, low-mass cluster QGs develop progressively flatter stellar halo color profiles toward lower redshifts, whereas field QGs retain steeper profiles. These differences are particularly apparent at $R\gtrsim4{-}5R_e$, where the median profiles increasingly diverge between environments by \zone.

High-mass QGs (bottom row of Figure \ref{fig:RESULTS_colorprof_matrix}) also exhibit progressively redder colors toward lower redshifts, but with a different radial dependence. Both cluster and field QGs show substantial reddening in their inner regions, while their stellar halo colors change less, particularly at larger radii. This difference is most pronounced in the field sample, whose outermost stellar halo colors ($R\gtrsim6{-}7R_e$) remain nearly unchanged over the full redshift interval. The extended \UGrestS profiles of five massive ETGs (\logM$>10.4$) at $z=0.62{-}0.67$ from \cite{Buitrago(2017)} agree with our high-mass field QG median profile at \zthreeS within $\lesssim1{-}2\sigma$. Previous studies of nearby ($z\lesssim 0.1$) massive ETGs have also identified steeply declining color profiles and negative color gradients extending into their stellar haloes (e.g., \citealt{LaBarbera(2012), Dsouza2014}), consistent with the radial color trends observed here.

\subsubsection{Environmental Differences in Integrated Colors}\label{sec:results_median_profiles_s1_enviro}
\begin{figure}[ht]
\centering
\includegraphics[width=0.47\textwidth]{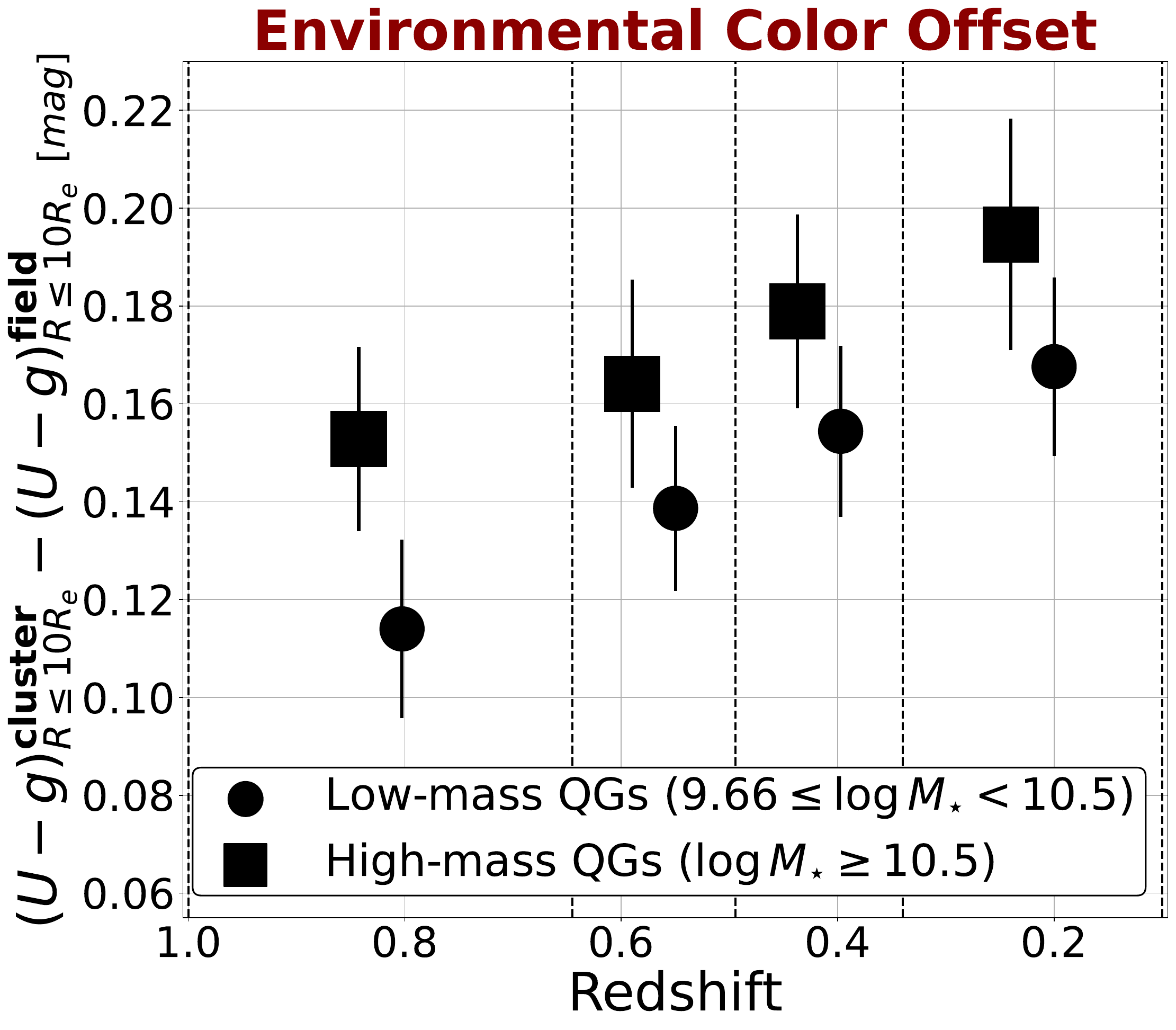}
\caption{Environmental color offset as a function of redshift, quantified as the difference in integrated \UGrestS color (Eq. \ref{eq:integrated_color} over $0{-}10 R_e$) between cluster and \ms+$z$-matched field QGs. Circles and squares represent low- and high-mass subsamples, respectively. Points lie at the centers of redshift bins (Table \ref{table:MZ_table}), with mass bins offset by $\Delta z =0.02$ for clarity. Cluster QGs are always redder than their field counterparts, with larger differences at higher \msS and lower $z$.
\label{fig:RESULTS_enviro_color_offset}}
\end{figure}

To quantify the color differences between QGs in cluster and field environments (Figure \ref{fig:RESULTS_colorprof_matrix}), we compare their integrated \UGrestS colors over $0{-}10R_e$ (Eq. \ref{eq:integrated_color}) between \ms+$z$-matched subsamples. Figure \ref{fig:RESULTS_enviro_color_offset} shows these median environmental color offsets, $(U{-}g)_{R\leq 10R_e}^{cluster}$ - $(U{-}g)_{R\leq 10R_e}^{field}$, as a function of redshift, with positive values indicating that cluster QGs are redder. 

Averaged over all redshift bins, high- and low-mass cluster QGs are $0.18\pm0.02$ mag and $0.15\pm0.02$ mag redder than matched field controls, respectively. Previous studies using integrated colors have identified similar environmental differences, although generally at lower redshifts and over smaller radial extents. Median $u{-}r$ colors are $\sim0.25{-}0.5$ mag redder in overdense regions than in underdense regions at $z=0.05{-}0.095$, depending on environmental density \citep{Sorrentino2006}. Similarly, cluster ETGs exhibit mean $u{-}r$ colors $\sim0.1{-}0.2$ mag redder than field ETGs at $z\leq0.12$, with larger offsets in more luminous galaxies \citep{Martinez2010}. At higher redshifts ($z\sim1.6$), \cite{Bassett2013} found cluster galaxies (\logMS$>10.3$) to have average $U{-}B$ colors approximately $0.1$ mag redder than field galaxies, driven primarily by the most massive systems. Despite methodological differences, these studies are consistent with our finding that cluster QGs are systematically redder than their field counterparts.

Our measured environmental color offsets increase toward lower redshifts, growing by $\sim30\%$ in the high-mass sample (black squares) and $\sim47\%$ in the low-mass sample (black circles) between \zfourS and \zone. High-mass QGs exhibit larger cluster--field color offsets at all redshifts, but the difference between the two mass bins decreases with time. This suggests that cluster environments accelerate the reddening of low-mass QGs more strongly than that of high-mass QGs over this redshift interval.

\subsubsection{Radial Dependence of Color Evolution}\label{sec:results_median_profiles_s2_radial}
\begin{figure*}[ht]
\centering
\includegraphics[width=0.9\textwidth]{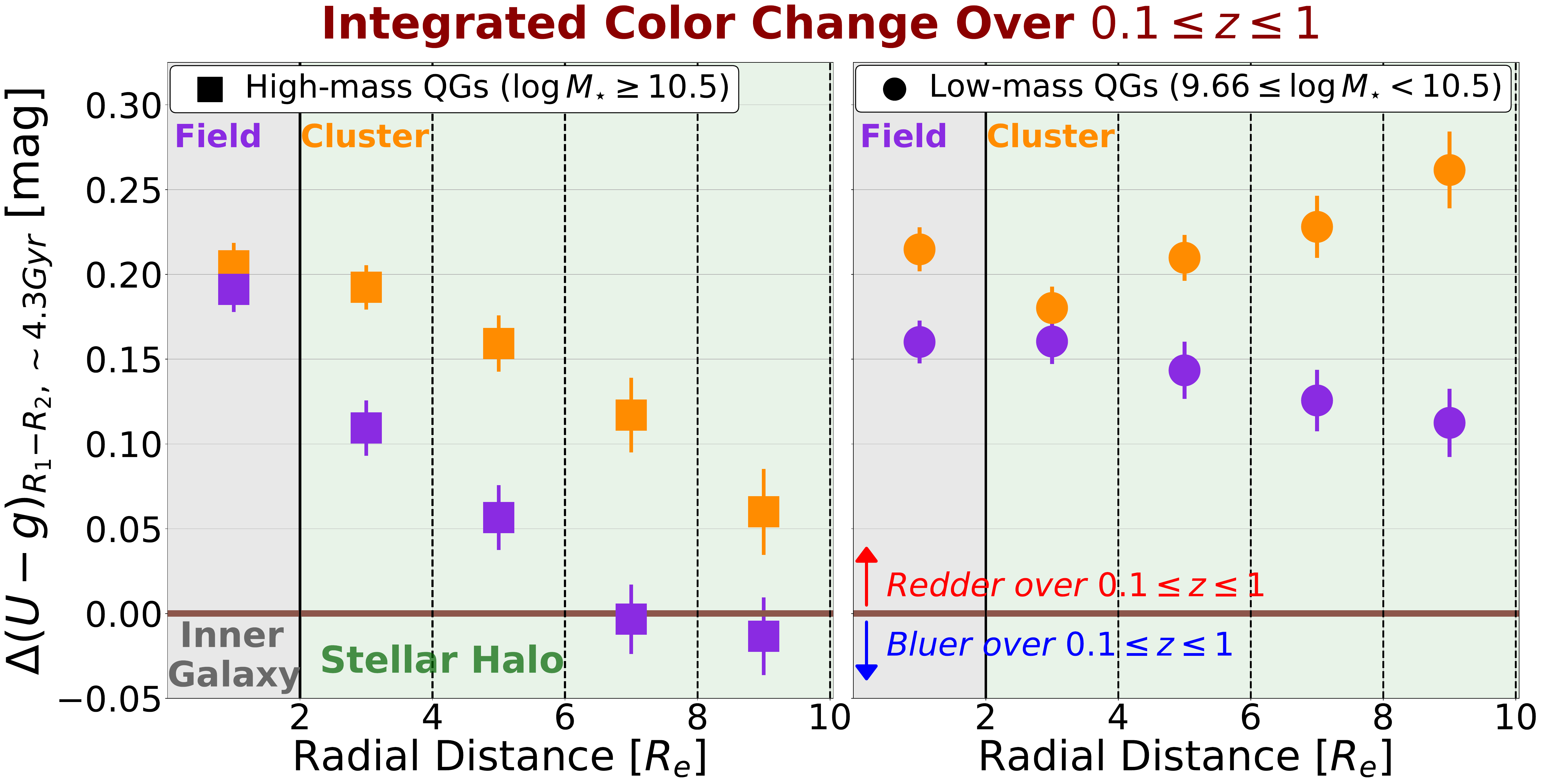}
\caption{Change in integrated \UGrestS color over \zrangeS (Eq. \ref{eq:color_change}), measured within consecutive $2R_e$ radial intervals spanning $0{-}10R_e$. Cluster and field samples are represented by orange and purple symbols, respectively, with high-mass QGs shown in the left panel and low-mass QGs in the right panel. High-mass QGs exhibit greater reddening in their inner regions ($R<2R_e$, grey) than in their stellar haloes ($2{-}10R_e$, green), with this difference becoming more pronounced at larger radii and being greater in the field sample. In contrast, low-mass cluster QGs exhibit greater reddening in their outskirts than in their inner regions.
\label{fig:RESULTS_radial_color_trends}}
\end{figure*}

Color evolution exhibits distinct radial dependencies across QG subsamples (Figure \ref{fig:RESULTS_colorprof_matrix}). To quantify these differences, we divide our median color profiles into five consecutive $2R_e$-wide segments spanning $0{-}10R_e$. For each segment, we calculate the change in integrated \UGrestS color between the highest- and lowest-redshift bins, separated by $\sim4.3$ Gyr of cosmic time ($\Delta(U{-}g)_{R_1-R_2,\ \sim4.3\,\mathrm{Gyr}}$; Eq. \ref{eq:color_change}; Section \ref{sec:methods_median_colorprof}). Figure \ref{fig:RESULTS_radial_color_trends} shows the color evolution within each radial segment for the cluster and matched field subsamples.

High-mass QGs (left-hand panel of Figure \ref{fig:RESULTS_radial_color_trends}) exhibit greater reddening in their inner regions than in their outer stellar halo segments over \zrange. In the cluster sample (orange squares), reddening remains relatively constant across the inner region and innermost stellar halo segment ($2{-}4R_e$), but decreases noticeably beyond $\sim4{-}6R_e$. High-mass field QGs (purple squares) exhibit a stronger decline in reddening toward larger radii; the color of their outermost stellar halo segments ($\sim6{-}10R_e$) does not change over the full redshift interval. These results suggest that high-mass QGs experience a greater buildup of bluer light in their stellar haloes than in their inner regions. This effect is more pronounced in field QGs.

Low-mass QGs exhibit contrasting radial trends between environments (right-hand panel of Figure \ref{fig:RESULTS_radial_color_trends}). In the field sample, reddening decreases toward larger radii, although less strongly than in the high-mass field sample. The outermost stellar halo segment ($8{-}10R_e$) reddens by $\sim0.05$ mag less than the inner region ($0{-}2R_e$) over \zrangeS. Conversely, reddening in low-mass cluster QGs increases toward larger radii, with the outermost segment reddening by $\sim0.05$ mag more than the inner region. This preferential reddening of galaxy outskirts indicates an outside-in pattern of color evolution in low-mass cluster QGs.

Low- and high-mass cluster QGs exhibit similar reddening in their inner regions but contrasting radial trends at $R\gtrsim4R_e$ (orange symbols across panels in Figure \ref{fig:RESULTS_radial_color_trends}). These differences reveal a clear galaxy stellar mass dependence in the effects of cluster environments on stellar halo color evolution in QGs.

In summary, cluster QGs are systematically redder than their matched field counterparts at all radii ($R\leq10R_e$), with integrated color offsets increasing toward lower redshifts. Over \zrange, high-mass QGs exhibit reduced reddening toward larger radii, particularly in the field sample. Low-mass field QGs show a similar but weaker trend of reduced reddening at larger radii, whereas low-mass cluster QGs exhibit the opposite behavior, with greater reddening of their outskirts. We further examine these stellar mass- and environment-dependent trends in QG color evolution through measurements of color gradients in Section \ref{sec:results2} and discuss their implications in Section \ref{main-sec:discussion}.

\subsection{Color Gradient Evolution}\label{sec:results2}
Color gradients quantify how galaxy colors vary with galactocentric radius. Negative \UGrestS gradients indicate bluer colors toward larger radii, while positive gradients indicate redder colors toward larger radii. Bluer galaxy outskirts can reflect a greater relative contribution to the light from younger, hotter stellar populations, either formed through recent in situ star formation or accreted as relatively bluer ex situ stellar populations through mergers. Previous studies of color gradients in QGs have largely focused on inner galaxy regions ($R\lesssim1{-}2R_e$), using various rest-frame optical and UV–optical colors across a broad range of redshifts ($z\sim0{-}3$). These studies generally find small negative color gradients, although the reported dependencies on stellar mass, redshift, and environment vary (e.g., \citealt{LaBarbera2005_colorgrad, Suh2010, Suess2020_colorgrad, Miller2023, Clausen2025_colorgrad, Martorano2026}).

To investigate the evolution of median \UGrestS color gradients, $\nabla(U{-}g)$, across our large field and cluster QG samples, we first examine gradients within inner galaxy regions ($R<2R_e$; Section \ref{sec:results2_inner}) to enable comparisons with previous studies. We then extend our analysis to stellar halo regions ($2{-}10R_e$; Section \ref{sec:results2_halo}) to investigate color gradients at radii beyond those typically explored in the literature.

\subsubsection{Inner Galaxy (\texorpdfstring{$R<2R_e$}{R < 2Re}) Color Gradients}\label{sec:results2_inner} 
Previous studies of inner galaxy color gradients have used relatively small samples, often covering narrow redshift intervals. Our sample of over 90,000 QGs spanning \zrangeS enables a systematic assessment of stellar mass, redshift, and environmental dependencies using a consistent methodology. Comparisons with previous observations also help validate our color gradient measurements before extending the analysis to stellar halo regions (Section \ref{sec:results2_halo}). 

\begin{figure}[ht]
\centering
\includegraphics[width=0.47\textwidth]{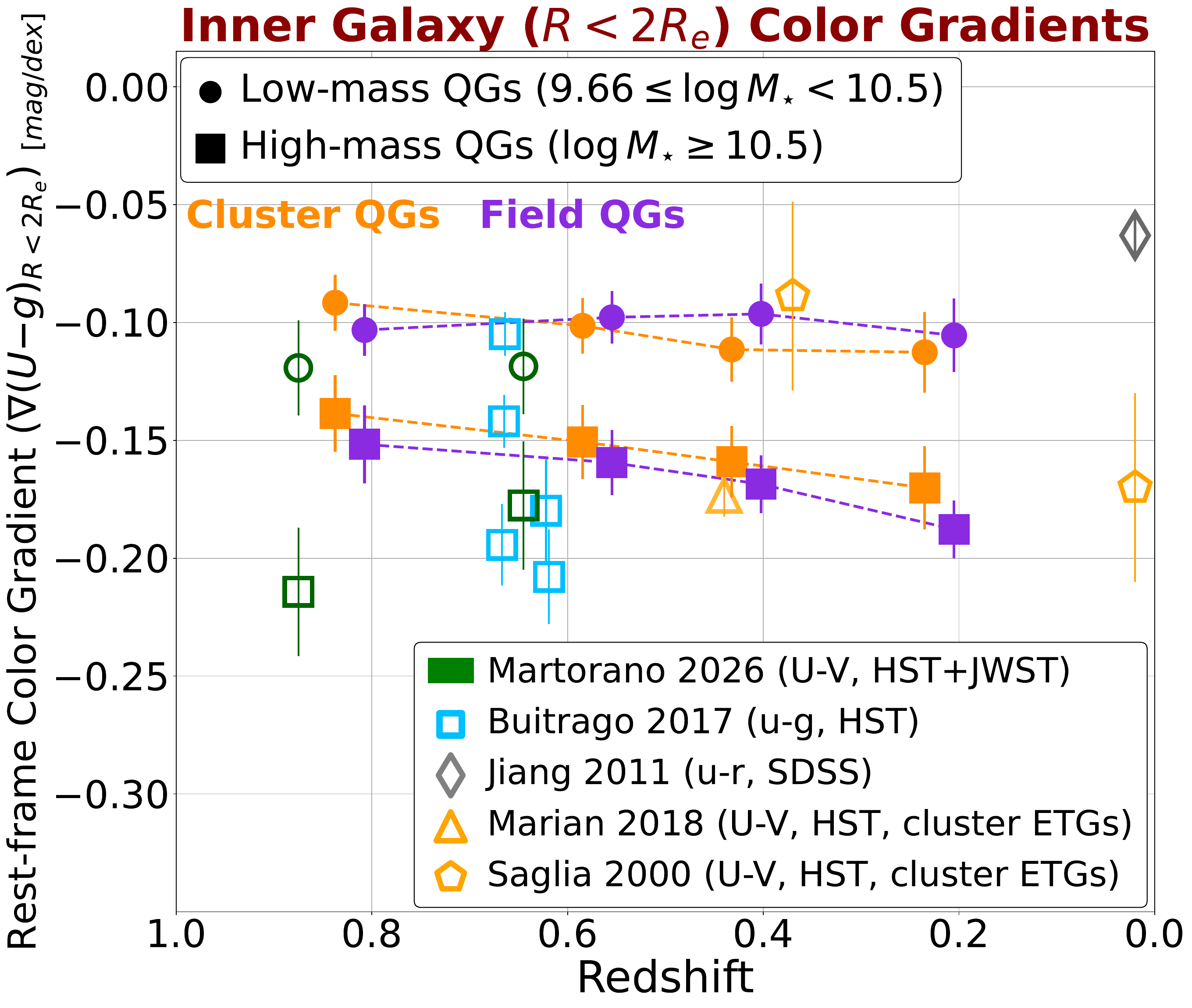}
\caption{Median inner galaxy color gradients ($\nabla(U{-}g)_{R<2R_e}$) versus redshift for cluster and \ms$+z$-matched field QGs. Circles and squares represent low- and high-mass subsamples, respectively. Points lie near $z$-bin centers (Table \ref{table:MZ_table}), with environment bins offset for clarity. Previous observational results are shown for comparison (bottom legend), with matching colors and symbols indicating comparable environments and stellar mass ranges where applicable. Color gradients are negative across all subsamples and slightly more negative in high-mass QGs, with no significant dependence on environment or redshift within uncertainties.
\label{fig:RESULTS_inner_gradients}}
\end{figure}

Figure \ref{fig:RESULTS_inner_gradients} shows the median inner galaxy color gradients ($\nabla(U{-}g)_{R<2R_e}$) of cluster (orange) and \ms$+z$-matched field QGs (purple) as a function of redshift. These inner region color gradients are negative across all subsamples ($\sim-0.1$ to $-0.19$ mag/dex), with no significant dependence on environment or redshift over \zrangeS within uncertainties. We find a small stellar mass dependence, with high-mass QGs (\highmass) exhibiting slightly more negative inner region color gradients than low-mass QGs (\lowmass), by approximately $0.05{-}0.08$ mag/dex depending on the subsamples considered.

Our measurements agree ($\lesssim2\sigma$) with previous observational studies at similar redshifts, despite differences in gradient measurement methods or the radial regions analyzed. At intermediate redshifts, comparisons include individual $(u{-}g)$ gradients of five massive ETGs (\logM$>10.4$) at $z\sim0.62{-}0.67$ (blue squares; \citealt{Buitrago(2017)}) and median $(U{-}V)$ gradients of QGs with \logM$>9.5$ at $0.5<z<1$ (green symbols; \citealt{Martorano2026}). Our lowest-redshift measurements (\zone) agree with median $(u{-}r)$ gradients of nearby ETGs (grey diamond; \citealt{Jiang2011}). Our cluster QG measurements also agree with median $(U{-}V)$ gradients of cluster ETGs at $z\sim0$ and $z\sim0.38$ (orange triangles; \citealt{Saglia2000}) and $z\sim0.44$ (orange pentagon; \citealt{Marian2018}).

In summary, we find small negative \UGrestS color gradients within the inner regions ($R<2R_e$) of QGs, consistent with relatively bluer stellar populations toward larger radii. These inner region color gradients are slightly more negative in high-mass QGs compared to low-mass QGs, but show no significant dependence on environment or redshift over \zrange.

\subsubsection{Stellar Halo (\texorpdfstring{$2{-}10 R_e$}{2-10 Re}) Color Gradients}\label{sec:results2_halo} 
\begin{figure}[ht]
\centering
\includegraphics[width=0.47\textwidth]{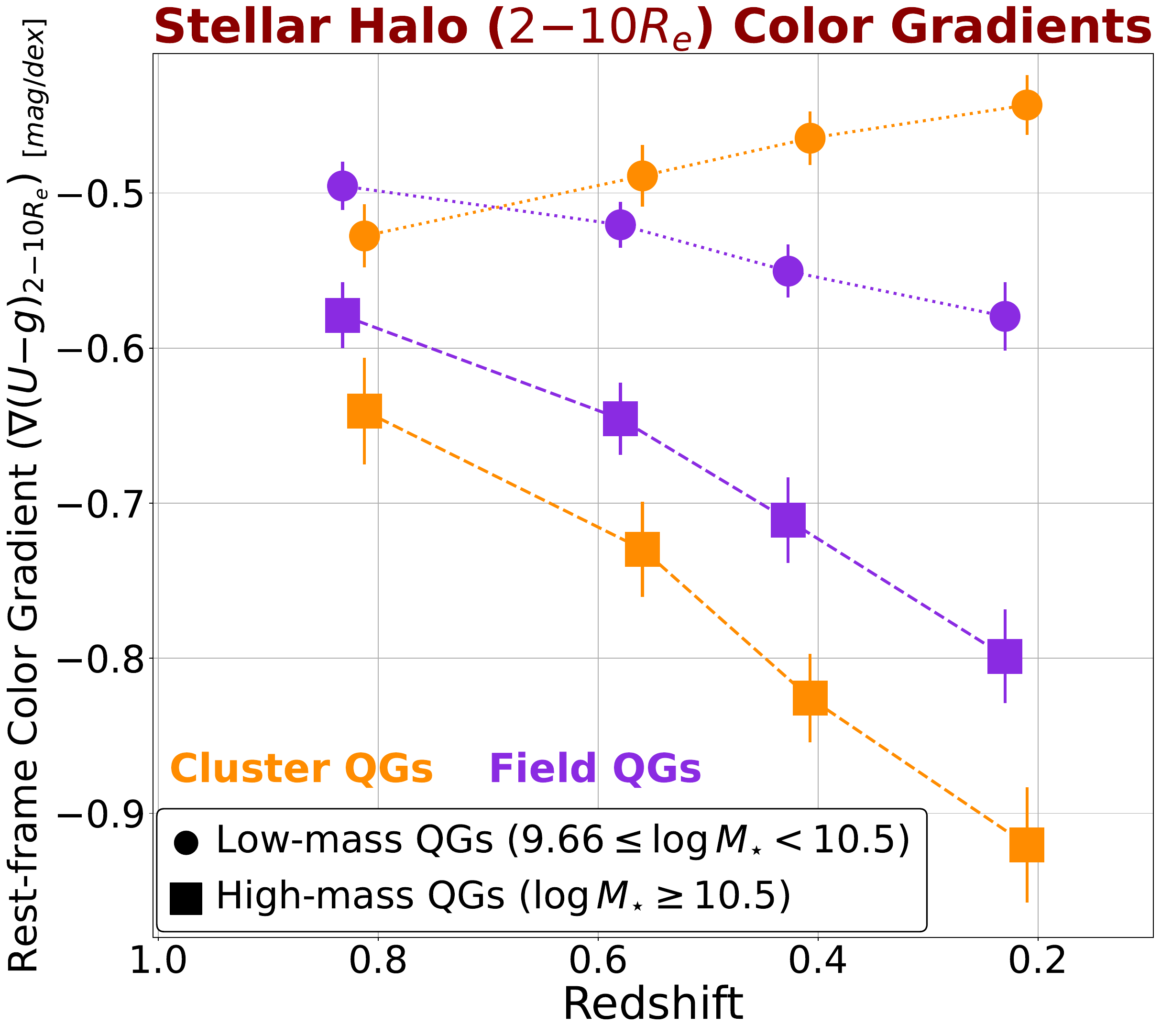}
\caption{Median stellar halo color gradients ($\nabla(U{-}g)_{2{-}10R_e}$) versus redshift for cluster and \ms$+z$-matched field QGs. Color and symbol schemes follow the same design as Figure \ref{fig:RESULTS_inner_gradients}. Gradient values are provided in Table \ref{table:halograds}. Stellar halo color gradients are significantly more negative in higher-mass QGs in both environments. Compared to matched field QGs, high-mass cluster QGs exhibit more negative color gradients whereas low-mass cluster QGs exhibit more positive color gradients. Gradients become more negative toward lower-$z$ in all subsamples except low-mass cluster QGs, whose gradients become more positive with time.
\label{fig:RESULTS_halo_gradients}}
\end{figure}

Unlike inner galaxy regions, the less accessible colors of faint galaxy outskirts ($R\gtrsim 2R_e$) have not yet been thoroughly explored with statistically large samples over the redshift interval we cover. Our large CLAUDS+HSC-SSP sample and extended \UGrestS profiles enable us to investigate stellar halo color gradient evolution across a broad range of stellar masses over \zrange, while distinguishing between cluster and field environments. Figure \ref{fig:RESULTS_halo_gradients} shows the median stellar halo color gradients ($\nabla(U{-}g)_{2{-}10R_e}$) of our cluster (orange) and \ms$+z$-matched field (purple) QG subsamples as a function of redshift. 

High-mass QGs (\highmass; squares in Figure \ref{fig:RESULTS_halo_gradients}) exhibit significantly more negative stellar halo color gradients than low-mass QGs (\lowmass; circles), particularly in the cluster sample (orange symbols). Averaged across redshift bins (weighted by the number of galaxies in each bin), high-mass QGs have color gradients approximately $32\%$ and $62\%$ more negative than those of low-mass QGs in the field and cluster samples, respectively. 

Comparing environments, high-mass cluster QGs (orange squares) exhibit stellar halo color gradients that are on average $\sim15\%$ more negative than those of matched field QGs (purple squares) over \zrange. In contrast, low-mass cluster QGs (orange circles) exhibit gradients $\sim15\%$ more positive than those of their field counterparts. The scatter in stellar halo color gradients, quantified by the interquartile range, is also greater in cluster QGs than in field QGs. This relative difference increases from $\sim27\%$ in low-mass QGs to $\sim61\%$ in high-mass QGs. This increased scatter may reflect greater diversity in the stellar halo assembly histories of cluster QGs, potentially resulting from variations in merger histories and the influence of environmental stripping and quenching processes (Section \ref{sec:discussion_interpretation_environment} and Section \ref{sec:discussion_hirschmann_mergers}). 

Over \zrange, high-mass cluster (orange squares) and both field QG subsamples (purple symbols) exhibit increasingly negative color gradients. Between \zfourS and \zone, median stellar halo color gradients decrease by $0.28$ mag/dex ($\sim44\%$), $0.22$ mag/dex ($\sim38\%$), and $0.09$ mag/dex ($\sim17\%$) in the high-mass cluster, high-mass field, and low-mass field QG samples, respectively. Over the corresponding $\sim4.3$ Gyr between midpoints of both redshift bins (Section \ref{sec:methods_median_colorprof}), these changes imply gradient evolution rates of $-0.065$, $-0.051$, and $-0.021$ \gradRateS in the same three subsamples. Low-mass cluster QGs (orange circles) exhibit the opposite evolutionary trend, with stellar halo color gradients becoming more positive by $0.09$ mag/dex ($\sim16\%$) over the same redshift interval, corresponding to a rate of $\sim0.021$ \gradRate. 

Results in Figure \ref{fig:RESULTS_halo_gradients} are robust to our adopted stellar halo definition ($2{-}10R_e$; Section \ref{sec:methods_median_colorprof}). Recomputing gradients over a more extended region of $4{-}10R_e$ (Appendix \ref{appendixA}, Figure \ref{fig:APPENDIX_halo410}) preserves all qualitative trends across subsamples. In general, median stellar halo color gradients become more negative ($\sim 0.2-0.4$ mag/dex depending on the subsample) when the analysis is restricted to more extended radii. Table \ref{table:halograds} (Appendix \ref{appendixA}) provides median stellar halo color gradients for all subsamples over both radial ranges.

Observational measurements of extended stellar halo color gradients are sparse in the literature. Our predominantly negative gradients agree with previous measurements of extended $u{-}g$ profiles ($R>2R_e$) for 127 galaxies at $0<z<2$ \citep{Szomoru2011_colorgrad}. Restricting this sample to galaxies with $\log$sSFR$<-11$ (consistent with our QG selection calibration; Section \ref{sec:data_quality_cuts_QG_selection}) yields a bootstrapped median ($\pm1\sigma$) $(u{-}g)_{rest}$ gradient of $-0.48\pm0.09$ at $z\sim0$. Similarly, a sample of 111 field ETGs at $z\sim0$ exhibits a median $u{-}r$ gradient of $-0.16\pm0.06$ over $1.5{-}4R_e$ \citep{Jiang2011}. Our measurements extend to larger galactocentric radii and reveal clear stellar mass and environmental dependencies of stellar halo color gradient evolution.

In summary, stellar halo \UGrestS color gradients (Figure \ref{fig:RESULTS_halo_gradients}) exhibit a stronger stellar mass dependence than inner galaxy gradients (Figure \ref{fig:RESULTS_inner_gradients}), as well as clear trends with redshift and environment. Stellar halo color gradients are more negative in high-mass QGs than in low-mass QGs, particularly in the cluster sample. Comparing environments, high-mass cluster QGs exhibit more negative gradients, while low-mass cluster QGs exhibit more positive gradients than their matched field counterparts. Over \zrange, gradients become increasingly negative in all subsamples except low-mass cluster QGs, whose gradients become more positive with time. These findings reveal a strong stellar mass dependence in the influence of cluster environments on QG stellar halo color evolution.
\section{Physical Processes Driving Stellar Halo Color Evolution}\label{main-sec:discussion}

Our combined results reveal distinct trends in the evolution of \UGrestS colors in QGs with \MrangeS over \zrange. The steeply declining median color profiles across all subsamples indicate that typical QGs exhibit substantially bluer outskirts than inner regions (Figure \ref{fig:RESULTS_colorprof_matrix}). While QGs generally evolve toward redder integrated colors over this redshift interval, the degree of reddening varies with galactocentric radius, stellar mass, and environment (Figures \ref{fig:RESULTS_enviro_color_offset} and \ref{fig:RESULTS_radial_color_trends}). 

High-mass QGs exhibit redder integrated colors than low-mass QGs, while cluster QGs are systematically redder than their matched field counterparts at all radii. The color differences between environments increase toward lower redshifts, particularly in low-mass QGs. Reddening generally decreases toward larger radii in high-mass QGs and low-mass field QGs, with the outermost stellar haloes of high-mass field QGs exhibiting little to no color evolution. Conversely, low-mass cluster QGs exhibit progressively stronger reddening toward larger radii over \zrange. Color gradients within inner galaxy regions ($R<2R_e$) exhibit a weak stellar mass dependence and no significant dependence on redshift or environment (Figure \ref{fig:RESULTS_inner_gradients}). Stellar halo color gradients exhibit much stronger dependencies on all three parameters, with cluster environments amplifying their stellar mass dependence (Figure \ref{fig:RESULTS_halo_gradients}). These color gradients become increasingly negative toward lower redshifts across all subsamples except low-mass cluster QGs, which develop increasingly positive color gradients with time.

In this section, we examine the physical processes that may drive the observed stellar halo color evolution in QGs. Section \ref{sec:discussion_interpretation_environment} discusses the influence of dense environments on QG stellar halo assembly. Section \ref{sec:discussion_hirschmann_mergers} explores how stellar halo color gradient evolution can constrain the merger histories of high-mass QGs through comparisons with cosmological simulations. Section \ref{sec:discussion_FSPS} examines combinations of stellar age and metallicity gradients that can reproduce the observed stellar halo color evolution. Finally, in Section \ref{sec:discussion_additional_processes}, we consider additional processes that may contribute to the observed trends and discuss potential limitations of our methodology.

\subsection{The Role of Dense Environments}\label{sec:discussion_interpretation_environment}
Cluster QGs are systematically redder than matched field QGs at all radii over \zrangeS (Figure \ref{fig:RESULTS_colorprof_matrix}). Over this period, integrated color offsets between cluster and field environments increase by $\sim30\%$ and $\sim47\%$ in the high- and low-mass samples, respectively (Figure \ref{fig:RESULTS_enviro_color_offset}). These trends suggest a growing cumulative impact of cluster-specific processes on galaxy star formation activity and stellar population properties, particularly in low-mass QGs. This is consistent with the increasing importance of environmental quenching toward lower redshifts and stellar masses (e.g., \citealt{Peng-2010, Kawinwanichakij2017, Trussler2020, Greene2023}). In dense environments, RPS and gas-supply cutoff can suppress galaxy star formation by removing cold gas and restricting fresh gas accretion, respectively. Both processes can accelerate global reddening by limiting the replenishment of younger, bluer stellar populations (e.g., \citealt{Peng2015_strangulation, Belli(2018), Boselli-RPS}). However, their effects on the radial distribution of star formation and stellar population properties are expected to differ.

Cluster environments amplify the stellar mass dependence of QG stellar halo color gradients over \zrangeS (Figure \ref{fig:RESULTS_halo_gradients}). Averaged across redshift bins, gradients in high-mass QGs are $62\%$ and $32\%$ more negative than in low-mass QGs in the cluster and field samples, respectively. Minor mergers can enhance negative color gradients through the deposition of younger and/or lower-metallicity stars from lower-mass satellites into galaxy outskirts, as well as through merger-induced star formation at large radii \citep{Matteo2009, Lambas(2012), Taylor2017, Suess2020_colorgrad}. The observed stellar mass dependence of these color gradients is consistent with our previous measurements of enhanced stellar halo growth with increasing QG stellar mass \citep{Devin_P2} and with cosmological simulations predicting larger ex situ stellar mass fractions, particularly from minor mergers, in more massive galaxies \citep{Rodriguez(2016), Tacchella2019, Davison2020, Cannarozzo2023, Husko2023}. High-mass cluster QGs also exhibit gradients that are, on average, $\sim15\%$ more negative than those of their matched field counterparts. Combined with our previous findings of enhanced stellar halo growth in high-mass cluster QGs relative to matched field QGs \citep{Devin_P2}, these more negative color gradients support a greater contribution from minor-merger-driven accretion to stellar halo assembly in dense environments.

The temporal evolution of stellar halo colors also provides insight into environmental differences in high-mass QG stellar halo assembly. Over \zrangeS, the outermost stellar haloes ($R\gtrsim6R_e$) of high-mass field QGs redden considerably less than those of their cluster counterparts (Figure \ref{fig:RESULTS_radial_color_trends}). Reduced cold gas availability in clusters may limit contributions from gas-rich mergers and sustained or rejuvenated star formation in QG outskirts. Dry minor mergers can nevertheless replenish bluer stellar populations in cluster QG outskirts, enhancing the color contrast with their inner regions, which are redder than those of matched field QGs (Figure \ref{fig:RESULTS_colorprof_matrix}). In field QGs, gas accretion from the cosmic web or through gas-rich minor mergers may sustain or rejuvenate low-level star formation at large radii (e.g., \citealt{Chauke2019-rejuve, Remus2025_rejuve, DeLucia2026_rejuve, Harrold2026_rejuve}). Given the sensitivity of rest-frame $U$-band emission to younger stars, even modest levels of recent star formation could contribute to the reduced reddening in high-mass field QG outskirts without substantial stellar mass growth.

Low-mass cluster QGs also exhibit greater stellar halo reddening than their field counterparts, with environmental differences increasing toward larger radii (Figure \ref{fig:RESULTS_radial_color_trends}). Unlike other QG subsamples, low-mass cluster QGs experience stronger reddening in their outskirts than in their inner regions. This preferential reddening drives stellar halo color gradients toward more positive values over time (Figure \ref{fig:RESULTS_halo_gradients}). Given the more extended UV emission relative to optical emission in QGs (e.g., \citealt{angelo_p2_final}), environmental stripping processes (e.g., tidal stripping by the cluster potential or during galaxy fly-bys) could preferentially remove bluer stellar populations from galaxy outskirts. Outside-in suppression of residual star formation (e.g., via RPS) could accelerate reddening by limiting replenishment of younger, bluer stars at larger radii. Evidence of environmentally driven outside-in color evolution at $z\sim1.6$ \citep{Cramer2024} suggests that these processes may have influenced cluster galaxies even before the redshift interval probed here. 

Collectively, our results reveal a strong stellar mass dependence in the influence of cluster environments on QG stellar halo assembly. In high-mass QGs (\highmass), more negative stellar halo color gradients and previously measured enhanced stellar halo growth in cluster QGs relative to matched field QGs \citep{Devin_P2} support a greater contribution from minor-merger accretion in dense environments. In contrast, low-mass (\lowmass) cluster QGs exhibit preferential reddening of their outskirts and increasingly positive stellar halo color gradients with time. Our previous work revealed suppressed stellar halo growth in low-mass cluster QGs relative to their field counterparts, as well as reduced stellar halo luminosities in more massive host clusters for the lowest-mass QGs ($9.66 \leq\log M_{\star} < 10$) \citep{Devin_P2}. Together, these findings point to a growing influence of environmentally driven stellar stripping and outside-in suppression of residual star formation in low-mass cluster QGs over \zrange.

\subsection{Stellar Halo Color Gradients as Probes of Merger Histories}\label{sec:discussion_hirschmann_mergers}
The predominantly negative stellar halo color gradients in QGs (Figures \ref{fig:RESULTS_halo_gradients} and \ref{fig:APPENDIX_halo410}), together with the lack of significant evolution in inner galaxy color gradients (Figure \ref{fig:RESULTS_inner_gradients}), are consistent with inside-out assembly. In the two-phase galaxy assembly scenario, the inner regions of QGs predominantly comprise in situ stellar populations formed at early times, while their outskirts continue to grow through merger-driven accretion and/or rejuvenated star formation (e.g., \citealt{Oser(2010), Cook2010-2phase, Modak2017-2phase, Chauke2019-rejuve}). The preferential deposition of younger and/or lower-metallicity stars from lower-mass companions during minor mergers can produce increasingly negative stellar halo color gradients over time \citep{Lambas(2012), Jackson(2019), Jackson(2022), Suess2020_colorgrad}. In contrast, major mergers are generally expected to flatten pre-existing color and stellar population property gradients through efficient mixing of progenitor stars (e.g., via violent relaxation; \citealt{Matteo2009, Lambas(2012), Taylor2017}).

To assess which merger-driven assembly scenario is more consistent with the observed stellar halo color gradient evolution in high-mass QGs, we compare our measurements with predictions from \citet[H2015 hereafter]{Hirschmann(2015)}. H2015 investigates ten massive galaxies (\logM$>11$) from hydrodynamical cosmological zoom-in simulations, measuring $(u{-}g)_{rest}$ color profiles and computing stellar halo color gradients over $2{-}6R_e$ at $z=0$, $1$, and $2$. These simulations are particularly relevant to our investigation because they distinguish galaxies with major- and minor-merger-dominated assembly histories and predict the corresponding evolution of their stellar halo color gradients. We use the predictions at $z=0$ and $z=1$, which bracket the redshift range of our QG sample (\zrange).

\begin{figure}[ht]
\centering
\includegraphics[width=0.47\textwidth]{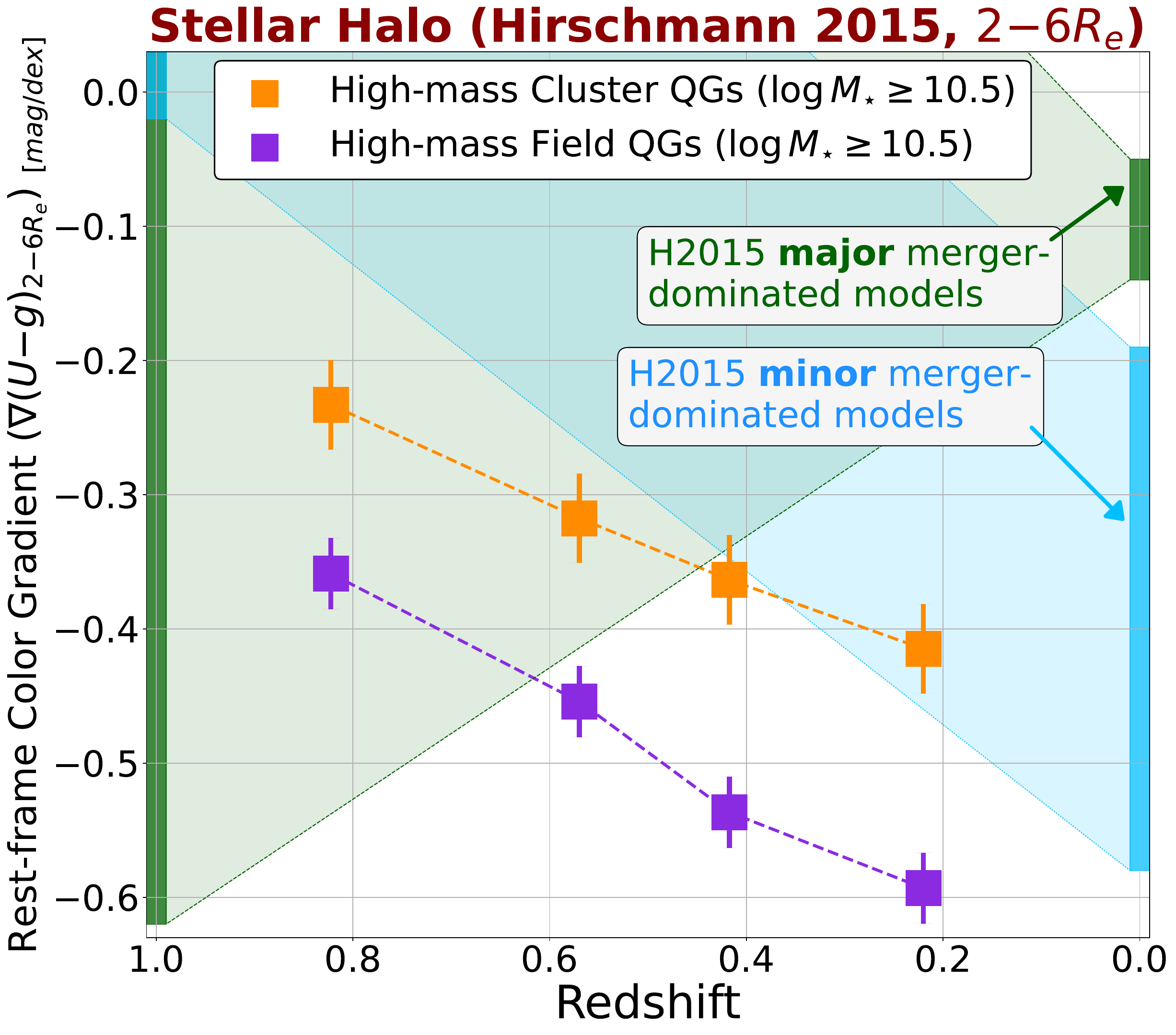}
\caption{Median \UGrestS color gradients of high-mass field and cluster QGs measured over $2{-}6R_e$ for comparison with $(u{-}g)$ color gradient predictions from \cite{Hirschmann(2015)}. Predicted gradient ranges for minor- and major-merger-dominated models are shown in blue and green, respectively. The evolution in stellar halo color gradients in both environments aligns more closely with predictions of minor merger-driven assembly.
\label{fig:DISCUSSION_hirschmann}}
\end{figure}

To enable direct comparisons with H2015, we recompute stellar halo color gradients ($\nabla(U{-}g)_{rest}$) for our high-mass field and cluster QGs over the radial range adopted by H2015 ($2{-}6R_e$) rather than our fiducial range of $2{-}10R_e$. Figure \ref{fig:DISCUSSION_hirschmann} shows the resulting median stellar halo color gradients as a function of redshift alongside the predicted gradient ranges at $z=1$ and $z=0$. Predictions for minor- and major-merger-dominated galaxies are shown in blue and green, respectively, with shaded regions connecting the ranges at both redshifts.

Median stellar halo color gradients in high-mass field (purple) and cluster (orange) QGs are more consistent with the minor-merger-dominated models (blue in Figure \ref{fig:DISCUSSION_hirschmann}) than with the major-merger-dominated models (green). Toward lower redshifts, the observed color gradient values approach the range predicted by minor-merger-dominated models at $z=0$ and increasingly diverge from the major-merger predictions. Both QG samples also evolve toward more negative color gradients over time, as predicted by the minor-merger models, whereas the major-merger models predict evolution toward more positive gradients from $z=1$ to $z=0$. The agreement in both the gradient values toward $z\sim0$ and the direction of gradient evolution provides further support for our interpretation that minor mergers are the dominant mechanism driving stellar halo assembly in high-mass QGs over \zrange.

Notably, high-mass field QGs exhibit more negative stellar halo color gradients than matched cluster QGs over $2{-}6R_e$, reversing the environmental trend observed over $2{-}10R_e$ and $4{-}10R_e$ (Figures \ref{fig:RESULTS_halo_gradients} and \ref{fig:APPENDIX_halo410}). Even if the relative incidence of wet and dry minor mergers is similar in both environments, differences in the redistribution of accreted material may contribute to this reversal. Field QGs may redistribute accreted material more efficiently toward smaller radii, whereas higher relative galaxy velocities, the deeper gravitational potential of host clusters, and interactions with the hot ICM may inhibit inward redistribution in cluster QGs (e.g., \citealt{Mihos2003, Murante2007, Amorisco2017, Chen2024_enviro}). This could explain the bluer colors and reduced reddening of field QGs at $R\sim4{-}6R_e$ (Figures \ref{fig:RESULTS_colorprof_matrix} and \ref{fig:RESULTS_radial_color_trends}), resulting in more negative gradients over $2{-}6R_e$. Alternatively, the reversal may reflect environmental differences in the relative incidence of wet and dry minor mergers. The greater abundance of low-mass QGs in dense environments increases the availability of gas-poor companions (e.g., \citealt{Vulcani2011_clusterSMF, Calvi2013_clusterSMF, Annunziatella2014_clusterSMF, van_der_Burg2020_clusterSMF}). High-mass field QGs may therefore experience proportionally more wet minor mergers, replenishing bluer stellar populations through direct accretion and star formation fueled by accreted gas (e.g., \citealt{DiMatteo2007_mergerSFR, DiMatteo2008_mergerSFR, Patton2013_mergerSFR, Patton2020_mergerSFR}).

In conclusion, the evolution of median stellar halo \UGrestS color gradients in high-mass (\highmass) field and cluster QGs over \zrangeS is more consistent with predictions of stellar halo assembly driven by minor mergers than by major mergers. Differences between environments may reflect variations in the radial redistribution of accreted material due to differing dynamical and gaseous conditions, variations in the relative incidence of wet and dry minor mergers, or both.

\subsection{Stellar Population Properties Underlying Stellar Halo Colors}\label{sec:discussion_FSPS}
Galaxy colors are subject to the age--metallicity--dust degeneracy, as older stellar populations, higher metallicities, and dust attenuation produce similarly red colors (e.g., \citealt{Worthey1994, Ferreras2000, Pozzetti2000, Idzi2005}). Color gradients can therefore reflect radial variations in any combination of these properties. Minor-merger accretion and outside-in environmental processing (i.e., stellar stripping and/or star formation suppression), two proposed drivers of stellar halo color evolution in QGs (Section \ref{sec:discussion_interpretation_environment}), are expected to produce distinct age and metallicity gradients \citep{Hirschmann(2015), Monachesi2019, Suess2020_colorgrad, Cannarozzo2023}.

Following the approach of previous studies (e.g., \citealt{Saglia2000, LaBarbera(2012), Marian2018, Lu2023}), we investigate stellar population property gradients by representing populations at different galactocentric radii with simple stellar population (SSP) models. Specifically, we model populations at the inner ($2R_e$) and outer ($10R_e$) boundaries of our stellar halo region to identify combinations of stellar halo age and metallicity gradients that can reproduce the observed evolution of stellar halo color gradients across our QG subsamples (Figure \ref{fig:RESULTS_halo_gradients}). We describe our methodology in Section \ref{sec:discussion_FSPS_METHOD} and discuss the resulting gradient constraints in Section \ref{sec:discussion_FSPS_RESULTS}.

\subsubsection{Modeling Stellar Population Property Gradients}\label{sec:discussion_FSPS_METHOD}
\begin{figure*}[ht]
\centering
\includegraphics[width=0.99\textwidth]{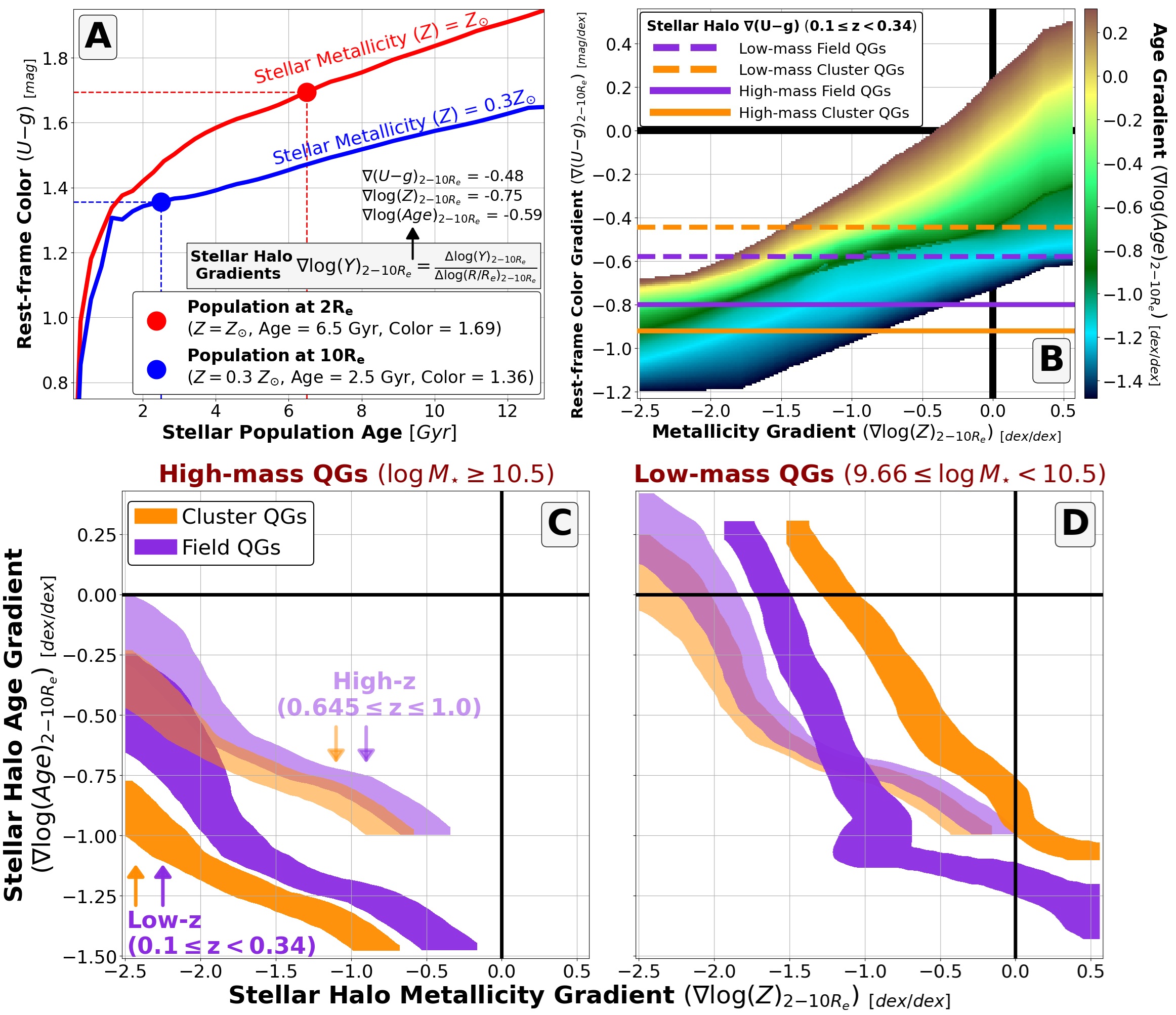}
\caption{Constraints on stellar halo age and metallicity gradients from SSP modeling of observed stellar halo color gradients. Panel A: Example of how two SSP models with varying stellar ages and metallicities representing stellar populations at $2R_e$ and $10R_e$ yield corresponding stellar halo color, age, and metallicity gradients. Panel B: Parameter space of stellar halo color, age, and metallicity gradient combinations generated by applying the approach illustrated in Panel A to over $10^5$ SSP models (Sec. \ref{sec:discussion_FSPS_METHOD}). Horizontal orange and purple lines indicate the observed median stellar halo color gradients of our four QG subsamples in the lowest-redshift bin (Figure \ref{fig:RESULTS_halo_gradients}). Panels C and D: Combinations of stellar halo age and metallicity gradients that reproduce the observed color gradients within their measurement uncertainties for high-mass (panel C) and low-mass QGs (panel D). Orange and purple bands represent cluster and field QGs, respectively, with lighter and darker shading corresponding to our highest- (\zfour) and lowest-redshift (\zone) bins. 
\label{fig:DISCUSSION_FSPS}}
\end{figure*}

We generate SSP models using the Flexible Stellar Population Synthesis code (\texttt{FSPS}; \citealt{Conroy2009_fsps, Conroy2010_fsps}), adopting a \cite{Chabrier2003} IMF and single-burst SFHs\footnote{Comparisons with models incorporating more complex SFHs would require additional observational constraints, such as those obtained through spatially resolved SED fitting of galaxy photometry over a broader wavelength range.} to isolate the effects of stellar age and metallicity variations on color gradients. We assume no dust attenuation ($A_V=0$), a reasonable approximation given the generally low dust content of QGs and its decline toward larger radii (e.g., \citealt{delgado2015, Feldmann2017_dust, Marian2018, Tacchella2018_dust}). For models of varying metallicities, we obtain rest-frame $u{-}g$ colors as a function of stellar age, hereafter referred to as color evolution tracks (red and blue curves in Panel A of Figure \ref{fig:DISCUSSION_FSPS}).

We approximate our stellar halo color gradients ($\nabla(U{-}g)_{2{-}10R_e}$; Eq. \ref{eq:colorgrad}) using the color difference between $2R_e$ and $10R_e$ divided by the logarithmic change in radius. We therefore assign an SSP model to each of these radii and vary their stellar ages and metallicities to construct corresponding sets of stellar halo color, age, and metallicity gradients. Panel A of Figure \ref{fig:DISCUSSION_FSPS} illustrates one such model combination, with the two highlighted points representing stellar populations of different ages and metallicities at $2R_e$ and $10R_e$. We perform this analysis for our lowest- and highest-redshift bins (\zoneS and \zfour) to investigate how the combinations of stellar age and metallicity gradients that reproduce our observed color gradients evolve over \zrange.

At $2R_e$, we adopt stellar ages of $3.0$ and $6.5$ Gyr for our highest- and lowest-redshift bins, respectively. These correspond to the median SED-derived ages of COSMOS2020 QGs spanning stellar mass and redshift ranges comparable to those of our sample \citep{COSMOS2020_2022, Weaver2023}. We assume solar metallicity ($Z=Z_\odot$) at $2R_e$, consistent with previous measurements of stellar metallicities in the inner regions of QGs (e.g., \citealt{LaBarbera(2012), Roman2018, Marian2018, Bevacqua2024, Cheng2024}). We model each redshift bin independently, without explicitly tracking the radial redistribution of stellar populations between epochs (e.g., \citealt{Loebman2016, Boecker2023}). For the stellar population at $10R_e$, we explore stellar ages from $0.5$ Gyr to the age of the Universe at each redshift bin midpoint ($z\sim0.82$ and $z\sim0.22$). At $10R_e$, we also sample metallicities spanning $-1.75\leq\log(Z/Z_\odot)\leq0.4$, guided by previous stellar population synthesis studies investigating radial variations in stellar metallicity in ETGs (e.g., \citealt{Saglia2000, LaBarbera(2012), Marian2018, Lu2023}). We sample stellar age and logarithmic metallicity in intervals of $0.005$ Gyr and $0.005$ dex, respectively, producing over $10^5$ model combinations per redshift bin.

For both redshift bins, we construct a three-dimensional parameter space of stellar halo color, age, and metallicity gradients, illustrated for our lowest-redshift bin in Panel B of Figure \ref{fig:DISCUSSION_FSPS}. Horizontal purple and orange lines in Panel B show the observed median stellar halo color gradients of our four QG subsamples at \zoneS (Figure \ref{fig:RESULTS_halo_gradients}). This parameter space illustrates the age--metallicity degeneracy, whereby a given stellar halo color gradient can be reproduced by multiple combinations of stellar age and metallicity gradients.

\subsubsection{Constraints on Stellar Halo Age and Metallicity Gradients}\label{sec:discussion_FSPS_RESULTS}
For each QG subsample in both redshift bins, we select SSP models that reproduce the observed stellar halo color gradients within their uncertainties. The shaded bands in Panels C and D of Figure \ref{fig:DISCUSSION_FSPS} show the corresponding combinations of stellar age and metallicity gradients for high- and low-mass QGs, respectively. Purple and orange bands represent field and cluster QGs, respectively, with faded and solid bands corresponding to our highest- and lowest-redshift bins.

Within our adopted model parameter space, the observed stellar halo color gradients of high-mass QGs require negative gradients in stellar age and metallicity across both environments and redshift bins, ruling out combinations involving flat or positive gradients in either property (Panel C of Figure \ref{fig:DISCUSSION_FSPS}). The permissible age and metallicity gradient combinations also shift toward more negative values over \zrangeS. This evolution is more pronounced in the permissible age gradient ranges, particularly in clusters, while the metallicity gradient ranges remain similar across redshift bins. At fixed age or metallicity gradient, high-mass cluster QGs require more negative values of the other gradient than their field counterparts. These constraints support the minor-merger-driven assembly scenario, whereby accretion of younger and/or lower-metallicity stars into QG outskirts establishes or enhances negative age, metallicity, and color gradients (Sections \ref{sec:discussion_interpretation_environment} and \ref{sec:discussion_hirschmann_mergers}). The more negative gradients required in high-mass cluster QGs compared to matched field QGs suggest a greater contribution from minor-merger accretion, consistent with their previously measured enhanced stellar halo growth \citep{Devin_P2}.

In contrast to high-mass QGs, the stellar halo color gradients of low-mass QGs can be reproduced by a broader range of stellar population property gradients, including flat and positive age or metallicity gradients (Panel D). These constraints are consistent with less pronounced replenishment of younger and/or more metal-poor stellar populations in low-mass QG outskirts than in those of their high-mass counterparts. This may reflect a reduced contribution from minor-merger accretion and/or merger-induced star formation to galaxy assembly in low-mass QGs (e.g., \citealt{Husko2023}). 

The environmental dependence of stellar age and metallicity gradient constraints in low-mass QGs changes over \zrange. At \zfour, permissible gradient combinations are similar between environments, extending toward slightly more positive values in field QGs (faded bands in Panel D). By \zone, this trend reverses and the separation between samples increases substantially (solid bands in Panel D). At this epoch, for a fixed age or metallicity gradient, low-mass cluster QGs require considerably more positive values of the other gradient than their field counterparts. These findings further support outside-in environmental processing in low-mass cluster QGs (Section \ref{sec:discussion_interpretation_environment}). Preferential stripping of younger and/or lower-metallicity stars in galaxy outskirts and outside-in suppression of residual star formation could drive stellar halo age and metallicity gradients toward more positive values, contributing to the observed color gradient evolution in low-mass cluster QGs.

In summary, our SSP modeling constrains the stellar population property gradients underlying QG stellar halo color evolution. Environmental differences in these constraints become more pronounced toward lower redshifts, particularly in low-mass QGs. High-mass QG color gradients rule out flat or positive gradients in either stellar age or metallicity across both environments and redshift bins. At fixed age or metallicity gradient, high-mass cluster QGs require more negative values of the other gradient than matched field QGs. In contrast, low-mass QG color gradients permit flat and positive stellar age or metallicity gradients. The environmental dependence of their permissible gradient combinations reverses over \zrangeS, shifting from slightly more positive values in field QGs at \zfourS to considerably more positive values in cluster QGs by \zone. These findings help constrain how minor-merger accretion and outside-in environmental processing may alter stellar population properties, driving the observed stellar mass and environmental dependencies of QG stellar halo color evolution (Sections \ref{sec:discussion_interpretation_environment} and \ref{sec:discussion_hirschmann_mergers}).

\subsection{Additional Processes and Methodological Caveats}\label{sec:discussion_additional_processes}
In addition to the interpretations presented in Sections \ref{sec:discussion_interpretation_environment}-\ref{sec:discussion_FSPS}, in this section we discuss additional effects that may contribute to the observed color profile evolution in QGs, as well as potential caveats associated with our methodology.

Progenitor bias (or the newcomer effect) refers to apparent evolution in QG properties (e.g., $R_e$) caused by recently quenched SFGs entering QG samples at lower redshifts \citep{Dokkum-1996-PB, Dokkum-2001-PB, Carollo-PB, Damjanov2019, angelo_p2_final}. These newcomers could drive QG samples toward bluer colors and more negative color gradients over time. The newcomer effect is expected to be minimal at higher \msS (\highmass; e.g., \citealt{Damjanov2022-pivot-PB, Angelo2024, Devin_P1}) and is therefore unlikely to drive our observed high-mass QG trends. However, it could contribute to the slightly reduced reddening at larger radii (Figure \ref{fig:RESULTS_radial_color_trends}) and stellar halo color gradients that become increasingly negative with time (Figure \ref{fig:RESULTS_halo_gradients}) in low-mass field QGs (\lowmass). In contrast, low-mass cluster QGs exhibit preferential reddening of their outskirts and develop more positive stellar halo color gradients over time, suggesting that progenitor bias is more likely to weaken than drive the observed trends in this subsample.

We treat the ICL as an additional source of background emission that must be removed to isolate the stellar halo light of individual cluster galaxies. Tests using simulated galaxies embedded in cluster regions of HSC-SSP images demonstrate that our masking, background subtraction, and profile extraction procedures effectively remove excess ICL emission and reliably recover faint $\mu$ levels out to $10R_e$ \citep{Devin_P2}. Comparisons of residual background colors between cluster and field QG images reveal only a small, non-evolving offset ($\sim0.04$ mag). Residual ICL contamination is therefore unlikely to explain the observed environmental differences in QG colors or their evolution (Figure \ref{fig:RESULTS_enviro_color_offset}).

Although dust reddens galaxy colors (e.g., \citealt{Puget-1989-dust, Riess2000-dust, Calzetti2001-dust}), we expect its impact on our observed trends to be minimal. Our sample contains only QGs, which generally contain substantially less dust than SFGs (e.g., \citealt{delgado2015, Feldmann2017_dust}). Moreover, previous studies have demonstrated that dust content in galaxies decreases substantially toward larger radii (e.g., \citealt{Wang2017_dust, Tacchella2018_dust, Giessen2024_dust, Lin2024_dust}). Dust reddening is therefore unlikely to significantly affect stellar halo colors over $2{-}10R_e$. Residual dust reddening in high-mass QG outskirts would reduce the observed color contrast with inner regions and weaken negative stellar halo color gradients. The generally lower dust content of low-mass QGs also makes dust an unlikely explanation for the preferential reddening of low-mass cluster QG outskirts and their increasingly positive stellar halo color gradients with time (Figures \ref{fig:RESULTS_radial_color_trends} and \ref{fig:RESULTS_halo_gradients}).

A caveat to our analysis in Section \ref{sec:discussion_FSPS} is that our photometric measurements are insufficient to independently constrain stellar age and metallicity gradients. We therefore adopt simplifying assumptions in our SSP modeling and explore a range of gradient combinations (Figure \ref{fig:DISCUSSION_FSPS}). Robust age and metallicity estimates would require integral field unit (IFU) spectroscopy or spatially resolved SED fitting using extensive multiband photometry (e.g., \citealt{Cutler2026}). Nevertheless, our modeling provides constraints on the permissible stellar halo age and metallicity gradients in QGs and their dependence on stellar mass, environment, and redshift.

\section{Summary and Conclusions}\label{main-sec:conclusions}

In this work, we investigate stellar halo assembly in quiescent galaxies (QGs) through the evolution of extended \UGrestS colors over \zrange, exploring their dependence on stellar mass and environment. Using deep $U+grizy$ imaging, we extract galaxy \UGrestS color profiles out to $10R_e$ (Sections \ref{sec:methods_image_corrections_galprime} and \ref{sec:methods_single_colorprof}) for a mass-complete sample of 88,441 field and 2,131 cluster QGs with \MrangeS from the combined CLAUDS and HSC-SSP datasets (Section \ref{sec:data_catalogues}; \citealt{Desprez2023}).

We study population trends in stellar halo assembly by analyzing the evolution of median \UGrestS color profiles (Section \ref{sec:methods_median_colorprof}) across cluster and field QG subsamples (bins of \msS and $z$; Table \ref{table:MZ_table}). We isolate the influence of cluster environments through comparisons with stellar mass- and redshift-matched field control samples (Section \ref{sec:methods_MZmatch}). We quantify the evolution in median color profiles across subsamples through measurements of integrated colors and color gradients within different radial regions, distinguishing between the evolution of inner galaxy regions ($R<2R_e$) and their extended stellar haloes ($2{-}10R_e$). To investigate the physical processes driving the observed stellar halo color evolution, we compare the stellar halo color gradients of high-mass QGs and their redshift evolution with predictions from cosmological simulations of galaxies with different merger histories. We also employ simple stellar population (SSP) modeling to explore the combinations of stellar halo age and metallicity gradients that can reproduce the observed color gradients across our QG subsamples.

Our main results are as follows:
\begin{enumerate}[left=0pt, nosep]

    \item Across all QG subsamples, median \UGrestS color profiles show that inner regions are redder than stellar haloes and that colors become progressively redder toward lower redshifts (Figure \ref{fig:RESULTS_colorprof_matrix}). Averaged over \zrange, high-mass QGs (\highmass) exhibit redder integrated colors (measured over $0{-}10R_e$; Eq. \ref{eq:integrated_color}) than low-mass QGs (\lowmass) by $0.13 \pm 0.01$ mag and $0.11 \pm 0.01$ mag in the cluster and field samples, respectively. Cluster QGs are redder than their \ms$+z$-matched field counterparts at all radii, with mean integrated color offsets of $0.15\pm0.02$ and $0.18\pm0.02$ mag in the low- and high-mass samples, respectively (Figure \ref{fig:RESULTS_enviro_color_offset}). Between \zfourS and \zone, these cluster--field color offsets increase by $\sim47\%$ and $\sim30\%$ in the low- and high-mass samples, respectively. 

    \item High-mass QGs exhibit greater reddening in their inner regions ($R<2R_e$) than in their stellar haloes ($2{-}10R_e$) over \zrange, with this difference increasing toward larger radii and being more pronounced in the field sample (Figure \ref{fig:RESULTS_radial_color_trends}). The outermost stellar halo regions ($6{-}10R_e$) of high-mass field QGs exhibit little to no color evolution. These trends indicate a greater buildup of bluer light in the stellar haloes of high-mass QGs than in inner regions, particularly in the field sample. Low-mass field QGs exhibit a similar but weaker decline in reddening toward larger radii. Conversely, low-mass cluster QGs exhibit progressively greater reddening toward larger radii, with their outermost stellar halo regions ($8{-}10R_e$) reddening by $\sim0.05$ mag more than their inner regions. 
    
    \item Median \UGrestS color gradients ($\nabla(U{-}g)$, Eq. \ref{eq:colorgrad}) measured within inner galaxy regions ($R<2R_e$; Figure \ref{fig:RESULTS_inner_gradients}) are consistently negative across all field and cluster QG subsamples ($\sim -0.10$ to $-0.19$ mag/dex). We find a weak stellar mass dependence, with high-mass QGs exhibiting inner region color gradients approximately $0.05{-}0.08$ mag/dex more negative than those of low-mass QGs, depending on the subsamples considered. However, within uncertainties, we find no significant dependence of inner region color gradients on redshift or environment over \zrange. 

    \item Stellar halo color gradients ($2{-}10R_e$; Figure \ref{fig:RESULTS_halo_gradients}) exhibit stronger dependencies on stellar mass, redshift, and environment than inner galaxy gradients. Averaged over \zrange, stellar halo color gradients of high-mass QGs are $\sim32\%$ and $\sim62\%$ more negative than those of low-mass QGs in the field and cluster samples, respectively. High-mass cluster QGs exhibit gradients that are, on average, $\sim 15\%$ more negative than those of matched field QGs. In contrast, the gradients of low-mass cluster QGs are $\sim 15\%$ more positive than those of their field counterparts. Stellar halo color gradients become increasingly negative toward lower redshifts in the high-mass cluster, high-mass field, and low-mass field QG subsamples, with estimated rates of evolution of $-0.065$, $-0.051$, and $-0.021$ \gradRate, respectively. Conversely, gradients in low-mass cluster QGs evolve toward more positive values over time ($\sim +0.021$ \gradRate).
    
    \item We compare stellar halo color gradient evolution in high-mass QGs with predictions from the cosmological simulations of \cite{Hirschmann(2015)} for minor- and major-merger-dominated stellar halo assembly histories (Figure \ref{fig:DISCUSSION_hirschmann}). Toward lower redshifts, the observed color gradient values in both environments approach the range predicted by minor-merger-dominated models at $z=0$ and increasingly diverge from the major-merger predictions. Both QG samples also evolve toward more negative color gradients over time, as predicted by the minor-merger models, whereas the major-merger models predict evolution toward more positive gradients. The agreement in both gradient values and the direction of gradient evolution favors minor-merger-driven stellar halo assembly in high-mass QGs over \zrange.
    
    \item Using SSP models from \texttt{FSPS}, we constrain the combinations of stellar halo age and metallicity gradients that reproduce our observed color gradients (Section \ref{sec:discussion_FSPS}; Figure \ref{fig:DISCUSSION_FSPS}). High-mass QGs require negative gradients in both stellar age and metallicity, with permissible combinations becoming more negative over \zrange. At fixed age or metallicity gradient, high-mass cluster QGs require more negative values of the other gradient than their field counterparts. Low-mass QGs permit a broader range of gradient combinations, including flat or positive stellar age or metallicity gradients. While constraints are similar between environments at \zfour, low-mass cluster QGs require considerably more positive gradient combinations than their field counterparts at \zone.

\end{enumerate}
\noindent

Our measurements of extended stellar halo colors provide insights into the drivers of QG stellar halo assembly \citep{Devin_P1, Devin_P2}. The evolution toward more negative stellar halo color gradients in high-mass QGs, their agreement with minor-merger model predictions, and our constraints on stellar age and metallicity gradients support a greater contribution from minor-merger accretion at higher stellar masses. The buildup of bluer stellar populations in QG outskirts may occur through direct accretion of younger and/or lower-metallicity stars, and sustained or rejuvenated star formation fueled by accreted gas. More negative color gradients and previously measured enhanced stellar halo growth in high-mass cluster QGs relative to matched field QGs \citep{Devin_P2} support a greater contribution from minor-merger accretion in dense environments. However, high-mass field QGs exhibit more negative color gradients than their cluster counterparts over $2{-}6R_e$, reversing the environmental trend observed over $2{-}10R_e$ and $4{-}10R_e$ (Figures \ref{fig:RESULTS_halo_gradients} and \ref{fig:APPENDIX_halo410}). This reversal may reflect environmental differences in the radial redistribution of accreted material due to differing dynamical and gaseous conditions, a greater relative incidence of wet minor mergers in field QGs, or both.

The increasing cluster--field color offsets toward lower redshifts suggest a growing cumulative impact of cluster-specific processes on galaxy stellar population properties, particularly in low-mass QGs. Unlike their field counterparts, low-mass cluster QGs exhibit preferential reddening of their outskirts and increasingly positive stellar halo color gradients over time. Our SSP modeling further supports this outside-in pattern of stellar population evolution, with low-mass cluster QGs requiring increasingly positive age and/or metallicity gradients relative to their field counterparts toward lower redshifts. Together with our previous findings of suppressed stellar halo growth in low-mass cluster QGs and reduced stellar halo luminosities in more massive host clusters for the lowest-mass QGs \citep{Devin_P2}, these results suggest a growing influence of environmental processes that preferentially strip stars and/or suppress residual star formation in QG outskirts over \zrange. These strong stellar mass and environmental dependencies highlight the importance of probing large galactocentric radii to investigate the physical processes driving galaxy assembly.

Deep multiband imaging from ongoing and upcoming surveys conducted with facilities such as Euclid \citep{Euclid_mission_intro}, the Vera C. Rubin Observatory \citep{RUBIN_2025}, and the Nancy Grace Roman Space Telescope \citep{Schlieder2024_ROMAN} will enable investigations of stellar halo assembly across substantially larger galaxy samples, higher redshifts, and a broader range of cosmic environments (e.g., voids, filaments, groups, and clusters; \citealt{hatamnia2025_CW, Hao2026_CW, Euclid_laigle_CW, Euclid_gouin_CW}). Incorporating extended radial measurements of galaxy morphology (e.g., ellipticity, position angle, and isophotal shape) will provide complementary structural constraints on galaxy merger histories and environmentally driven morphological evolution. Spatially resolved SED fitting of multiband photometric measurements within consecutive isophotal annuli (e.g., \citealt{Cutler2026}) will enable us to construct stellar mass surface density profiles, map radial variations in galaxy SFRs and SFHs, and constrain gradients in stellar population properties (e.g., age and metallicity). Together, these measurements will provide independent tests of our proposed stellar halo assembly scenarios and help quantify the contributions of different physical processes across cosmic web environments.

\section*{Acknowledgements}

The research of D.J.W., I.D., and M.S. is supported by the Natural Sciences and Engineering Research Council (NSERC) of Canada. We utilize computational resources from ACENET and The Digital Research Alliance of Canada. 

This work is based on data obtained and processed as part of the CFHT Large Area U-band Deep Survey (CLAUDS), which is a collaboration between astronomers from Canada, France, and China described in \cite{Sawicki(2019)}. CLAUDS data products can be accessed from \url{https://www.clauds.net}. CLAUDS is based on observations obtained with MegaPrime/MegaCam, a joint project of CFHT and CEA/DAPNIA, at the CFHT which is operated by the National Research Council (NRC) of Canada, the Institut National des Sciences de l'Univers of the Centre National de la Recherche Scientifique (CNRS) of France, and the University of Hawaii. CLAUDS uses data obtained in part through the Telescope Access Program (TAP), which has been funded by the National Astronomical Observatories, the Chinese Academy of Sciences, and the Special Fund for Astronomy from the Ministry of Finance of China. CLAUDS uses data products from TERAPIX and the Canadian Astronomy Data Centre (CADC) and was carried out using resources from Compute Canada and the Canadian Advanced Network For Astrophysical Research (CANFAR).

This paper is also based on data collected at the Subaru Telescope and retrieved from the Hyper Suprime-Cam (HSC) data archive system, which is operated by the Subaru Telescope and Astronomy Data Center (ADC) at the National Astronomical Observatory of Japan (NAOJ). Data analysis was in part carried out with the cooperation of the Center for Computational Astrophysics (CfCA), NAOJ. The HSC collaboration includes the astronomical communities of Japan and Taiwan, and Princeton University, USA. The HSC instrumentation and software were developed by NAOJ, the Kavli Institute for the Physics and Mathematics of the Universe (Kavli IPMU), the University of Tokyo, the High Energy Accelerator Research Organization (KEK), the Academia Sinica Institute for Astronomy and Astrophysics in Taiwan (ASIAA), and Princeton University.
\newline

\textit{Facilities:} Subaru Hyper Suprime-Cam, CFHT MegaPrime / MegaCam  \newline
\textit{Software:} GalPRIME \citep{new-harrison}, NumPy \citep{numpy}, SciPy \citep{scipy}, Astropy \citep{Astropy}, Photutils \citep{Bradley2022-photutils}, PetroFit \citep{petrofit}, Scikit-learn \citep{sklearn}, Matplotlib \citep{Hunter-matplotlib}, FSPS \citep{Conroy2009_fsps}, kcorrect \citep{kcorrect_package}
\appendix
\section{Effect of Stellar Halo Region Definition}\label{appendixA}

{\setlength{\tabcolsep}{10pt}
\begin{deluxetable*}{l|cc|cc}
\tablenum{2}
\tablecaption{Median stellar halo color gradients ($\nabla (U{-}g)_{rest}$; mag dex$^{-1}$) and $\pm1\sigma$ uncertainties for all field and cluster QG subsamples (\msS and redshift bin combinations). We provide gradients measured over our adopted stellar halo region of $2{-}10R_e$ (Section \ref{sec:methods_median_colorprof}), as well as over a more extended stellar halo region of $4{-}10R_e$ (Figure \ref{fig:APPENDIX_halo410}).}
\label{table:halograds}
\tablehead{
\colhead{Redshift Bins} \vline &
\multicolumn{2}{c}{\lowmass} \vline \vspace{-2mm}&
\multicolumn{2}{c}{\highmass} \\
&
\colhead{Cluster QGs} &
\colhead{Field QGs} \vline &
\colhead{Cluster QGs} &
\colhead{Field QGs}
}

\startdata
\multicolumn{1}{c}{} &
\multicolumn{4}{c}{\textbf{Stellar Halo = $2{-}10R_e$}} \\\hline
\zone   & -0.443 $\pm$ 0.02 & -0.580 $\pm$ 0.02 & -0.920 $\pm$ 0.04 & -0.799 $\pm$ 0.03  \\
\ztwo   & -0.465 $\pm$ 0.02 & -0.550 $\pm$ 0.02 & -0.826 $\pm$ 0.03 & -0.711 $\pm$ 0.03  \\
\zthree & -0.489 $\pm$ 0.02 & -0.520 $\pm$ 0.02 & -0.730 $\pm$ 0.03 & -0.646 $\pm$ 0.02  \\
\zfour  & -0.528 $\pm$ 0.02 & -0.495 $\pm$ 0.01 & -0.641 $\pm$ 0.03 & -0.579 $\pm$ 0.02  \\
\hline
\multicolumn{1}{c}{} &
\multicolumn{4}{c}{\textbf{Stellar Halo = $4{-}10R_e$}} \\\hline
\zone  & -0.615 $\pm$ 0.02 & -0.762 $\pm$ 0.03 & -1.290 $\pm$ 0.05 & -1.045 $\pm$ 0.04 \\
\ztwo  & -0.621 $\pm$ 0.02 & -0.751 $\pm$ 0.02 & -1.220 $\pm$ 0.04 & -0.935 $\pm$ 0.03 \\
\zthree & -0.669 $\pm$ 0.03 & -0.726 $\pm$ 0.02 & -1.117 $\pm$ 0.04 & -0.885 $\pm$ 0.03 \\
\zfour  & -0.699 $\pm$ 0.03 & -0.675 $\pm$ 0.02 & -1.001 $\pm$ 0.05 & -0.831 $\pm$ 0.03 \\
\enddata

\end{deluxetable*}
}

In this work, we adopt a stellar halo region spanning $2{-}10R_e$ to maintain consistency with our previous studies of galaxy stellar halo assembly \citep{Devin_P1, Devin_P2}, with this definition being initially motivated by theoretical studies of simulated galaxy stellar haloes (e.g., \citealt{Pillepich2014, Hirschmann(2015), Cook(2016), Merritt2020}). However, some fraction of the light at smaller radii within this range may instead arise from internal morphological components of galaxies that extend beyond $2R_e$ (e.g., stellar disks; \citealt{Trujillo(2020), Chamba2022}). This concern is partially mitigated by our focus on QGs, which are less likely than SFGs to host prominent extended stellar disks. Nevertheless, \cite{Gentile2025_euclid} find that QGs with $\log$\msS $> 9.5$ are more likely to host stellar disks in high-density environments than in the field over $0.25 < z < 1$. Therefore, a small contribution to the light (and hence the measured colors) within our adopted stellar halo region could originate from quiescent stellar disks or other internal morphological components extending to larger radii.

\begin{figure}[ht]
\centering
\includegraphics[width=0.47\textwidth]{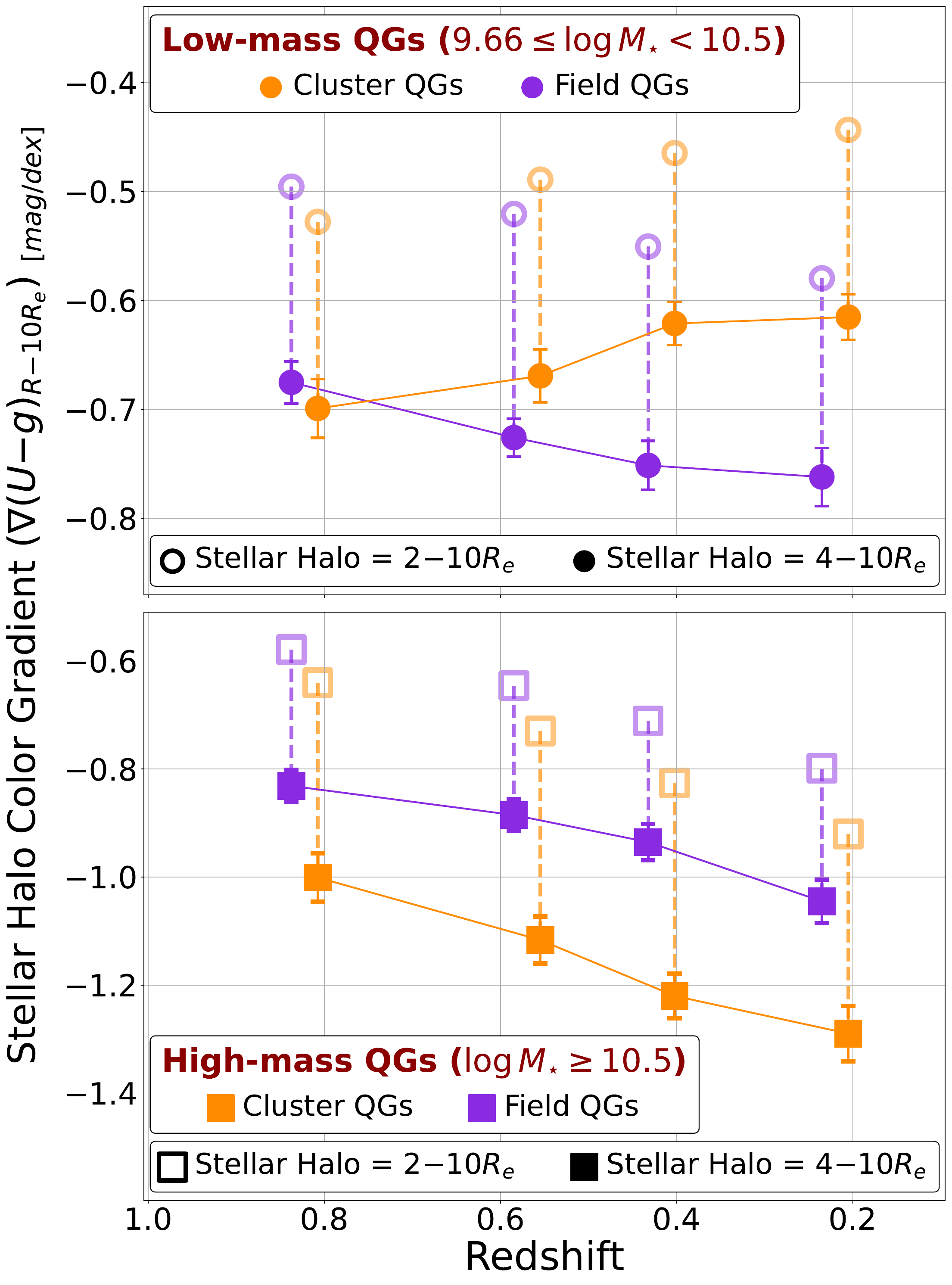}
\caption{Median stellar halo \UGrestS color gradients measured over a smaller stellar halo region confined to larger radii ($4{-}10R_e$). Top and bottom panels show low- and high-mass QG samples, respectively. In both panels, color gradients calculated over $4{-}10R_e$ are shown as solid colored symbols, while those calculated using our original adopted stellar halo definition of $2{-}10 R_e$ (Figure \ref{fig:RESULTS_halo_gradients}) are shown as faded, open-faced symbols connected by dashed vertical lines. 
\label{fig:APPENDIX_halo410}}
\end{figure}

To address this potential contamination and confirm that our results do not depend on our specific choice of stellar halo definition, we recalculate median stellar halo color gradients over a more extended region of $4{-}10R_e$ (solid-colored symbols in Figure \ref{fig:APPENDIX_halo410}). At these larger radii, the contribution from stellar disks or other internal morphological components is expected to be substantially reduced. Gradients calculated using our original stellar halo definition are shown as faded open-faced symbols in Figure \ref{fig:APPENDIX_halo410} for comparison. In Table \ref{table:halograds}, we provide median stellar halo color gradient values for all QG subsamples calculated over both stellar halo regions (i.e., $2{-}10R_e$ and $4{-}10R_e$).

In general, median stellar halo color gradients become more negative across all QG subsamples when restricting the stellar halo region to larger radii (compare faded open-faced symbols to solid-colored symbols in Figure \ref{fig:APPENDIX_halo410}). The gradients decrease by approximately $0.2{-}0.4$ mag/dex depending on the subsample, with larger changes at higher \ms. Beyond this overall shift, the only noticeable quantitative changes are slightly enhanced differences between high-mass cluster QGs and both low-mass cluster and matched field QGs. Using the more extended $4{-}10R_e$ stellar halo definition, high-mass cluster QGs exhibit stellar halo color gradients that are, on average, $77\%$ more negative than those of low-mass cluster QGs and $24\%$ more negative than those of matched field QGs, compared to $62\%$ and $15\%$, respectively, when using our adopted $2{-}10R_e$ stellar halo definition (Section \ref{sec:results2_halo}).

All other reported ratios and relative differences between cluster and field, or high- and low-mass QG subsamples (Section \ref{sec:results2_halo}), remain statistically consistent (within $\sim 1\sigma$) between the two stellar halo definitions. Thus, while restricting the analysis to $4{-}10R_e$ increases the magnitude of the measured stellar halo color gradients, it does not alter any of the primary trends or conclusions presented in this work.

\singlespace
\bibliography{master_bib}

@ARTICLE{Taylor2009,
       author = {{Taylor}, Edward N. and {Franx}, Marijn and {van Dokkum}, Pieter G. and {Bell}, Eric F. and {Brammer}, Gabriel B. and {Rudnick}, Gregory and {Wuyts}, Stijn and {Gawiser}, Eric and {Lira}, Paulina and {Urry}, C. Megan and et al.},
        title = "{The Rise of Massive Red Galaxies: The Color-Magnitude and Color-Stellar Mass Diagrams for z $_{phot}$ {\ensuremath{\lesssim}} 2 from the Multiwavelength Survey by Yale-Chile}",
      journal = {\apj},
         year = 2009,
        month = apr,
       volume = {694},
       number = {2},
        pages = {1171-1199},
          doi = {10.1088/0004-637X/694/2/1171},
archivePrefix = {arXiv},
       eprint = {0810.3459},
 primaryClass = {astro-ph},
       adsurl = {https://scixplorer.org/abs/2009ApJ...694.1171T}
}

@ARTICLE{Darvish2015,
       author = {{Darvish}, Behnam and {Mobasher}, Bahram and {Sobral}, David and {Scoville}, Nicholas and {Aragon-Calvo}, Miguel},
        title = "{A Comparative Study of Density Field Estimation for Galaxies: New Insights into the Evolution of Galaxies with Environment in COSMOS out to z{\ensuremath{\sim}}3}",
      journal = {\apj},
         year = 2015,
        month = jun,
       volume = {805},
       number = {2},
          eid = {121},
        pages = {121},
          doi = {10.1088/0004-637X/805/2/121},
archivePrefix = {arXiv},
       eprint = {1503.07879},
 primaryClass = {astro-ph.GA},
       adsurl = {https://scixplorer.org/abs/2015ApJ...805..121D}
}

@ARTICLE{Patton2013_mergerSFR,
       author = {{Patton}, David R. and {Torrey}, Paul and {Ellison}, Sara L. and {Mendel}, J. Trevor and {Scudder}, Jillian M.},
        title = "{Galaxy pairs in the Sloan Digital Sky Survey - VI. The orbital extent of enhanced star formation in interacting galaxies}",
      journal = {\mnras},
         year = 2013,
        month = jun,
       volume = {433},
       number = {1},
        pages = {L59-L63},
          doi = {10.1093/mnrasl/slt058},
archivePrefix = {arXiv},
       eprint = {1305.1595},
 primaryClass = {astro-ph.CO},
       adsurl = {https://ui.adsabs.harvard.edu/abs/2013MNRAS.433L..59P}
}

@ARTICLE{Patton2020_mergerSFR,
       author = {{Patton}, David R. and {Wilson}, Kieran D. and {Metrow}, Colin J. and {Ellison}, Sara L. and {Torrey}, Paul and {Brown}, Westley and {Hani}, Maan H. and {McAlpine}, Stuart and {Moreno}, Jorge and {Woo}, Joanna},
        title = "{Interacting galaxies in the IllustrisTNG simulations - I: Triggered star formation in a cosmological context}",
      journal = {\mnras},
         year = 2020,
        month = jun,
       volume = {494},
       number = {4},
        pages = {4969-4985},
          doi = {10.1093/mnras/staa913},
archivePrefix = {arXiv},
       eprint = {2003.00289},
 primaryClass = {astro-ph.GA},
       adsurl = {https://ui.adsabs.harvard.edu/abs/2020MNRAS.494.4969P}
}

@ARTICLE{DiMatteo2007_mergerSFR,
       author = {{Di Matteo}, P. and {Combes}, F. and {Melchior}, A.-L. and {Semelin}, B.},
        title = "{Star formation efficiency in galaxy interactions and mergers: a statistical study}",
      journal = {\aap},
         year = 2007,
        month = jun,
       volume = {468},
       number = {1},
        pages = {61-81},
          doi = {10.1051/0004-6361:20066959},
archivePrefix = {arXiv},
       eprint = {astro-ph/0703212},
 primaryClass = {astro-ph},
       adsurl = {https://ui.adsabs.harvard.edu/abs/2007A&A...468...61D}
}

@ARTICLE{DiMatteo2008_mergerSFR,
       author = {{Di Matteo}, P. and {Bournaud}, F. and {Martig}, M. and {Combes}, F. and {Melchior}, A.-L. and {Semelin}, B.},
        title = "{On the frequency, intensity, and duration of starburst episodes triggered by galaxy interactions and mergers}",
      journal = {\aap},
         year = 2008,
        month = dec,
       volume = {492},
       number = {1},
        pages = {31-49},
          doi = {10.1051/0004-6361:200809480},
archivePrefix = {arXiv},
       eprint = {0809.2592},
 primaryClass = {astro-ph},
       adsurl = {https://ui.adsabs.harvard.edu/abs/2008A&A...492...31D}
}

@ARTICLE{Vulcani2011_clusterSMF,
       author = {{Vulcani}, Benedetta and {Poggianti}, Bianca M. and {Arag{\'o}n-Salamanca}, Alfonso and {Fasano}, Giovanni and {Rudnick}, Gregory and {Valentinuzzi}, Tiziano and {Dressler}, Alan and {Bettoni}, Daniela and {Cava}, Antonio and {D'Onofrio}, Mauro and {Fritz}, Jacopo and {Moretti}, Alessia and {Omizzolo}, Alessandro and {Varela}, Jes{\'u}s},
        title = "{Galaxy stellar mass functions of different morphological types in clusters, and their evolution between z= 0.8 and 0}",
      journal = {\mnras},
         year = 2011,
        month = mar,
       volume = {412},
       number = {1},
        pages = {246-268},
          doi = {10.1111/j.1365-2966.2010.17904.x},
archivePrefix = {arXiv},
       eprint = {1010.4442},
 primaryClass = {astro-ph.CO},
       adsurl = {https://ui.adsabs.harvard.edu/abs/2011MNRAS.412..246V}
}

@ARTICLE{Annunziatella2014_clusterSMF,
       author = {{Annunziatella}, M. and {Biviano}, A. and {Mercurio}, A. and {Nonino}, M. and {Rosati}, P. and {Balestra}, I. and {Presotto}, V. and {Girardi}, M. and {Gobat}, R. and {Grillo}, C. and {Kelson}, D. and {Medezinski}, E. and {Postman}, M. and {Scodeggio}, M. and {Brescia}, M. and {Demarco}, R. and {Fritz}, A. and {Koekemoer}, A. and {Lemze}, D. and {Lombardi}, M. and {Sartoris}, B. and {Umetsu}, K. and {Vanzella}, E. and {Bradley}, L. and {Coe}, D. and {Donahue}, M. and {Infante}, L. and {Kuchner}, U. and {Maier}, C. and {Reg{\H{o}}s}, E. and {Verdugo}, M. and {Ziegler}, B.},
        title = "{CLASH-VLT: The stellar mass function and stellar mass density profile of the z = 0.44 cluster of galaxies MACS J1206.2-0847}",
      journal = {\aap},
         year = 2014,
        month = nov,
       volume = {571},
          eid = {A80},
        pages = {A80},
          doi = {10.1051/0004-6361/201424102},
archivePrefix = {arXiv},
       eprint = {1408.6356},
 primaryClass = {astro-ph.GA},
       adsurl = {https://ui.adsabs.harvard.edu/abs/2014A&A...571A..80A}
}

@ARTICLE{van_der_Burg2020_clusterSMF,
       author = {{van der Burg}, Remco F.~J. and {Rudnick}, Gregory and {Balogh}, Michael L. and {Muzzin}, Adam and {Lidman}, Chris and {Old}, Lyndsay J. and {Shipley}, Heath and {Gilbank}, David and {McGee}, Sean and {Biviano}, Andrea and {Cerulo}, Pierluigi and {Chan}, Jeffrey C.~C. and {Cooper}, Michael and {De Lucia}, Gabriella and {Demarco}, Ricardo and {Forrest}, Ben and {Gwyn}, Stephen and {Jablonka}, Pascale and {Kukstas}, Egidijus and {Marchesini}, Danilo and {Nantais}, Julie and {Noble}, Allison and {Pintos-Castro}, Irene and {Poggianti}, Bianca and {Reeves}, Andrew M.~M. and {Stefanon}, Mauro and {Vulcani}, Benedetta and {Webb}, Kristi and {Wilson}, Gillian and {Yee}, Howard and {Zaritsky}, Dennis},
        title = "{The GOGREEN Survey: A deep stellar mass function of cluster galaxies at 1.0 < z < 1.4 and the complex nature of satellite quenching}",
      journal = {\aap},
         year = 2020,
        month = jun,
       volume = {638},
          eid = {A112},
        pages = {A112},
          doi = {10.1051/0004-6361/202037754},
archivePrefix = {arXiv},
       eprint = {2004.10757},
 primaryClass = {astro-ph.GA},
       adsurl = {https://ui.adsabs.harvard.edu/abs/2020A&A...638A.112V}
}

@ARTICLE{Calvi2013_clusterSMF,
       author = {{Calvi}, Rosa and {Poggianti}, Bianca M. and {Vulcani}, Benedetta and {Fasano}, Giovanni},
        title = "{The impact of global environment on galaxy mass functions at low redshift}",
      journal = {\mnras},
         year = 2013,
        month = jul,
       volume = {432},
       number = {4},
        pages = {3141-3152},
          doi = {10.1093/mnras/stt667},
archivePrefix = {arXiv},
       eprint = {1304.3124},
 primaryClass = {astro-ph.CO},
       adsurl = {https://ui.adsabs.harvard.edu/abs/2013MNRAS.432.3141C}
}

@ARTICLE{Chen2024_enviro,
       author = {{Chen}, Hongxing and {Xie}, Lizhi and {Wang}, Jie and {Hu}, Wenkai and {De Lucia}, Gabriella and {Fontanot}, Fabio and {Hirschamnn}, Michaela},
        title = "{Environmental effects on satellite galaxies from the perspective of cold gas}",
      journal = {\mnras},
         year = 2024,
        month = feb,
       volume = {528},
       number = {2},
        pages = {2451-2463},
          doi = {10.1093/mnras/stae162},
archivePrefix = {arXiv},
       eprint = {2401.07158},
 primaryClass = {astro-ph.GA},
       adsurl = {https://ui.adsabs.harvard.edu/abs/2024MNRAS.528.2451C}
}

@ARTICLE{Murante2007,
       author = {{Murante}, Giuseppe and {Giovalli}, Martina and {Gerhard}, Ortwin and {Arnaboldi}, Magda and {Borgani}, Stefano and {Dolag}, Klaus},
        title = "{The importance of mergers for the origin of intracluster stars in cosmological simulations of galaxy clusters}",
      journal = {\mnras},
         year = 2007,
        month = may,
       volume = {377},
       number = {1},
        pages = {2-16},
          doi = {10.1111/j.1365-2966.2007.11568.x},
archivePrefix = {arXiv},
       eprint = {astro-ph/0701925},
 primaryClass = {astro-ph},
       adsurl = {https://ui.adsabs.harvard.edu/abs/2007MNRAS.377....2M}
}

@ARTICLE{Mihos2003,
       author = {{Mihos}, Chris},
        title = "{Interactions and Mergers of Cluster Galaxies}",
      journal = {arXiv e-prints},
         year = 2003,
        month = may,
          eid = {astro-ph/0305512},
        pages = {astro-ph/0305512},
          doi = {10.48550/arXiv.astro-ph/0305512},
archivePrefix = {arXiv},
       eprint = {astro-ph/0305512},
 primaryClass = {astro-ph},
       adsurl = {https://scixplorer.org/abs/2003astro.ph..5512M}
}

@ARTICLE{Taylor2017,
       author = {{Taylor}, Philip and {Kobayashi}, Chiaki},
        title = "{The metallicity and elemental abundance gradients of simulated galaxies and their environmental dependence}",
      journal = {\mnras},
         year = 2017,
        month = nov,
       volume = {471},
       number = {4},
        pages = {3856-3870},
          doi = {10.1093/mnras/stx1860},
archivePrefix = {arXiv},
       eprint = {1707.06488},
 primaryClass = {astro-ph.GA},
       adsurl = {https://ui.adsabs.harvard.edu/abs/2017MNRAS.471.3856T}
}

@ARTICLE{Matteo2009,
       author = {{Di Matteo}, P. and {Pipino}, A. and {Lehnert}, M.~D. and {Combes}, F. and {Semelin}, B.},
        title = "{On the survival of metallicity gradients to major dry-mergers}",
      journal = {\aap},
         year = 2009,
        month = may,
       volume = {499},
       number = {2},
        pages = {427-437},
          doi = {10.1051/0004-6361/200911715},
archivePrefix = {arXiv},
       eprint = {0903.2846},
 primaryClass = {astro-ph.CO},
       adsurl = {https://ui.adsabs.harvard.edu/abs/2009A&A...499..427D}
}

@ARTICLE{Saglia2000,
       author = {{Saglia}, R.~P. and {Maraston}, C. and {Greggio}, L. and {Bender}, R. and {Ziegler}, B.},
        title = "{The evolution of the color gradients of early-type cluster galaxies}",
      journal = {\aap},
         year = 2000,
        month = aug,
       volume = {360},
        pages = {911-934},
          doi = {10.48550/arXiv.astro-ph/0007038},
archivePrefix = {arXiv},
       eprint = {astro-ph/0007038},
 primaryClass = {astro-ph},
       adsurl = {https://ui.adsabs.harvard.edu/abs/2000A&A...360..911S}
}

@ARTICLE{Cheng2024,
       author = {{Cheng}, Chloe M. and {Kriek}, Mariska and {Beverage}, Aliza G. and {van der Wel}, Arjen and {Bezanson}, Rachel and {D'Eugenio}, Francesco and {Franx}, Marijn and {Mancera Pi{\~n}a}, Pavel E. and {Nersesian}, Angelos and {Slob}, Martje and {Suess}, Katherine A. and {van Dokkum}, Pieter G. and {Wu}, Po-Feng and {Gallazzi}, Anna and {Zibetti}, Stefano},
        title = "{Age and metal gradients in massive quiescent galaxies at 0.6 {\ensuremath{\lesssim}} z {\ensuremath{\lesssim}} 1.0: implications for quenching and assembly histories}",
      journal = {\mnras},
         year = 2024,
        month = aug,
       volume = {532},
       number = {3},
        pages = {3604-3623},
          doi = {10.1093/mnras/stae1739},
archivePrefix = {arXiv},
       eprint = {2407.10974},
 primaryClass = {astro-ph.GA},
       adsurl = {https://ui.adsabs.harvard.edu/abs/2024MNRAS.532.3604C}
}

@ARTICLE{Harrold2026_rejuve,
       author = {{Harrold}, Jimi E. and {Almaini}, Omar and {Pearce}, Frazer R. and {Yates}, Robert M. and {Maltby}, Dave and {Rowlands}, Kate and {Wild}, Vivienne and {Skarbinski}, Maya and {de Lisle}, Thomas},
        title = "{The role of mergers and rejuvenation in the buildup of the quiescent population at cosmic noon}",
      journal = {\mnras},
         year = 2026,
        month = jan,
       volume = {545},
       number = {3},
          eid = {staf2191},
        pages = {staf2191},
          doi = {10.1093/mnras/staf2191},
archivePrefix = {arXiv},
       eprint = {2512.14599},
 primaryClass = {astro-ph.GA},
       adsurl = {https://ui.adsabs.harvard.edu/abs/2026MNRAS.545f2191H}
}

@ARTICLE{DeLucia2026_rejuve,
       author = {{De Lucia}, Gabriella and {Xie}, Lizhi and {Hirschmann}, Michaela and {Fontanot}, Fabio},
        title = "{Where giants dwell: Probing the environments of early massive quiescent galaxies}",
      journal = {\aap},
         year = 2026,
        month = mar,
       volume = {708},
          eid = {A54},
        pages = {A54},
          doi = {10.1051/0004-6361/202557912},
archivePrefix = {arXiv},
       eprint = {2511.08674},
 primaryClass = {astro-ph.GA},
       adsurl = {https://ui.adsabs.harvard.edu/abs/2026A&A...708A..54D}
}

@ARTICLE{Remus2025_rejuve,
       author = {{Remus}, Rhea-Silvia and {Kimmig}, Lucas C.},
        title = "{Relight the Candle: What Happens to High-redshift Massive Quenched Galaxies}",
      journal = {\apj},
         year = 2025,
        month = mar,
       volume = {982},
       number = {1},
          eid = {30},
        pages = {30},
          doi = {10.3847/1538-4357/ad8b4b},
archivePrefix = {arXiv},
       eprint = {2310.16089},
 primaryClass = {astro-ph.GA},
       adsurl = {https://ui.adsabs.harvard.edu/abs/2025ApJ...982...30R}
}

@ARTICLE{Pozzetti2000,
       author = {{Pozzetti}, L. and {Mannucci}, F.},
        title = "{Extremely red galaxies: age and dust degeneracy solved?}",
      journal = {\mnras},
         year = 2000,
        month = sep,
       volume = {317},
       number = {1},
        pages = {L17-L21},
          doi = {10.1046/j.1365-8711.2000.03829.x},
archivePrefix = {arXiv},
       eprint = {astro-ph/0006430},
 primaryClass = {astro-ph},
       adsurl = {https://ui.adsabs.harvard.edu/abs/2000MNRAS.317L..17P}
}

@ARTICLE{Worthey1994,
       author = {{Worthey}, Guy},
        title = "{Comprehensive Stellar Population Models and the Disentanglement of Age and Metallicity Effects}",
      journal = {\apjs},
         year = 1994,
        month = nov,
       volume = {95},
        pages = {107},
          doi = {10.1086/192096},
       adsurl = {https://ui.adsabs.harvard.edu/abs/1994ApJS...95..107W}
}

@INPROCEEDINGS{Idzi2005,
       author = {{Idzi}, R. and {Ferguson}, H. and {Somerville}, R.},
        title = "{Breaking the Age-Dust-Metallicity Degeneracy via Spitzer IRAC Colors and Semi-Analytic Models}",
    booktitle = {AAS Meeting Abstracts},
         year = 2005,
       volume = {207},
        month = dec,
          eid = {63.37},
        pages = {63.37},
       adsurl = {https://ui.adsabs.harvard.edu/abs/2005AAS...207.6337I}
}

@ARTICLE{Cui2024,
       author = {{Cui}, Qifan and {Zhao}, Pinsong and {Liu}, F.~S.},
        title = "{Massive Quiescent Disk Galaxies at 0.5 {\ensuremath{\leq}} z {\ensuremath{\leq}} 1 in CANDELS: Color Gradients and Likely Origin}",
      journal = {\apj},
         year = 2024,
        month = sep,
       volume = {973},
       number = {1},
          eid = {52},
        pages = {52},
          doi = {10.3847/1538-4357/ad6321},
archivePrefix = {arXiv},
       eprint = {2407.17180},
 primaryClass = {astro-ph.GA},
       adsurl = {https://ui.adsabs.harvard.edu/abs/2024ApJ...973...52C}
}

@ARTICLE{Wang2017_dust,
       author = {{Wang}, Weichen and {Faber}, S.~M. and {Liu}, F.~S. and {Guo}, Yicheng and {Pacifici}, Camilla and {Koo}, David C. and {Kassin}, Susan A. and {Mao}, Shude and {Fang}, Jerome J. and {Chen}, Zhu and {Koekemoer}, Anton M. and {Kocevski}, Dale D. and {Ashby}, M.~L.~N.},
        title = "{UVI colour gradients of 0.4 < z < 1.4 star-forming main-sequence galaxies in CANDELS: dust extinction and star formation profiles}",
      journal = {\mnras},
         year = 2017,
        month = aug,
       volume = {469},
       number = {4},
        pages = {4063-4082},
          doi = {10.1093/mnras/stx1148},
archivePrefix = {arXiv},
       eprint = {1705.05404},
 primaryClass = {astro-ph.GA},
       adsurl = {https://ui.adsabs.harvard.edu/abs/2017MNRAS.469.4063W}
}

@ARTICLE{Lin2024_dust,
       author = {{Lin}, Lin and {Shen}, Shiyin and {Yesuf}, Hassen M. and {Mao}, Ye-Wei and {Hao}, Lei},
        title = "{Radial Profiles of {\ensuremath{\Sigma}}$_{*}$, {\ensuremath{\Sigma}}$_{SFR}$, Gas Metallicity, and Their Correlations across the Galactic Mass─Size Plane}",
      journal = {\apj},
         year = 2024,
        month = dec,
       volume = {977},
       number = {2},
          eid = {175},
        pages = {175},
          doi = {10.3847/1538-4357/ad8a61},
archivePrefix = {arXiv},
       eprint = {2410.16651},
 primaryClass = {astro-ph.GA},
       adsurl = {https://ui.adsabs.harvard.edu/abs/2024ApJ...977..175L}
}

@ARTICLE{Chang2006,
       author = {{Chang}, Ruixiang and {Gallazzi}, Anna and {Kauffmann}, Guinevere and {Charlot}, St{\'e}phane and {Ivezi{\'c}}, {\v{Z}}eljko and {Brinchmann}, Jarle and {Heckman}, Timothy M.},
        title = "{The colours of elliptical galaxies}",
      journal = {\mnras},
         year = 2006,
        month = mar,
       volume = {366},
       number = {3},
        pages = {717-726},
          doi = {10.1111/j.1365-2966.2005.09778.x},
archivePrefix = {arXiv},
       eprint = {astro-ph/0502117},
 primaryClass = {astro-ph},
       adsurl = {https://ui.adsabs.harvard.edu/abs/2006MNRAS.366..717C}
}

@ARTICLE{Conroy2009_fsps,
       author = {{Conroy}, Charlie and {Gunn}, James E. and {White}, Martin},
        title = "{The Propagation of Uncertainties in Stellar Population Synthesis Modeling. I. The Relevance of Uncertain Aspects of Stellar Evolution and the Initial Mass Function to the Derived Physical Properties of Galaxies}",
      journal = {\apj},
         year = 2009,
        month = jul,
       volume = {699},
       number = {1},
        pages = {486-506},
          doi = {10.1088/0004-637X/699/1/486},
archivePrefix = {arXiv},
       eprint = {0809.4261},
 primaryClass = {astro-ph},
       adsurl = {https://ui.adsabs.harvard.edu/abs/2009ApJ...699..486C}
}

@ARTICLE{Monachesi2019,
       author = {{Monachesi}, Antonela and {G{\'o}mez}, Facundo A. and {Grand}, Robert J.~J. and {Simpson}, Christine M. and {Kauffmann}, Guinevere and {Bustamante}, Sebasti{\'a}n and {Marinacci}, Federico and {Pakmor}, R{\"u}diger and {Springel}, Volker and {Frenk}, Carlos S. and {White}, Simon D.~M. and {Tissera}, Patricia B.},
        title = "{The Auriga stellar haloes: connecting stellar population properties with accretion and merging history}",
      journal = {\mnras},
         year = 2019,
        month = may,
       volume = {485},
       number = {2},
        pages = {2589-2616},
          doi = {10.1093/mnras/stz538},
archivePrefix = {arXiv},
       eprint = {1804.07798},
 primaryClass = {astro-ph.GA},
       adsurl = {https://ui.adsabs.harvard.edu/abs/2019MNRAS.485.2589M}
}

@ARTICLE{Conroy2010_fsps,
       author = {{Conroy}, Charlie and {Gunn}, James E.},
        title = "{The Propagation of Uncertainties in Stellar Population Synthesis Modeling. III. Model Calibration, Comparison, and Evaluation}",
      journal = {\apj},
         year = 2010,
        month = apr,
       volume = {712},
       number = {2},
        pages = {833-857},
          doi = {10.1088/0004-637X/712/2/833},
archivePrefix = {arXiv},
       eprint = {0911.3151},
 primaryClass = {astro-ph.CO},
       adsurl = {https://ui.adsabs.harvard.edu/abs/2010ApJ...712..833C}
}

@ARTICLE{Feldmann2017_dust,
       author = {{Feldmann}, Robert and {Quataert}, Eliot and {Hopkins}, Philip F. and {Faucher-Gigu{\`e}re}, Claude-Andr{\'e} and {Kere{\v{s}}}, Du{\v{s}}an},
        title = "{Colours, star formation rates and environments of star-forming and quiescent galaxies at the cosmic noon}",
      journal = {\mnras},
         year = 2017,
        month = sep,
       volume = {470},
       number = {1},
        pages = {1050-1072},
          doi = {10.1093/mnras/stx1120},
archivePrefix = {arXiv},
       eprint = {1610.02411},
 primaryClass = {astro-ph.GA},
       adsurl = {https://ui.adsabs.harvard.edu/abs/2017MNRAS.470.1050F}
}

@ARTICLE{Giessen2024_dust,
       author = {{van der Giessen}, S.~A. and {Matsumoto}, K. and {Relano}, M. and {De Looze}, I. and {Romano}, L. and {Hirashita}, H. and {Nagamine}, K. and {Baes}, M. and {Palla}, M. and {Hou}, K.~C. and {Faesi}, C.},
        title = "{Radial properties of dust in galaxies: Comparison between observations and isolated galaxy simulations}",
      journal = {\aap},
         year = 2024,
        month = dec,
       volume = {692},
          eid = {A39},
        pages = {A39},
          doi = {10.1051/0004-6361/202451988},
archivePrefix = {arXiv},
       eprint = {2410.21430},
 primaryClass = {astro-ph.GA},
       adsurl = {https://ui.adsabs.harvard.edu/abs/2024A&A...692A..39V}
}

@ARTICLE{Szomoru2011_colorgrad,
       author = {{Szomoru}, Daniel and {Franx}, Marijn and {Bouwens}, Rychard J. and {van Dokkum}, Pieter G. and {Labb{\'e}}, Ivo and {Illingworth}, Garth D. and {Trenti}, Michele},
        title = "{Morphological Evolution of Galaxies from Ultra-deep Hubble Space Telescope Wide Field Camera 3 Imaging: The Hubble Sequence at z \raisebox{-0.5ex}\textasciitilde 2}",
      journal = {\apjl},
         year = 2011,
        month = jul,
       volume = {735},
       number = {1},
          eid = {L22},
        pages = {L22},
          doi = {10.1088/2041-8205/735/1/L22},
archivePrefix = {arXiv},
       eprint = {1106.1641},
 primaryClass = {astro-ph.CO},
       adsurl = {https://ui.adsabs.harvard.edu/abs/2011ApJ...735L..22S}
}

@ARTICLE{Barbera2010_colorgrad_inner,
       author = {{La Barbera}, F. and {De Carvalho}, R.~R. and {De La Rosa}, I.~G. and {Gal}, R.~R. and {Swindle}, R. and {Lopes}, P.~A.~A.},
        title = "{Spider. IV. Optical and Near-infrared Color Gradients in Early-type Galaxies: New Insight into Correlations with Galaxy Properties}",
      journal = {\aj},
         year = 2010,
        month = nov,
       volume = {140},
       number = {5},
        pages = {1528-1556},
          doi = {10.1088/0004-6256/140/5/1528},
archivePrefix = {arXiv},
       eprint = {1006.4056},
 primaryClass = {astro-ph.CO},
       adsurl = {https://ui.adsabs.harvard.edu/abs/2010AJ....140.1528L}
}

@ARTICLE{Bell2004,
       author = {{Bell}, Eric F. and {Wolf}, Christian and {Meisenheimer}, Klaus and {Rix}, Hans-Walter and {Borch}, Andrea and {Dye}, Simon and {Kleinheinrich}, Martina and {Wisotzki}, Lutz and {McIntosh}, Daniel H.},
        title = "{Nearly 5000 Distant Early-Type Galaxies in COMBO-17: A Red Sequence and Its Evolution since z\raisebox{-0.5ex}\textasciitilde1}",
      journal = {\apj},
         year = 2004,
        month = jun,
       volume = {608},
       number = {2},
        pages = {752-767},
          doi = {10.1086/420778},
archivePrefix = {arXiv},
       eprint = {astro-ph/0303394},
 primaryClass = {astro-ph},
       adsurl = {https://ui.adsabs.harvard.edu/abs/2004ApJ...608..752B}
}

@ARTICLE{Barbera2009,
       author = {{La Barbera}, F. and {de Carvalho}, R.~R.},
        title = "{The Origin of Color Gradients in Early-Type Systems and their Compactness at High-z}",
      journal = {\apjl},
         year = 2009,
        month = jul,
       volume = {699},
       number = {2},
        pages = {L76-L79},
          doi = {10.1088/0004-637X/699/2/L76},
archivePrefix = {arXiv},
       eprint = {0905.0791},
 primaryClass = {astro-ph.CO},
       adsurl = {https://ui.adsabs.harvard.edu/abs/2009ApJ...699L..76L}
}

@ARTICLE{Marian2018,
       author = {{Marian}, V. and {Ziegler}, B. and {Kuchner}, U. and {Verdugo}, M.},
        title = "{Color gradients reflect an inside-out growth in early-type galaxies of the cluster MACS J1206.2-0847}",
      journal = {\aap},
         year = 2018,
        month = sep,
       volume = {617},
          eid = {A34},
        pages = {A34},
          doi = {10.1051/0004-6361/201832750},
archivePrefix = {arXiv},
       eprint = {1806.10625},
 primaryClass = {astro-ph.GA},
       adsurl = {https://ui.adsabs.harvard.edu/abs/2018A&A...617A..34M}
}

@ARTICLE{Liao2023,
       author = {{Liao}, Li-Wen and {Cooper}, Andrew P.},
        title = "{Colour gradients of low-redshift galaxies in the DESI Legacy Imaging Survey}",
      journal = {\mnras},
         year = 2023,
        month = jan,
       volume = {518},
       number = {3},
        pages = {3999-4023},
          doi = {10.1093/mnras/stac3327},
archivePrefix = {arXiv},
       eprint = {2209.14166},
 primaryClass = {astro-ph.GA},
       adsurl = {https://ui.adsabs.harvard.edu/abs/2023MNRAS.518.3999L}
}

@ARTICLE{Gonzalez-Perez2011,
       author = {{Gonzalez-Perez}, V. and {Castander}, F.~J. and {Kauffmann}, G.},
        title = "{Colour gradients within SDSS DR7 galaxies: hints of recent evolution}",
      journal = {\mnras},
         year = 2011,
        month = feb,
       volume = {411},
       number = {2},
        pages = {1151-1166},
          doi = {10.1111/j.1365-2966.2010.17744.x},
archivePrefix = {arXiv},
       eprint = {1008.2354},
 primaryClass = {astro-ph.CO},
       adsurl = {https://ui.adsabs.harvard.edu/abs/2011MNRAS.411.1151G}
}

@ARTICLE{Krick2007,
       author = {{Krick}, J.~E. and {Bernstein}, R.~A.},
        title = "{Diffuse Optical Light in Galaxy Clusters. II. Correlations with Cluster Properties}",
      journal = {\aj},
         year = 2007,
        month = aug,
       volume = {134},
       number = {2},
        pages = {466-493},
          doi = {10.1086/518787},
archivePrefix = {arXiv},
       eprint = {0704.1664},
 primaryClass = {astro-ph},
       adsurl = {https://ui.adsabs.harvard.edu/abs/2007AJ....134..466K}
}

@ARTICLE{Chan2021,
       author = {{Chan}, Jeffrey C.~C. and {Wilson}, Gillian and {Balogh}, Michael and {Rudnick}, Gregory and {van der Burg}, Remco F.~J. and {Muzzin}, Adam and {Webb}, Kristi A. and {Biviano}, Andrea and {Cerulo}, Pierluigi and {Cooper}, M.~C. and {De Lucia}, Gabriella and {Demarco}, Ricardo and {Forrest}, Ben and {Jablonka}, Pascale and {Lidman}, Chris and {McGee}, Sean L. and {Nantais}, Julie and {Old}, Lyndsay and {Pintos-Castro}, Irene and {Poggianti}, Bianca and {Reeves}, Andrew M.~M. and {Vulcani}, Benedetta and {Yee}, Howard K.~C. and {Zaritsky}, Dennis},
        title = "{The GOGREEN Survey: Evidence of an Excess of Quiescent Disks in Clusters at 1.0}",
      journal = {\apj},
         year = 2021,
        month = oct,
       volume = {920},
       number = {1},
          eid = {32},
        pages = {32},
          doi = {10.3847/1538-4357/ac1117},
archivePrefix = {arXiv},
       eprint = {2107.03403},
 primaryClass = {astro-ph.GA},
       adsurl = {https://ui.adsabs.harvard.edu/abs/2021ApJ...920...32C}
}

@ARTICLE{phosphoros,
       author = {{Euclid Collaboration: Tucci} and {Paltani}, S. and {Hartley}, W.~G. and {Dubath}, F. and {Morisset}, N. and {Bolzonella}, M. and {Fotopoulou}, S. and {Tarsitano}, F. and {Saulder}, C. and {Pozzetti}, L. and {Enia}, A. and {Kang}, Y. and {Degaudenzi}, H. and {Saglia}, R. and {Salvato}, M. and {Ilbert}, O. and {Stanford}, S.~A. and {Roster}, W. and {Castander}, F.~J. and {Humphrey}, A. and {Landt}, H. and {Selwood}, M. and {Stevens}, G. and {Aghanim}, N. and {Altieri}, B. and {Amara}, A. and {Andreon}, S. and {Auricchio}, N. and {Aussel}, H. and {Baccigalupi}, C. and {Baldi}, M. and {Balestra}, A. and {Bardelli}, S. and {Battaglia}, P. and {Belikov}, A.~N. and {Bernardeau}, F. and {Biviano}, A. and {Bonchi}, A. and {Branchini}, E. and {Brescia}, M. and {Brinchmann}, J. and {Camera}, S. and {Ca{\~n}as-Herrera}, G. and {Capobianco}, V. and {Carbone}, C. and {Carretero}, J. and {Casas}, S. and {Castellano}, M. and {Castignani}, G. and {Cavuoti}, S. and {Chambers}, K.~C. and {Cimatti}, A. and {Colodro-Conde}, C. and {Congedo}, G. and {Conselice}, C.~J. and {Conversi}, L. and {Copin}, Y. and {Courbin}, F. and {Courtois}, H.~M. and {Cropper}, M. and {Da Silva}, A. and {De Lucia}, G. and {Di Giorgio}, A.~M. and {Dole}, H. and {Duncan}, C.~A.~J. and {Dupac}, X. and {Ealet}, A. and {Escoffier}, S. and {Fabricius}, M. and {Farina}, M. and {Farinelli}, R. and {Ferriol}, S. and {Finelli}, F. and {Fourmanoit}, N. and {Frailis}, M. and {Franceschi}, E. and {Fumana}, M. and {Galeotta}, S. and {George}, K. and {Gillard}, W. and {Gillis}, B. and {Giocoli}, C. and {G{\'o}mez-Alvarez}, P. and {Gracia-Carpio}, J. and {Granett}, B.~R. and {Grazian}, A. and {Grupp}, F. and {Haugan}, S.~V.~H. and {Hoar}, J. and {Hoekstra}, H. and {Holmes}, W. and {Hook}, I.~M. and {Hormuth}, F. and {Hornstrup}, A. and {Hudelot}, P. and {Jahnke}, K. and {Jhabvala}, M. and {Joachimi}, B. and {Keih{\"a}nen}, E. and {Kermiche}, S. and {Kiessling}, A. and {Kilbinger}, M. and {Kubik}, B. and {K{\"u}mmel}, M. and {Kunz}, M. and {Kurki-Suonio}, H. and {Le Boulc'h}, Q. and {Le Brun}, A.~M.~C. and {Le Mignant}, D. and {Liebing}, P. and {Ligori}, S. and {Lilje}, P.~B. and {Lindholm}, V. and {Lloro}, I. and {Mainetti}, G. and {Maino}, D. and {Maiorano}, E. and {Mansutti}, O. and {Marcin}, S. and {Marggraf}, O. and {Martinelli}, M. and {Martinet}, N. and {Marulli}, F. and {Massey}, R. and {Masters}, D.~C. and {Maurogordato}, S. and {McCracken}, H.~J. and {Medinaceli}, E. and {Mei}, S. and {Melchior}, M. and {Mellier}, Y. and {Meneghetti}, M. and {Merlin}, E. and {Meylan}, G. and {Mora}, A. and {Moresco}, M. and {Moscardini}, L. and {Nakajima}, R. and {Neissner}, C. and {Niemi}, S.-M. and {Nightingale}, J.~W. and {Padilla}, C. and {Pasian}, F. and {Pedersen}, K. and {Percival}, W.~J. and {Pettorino}, V. and {Pires}, S. and {Polenta}, G. and {Poncet}, M. and {Popa}, L.~A. and {Racca}, G.~D. and {Raison}, F. and {Rebolo}, R. and {Renzi}, A. and {Rhodes}, J. and {Riccio}, G. and {Romelli}, E. and {Roncarelli}, M. and {Rusholme}, B. and {Sakr}, Z. and {S{\'a}nchez}, A.~G. and {Sapone}, D. and {Sartoris}, B. and {Schewtschenko}, J.~A. and {Schirmer}, M. and {Schneider}, P. and {Secroun}, A. and {Sefusatti}, E. and {Seiffert}, M. and {Serrano}, S. and {Simon}, P. and {Sirignano}, C. and {Sirri}, G. and {Spurio Mancini}, A. and {Stanco}, L. and {Steinwagner}, J. and {Tallada-Cresp{\'\i}}, P. and {Taylor}, A.~N. and {Teplitz}, H.~I. and {Tereno}, I. and {Tessore}, N. and {Toft}, S. and {Toledo-Moreo}, R. and {Torradeflot}, F. and {Tutusaus}, I. and {Valentijn}, E.~A. and {Valenziano}, L. and {Valiviita}, J. and {Vassallo}, T. and {Verdoes Kleijn}, G. and {Veropalumbo}, A. and {Wang}, Y. and {Weller}, J. and {Zacchei}, A. and {Zamorani}, G. and {Zerbi}, F.~M. and {Zinchenko}, I.~A. and {Zucca}, E. and {Allevato}, V.},
        title = "{Euclid Quick Data Release (Q1): V. Photometric redshifts and physical properties of galaxies through the PHZ processing function}",
      journal = {\aap},
         year = 2026,
        month = jun,
       volume = {711},
          eid = {A5},
        pages = {A5},
          doi = {10.1051/0004-6361/202554588},
archivePrefix = {arXiv},
       eprint = {2503.15306},
 primaryClass = {astro-ph.GA},
       adsurl = {https://ui.adsabs.harvard.edu/abs/2026A&A...711A...5E}
}

@ARTICLE{Clausen2025_colorgrad,
       author = {{Clausen}, Maike and {Momcheva}, Ivelina G. and {Whitaker}, Katherine E. and {Cutler}, Sam E. and {Bezanson}, Rachel S. and {Dunlop}, James S. and {Grogin}, Norman A. and {Koekemoer}, Anton M. and {McLeod}, Derek J. and {McLure}, Ross J. and {Miller}, Tim B. and {Nelson}, Erica J. and {van der Wel}, Arjen and {Wake}, David A. and {Wuyts}, Stijn},
        title = "{The Evolution of Half-mass Radii and Color Gradients for Young and Old Quiescent Galaxies at 0.5 < z < 3 with JWST/PRIMER}",
      journal = {\apj},
         year = 2025,
        month = nov,
       volume = {993},
       number = {1},
          eid = {106},
        pages = {106},
          doi = {10.3847/1538-4357/ae03aa},
archivePrefix = {arXiv},
       eprint = {2501.04788},
 primaryClass = {astro-ph.GA},
       adsurl = {https://ui.adsabs.harvard.edu/abs/2025ApJ...993..106C}
}

@ARTICLE{Suess2020_colorgrad,
       author = {{Suess}, Katherine A. and {Kriek}, Mariska and {Price}, Sedona H. and {Barro}, Guillermo},
        title = "{Color Gradients along the Quiescent Galaxy Sequence: Clues to Quenching and Structural Growth}",
      journal = {\apjl},
         year = 2020,
        month = aug,
       volume = {899},
       number = {2},
          eid = {L26},
        pages = {L26},
          doi = {10.3847/2041-8213/abacc9},
archivePrefix = {arXiv},
       eprint = {2008.02817},
 primaryClass = {astro-ph.GA},
       adsurl = {https://ui.adsabs.harvard.edu/abs/2020ApJ...899L..26S}
}

@INPROCEEDINGS{Suh2010,
       author = {{Suh}, Hyewon and {Jeong}, H. and {Oh}, K. and {Yi}, S.~K. and {Ferreras}, I. and {Schawinski}, K.},
        title = "{Demography of SDSS Early-type Galaxies from the Perspective of Radial Color Gradients}",
        booktitle = {\href{https://ui.adsabs.harvard.edu/abs/2010AAS...21536304S}{AAS Meeting Abstracts}},
        year = 2010,
       volume = {215},
        month = jan,
          eid = {363.04},
        pages = {363.04},
       adsurl = {https://ui.adsabs.harvard.edu/abs/2010AAS...21536304S}
}

@ARTICLE{Moresco2010,
       author = {{Moresco}, M. and {Pozzetti}, L. and {Cimatti}, A. and {Zamorani}, G. and {Mignoli}, M. and {di Cesare}, S. and {Bolzonella}, M. and {Zucca}, E. and {Lilly}, S. and {Kova{\v{c}}}, K. and {Scodeggio}, M. and {Cassata}, P. and {Tasca}, L. and {Vergani}, D. and {Halliday}, C. and {Carollo}, M. and {Contini}, T. and {Kneib}, J.-P. and {Le F{\'e}vre}, O. and {Mainieri}, V. and {Renzini}, A. and {Bardelli}, S. and {Bongiorno}, A. and {Caputi}, K. and {Coppa}, G. and {Cucciati}, O. and {de la Torre}, S. and {de Ravel}, L. and {Franzetti}, P. and {Garilli}, B. and {Iovino}, A. and {Kampczyk}, P. and {Knobel}, C. and {Lamareille}, F. and {Le Borgne}, J.-F. and {Le Brun}, V. and {Maier}, C. and {Pell{\`o}}, R. and {Peng}, Y. and {Perez Montero}, E. and {Ricciardelli}, E. and {Silverman}, J.~D. and {Tanaka}, M. and {Tresse}, L. and {Abbas}, U. and {Bottini}, D. and {Cappi}, A. and {Guzzo}, L. and {Koekemoer}, A.~M. and {Leauthaud}, A. and {Maccagni}, D. and {Marinoni}, C. and {McCracken}, H.~J. and {Memeo}, P. and {Meneux}, B. and {Nair}, P. and {Oesch}, P. and {Porciani}, C. and {Scaramella}, R. and {Scarlata}, C. and {Scoville}, N.},
        title = "{zCOSMOS 10k-bright spectroscopic sample . Exploring mass and environment dependence in early-type galaxies}",
      journal = {\aap},
         year = 2010,
        month = dec,
       volume = {524},
          eid = {A67},
        pages = {A67},
          doi = {10.1051/0004-6361/201014044},
archivePrefix = {arXiv},
       eprint = {1009.3376},
 primaryClass = {astro-ph.GA},
       adsurl = {https://ui.adsabs.harvard.edu/abs/2010A&A...524A..67M}
}

@ARTICLE{LaBarbera2005_colorgrad,
       author = {{La Barbera}, F. and {de Carvalho}, R.~R. and {Gal}, R.~R. and {Busarello}, G. and {Merluzzi}, P. and {Capaccioli}, M. and {Djorgovski}, S.~G.},
        title = "{Color Gradients in Early-Type Galaxies: Dependence on Environment and Redshift}",
      journal = {\apjl},
         year = 2005,
        month = jun,
       volume = {626},
       number = {1},
        pages = {L19-L22},
          doi = {10.1086/431461},
archivePrefix = {arXiv},
       eprint = {astro-ph/0504626},
 primaryClass = {astro-ph},
       adsurl = {https://ui.adsabs.harvard.edu/abs/2005ApJ...626L..19L}
}

@ARTICLE{Desmons2026,
       author = {{Desmons}, A. and {Brough}, S. and {Canepa}, L. and {Khalid}, A.},
        title = "{Tidal features as tracers of galaxy merger histories: the colours of tidal features in HSC-SSP}",
      journal = {\mnras},
         year = 2026,
        month = mar,
       volume = {546},
       number = {4},
          eid = {stag203},
        pages = {stag203},
          doi = {10.1093/mnras/stag203},
archivePrefix = {arXiv},
       eprint = {2601.20974},
 primaryClass = {astro-ph.GA},
       adsurl = {https://ui.adsabs.harvard.edu/abs/2026MNRAS.546ag203D}
}

@ARTICLE{Jiang2011,
       author = {{Jiang}, Fang-Zhou and {Huang}, Song and {Gu}, Qiu-Sheng},
        title = "{Surface photometry and radial color gradients of nearby luminous early-type galaxies in SDSS Stripe 82}",
      journal = {Research in Astronomy and Astrophysics},
         year = 2011,
        month = mar,
       volume = {11},
       number = {3},
        pages = {309-326},
          doi = {10.1088/1674-4527/11/3/005},
archivePrefix = {arXiv},
       eprint = {1009.2562},
 primaryClass = {astro-ph.CO},
       adsurl = {https://ui.adsabs.harvard.edu/abs/2011RAA....11..309J}
}

@ARTICLE{Sorrentino2006,
       author = {{Sorrentino}, G. and {Antonuccio-Delogu}, V. and {Rifatto}, A.},
        title = "{Galaxy properties from voids to clusters in the SDSS-DR4}",
      journal = {\aap},
         year = 2006,
        month = dec,
       volume = {460},
       number = {3},
        pages = {673-679},
          doi = {10.1051/0004-6361:20065789},
archivePrefix = {arXiv},
       eprint = {astro-ph/0608368},
 primaryClass = {astro-ph},
       adsurl = {https://ui.adsabs.harvard.edu/abs/2006A&A...460..673S}
}

@ARTICLE{Martorano2026,
       author = {{Martorano}, M. and {van der Wel}, A. and {Gebek}, A. and {Baes}, M. and {Bell}, E.~F. and {Brammer}, G. and {Meidt}, S.~E. and {Nersesian}, A. and {Whitaker}, K. and {Wuyts}, S.},
        title = "{Evolution and mass dependence of UV-to-near-IR color gradients up to z = 2.5 from the Hubble Space Telescope and the James Webb Space Telescope}",
      journal = {\aap},
         year = 2026,
        month = jan,
       volume = {705},
          eid = {A236},
        pages = {A236},
          doi = {10.1051/0004-6361/202555974},
archivePrefix = {arXiv},
       eprint = {2512.02440},
 primaryClass = {astro-ph.GA},
       adsurl = {https://ui.adsabs.harvard.edu/abs/2026A&A...705A.236M}
}

@ARTICLE{Bassett2013,
       author = {{Bassett}, Robert and {Papovich}, Casey and {Lotz}, Jennifer M. and {Bell}, Eric F. and {Finkelstein}, Steven L. and {Newman}, Jeffrey A. and {Tran}, Kim-Vy and {Almaini}, Omar and {Lani}, Caterina and {Cooper}, Michael and {Croton}, Darren and {Dekel}, Avishai and {Ferguson}, Henry C. and {Kocevski}, Dale D. and {Koekemoer}, Anton M. and {Koo}, David C. and {McGrath}, Elizabeth J. and {McIntosh}, Daniel H. and {Wechsler}, Risa},
        title = "{CANDELS Observations of the Environmental Dependence of the Color-Mass-Morphology Relation at z = 1.6}",
      journal = {\apj},
         year = 2013,
        month = jun,
       volume = {770},
       number = {1},
          eid = {58},
        pages = {58},
          doi = {10.1088/0004-637X/770/1/58},
archivePrefix = {arXiv},
       eprint = {1305.0607},
 primaryClass = {astro-ph.CO},
       adsurl = {https://ui.adsabs.harvard.edu/abs/2013ApJ...770...58B}
}

@ARTICLE{Martinez2010,
       author = {{Mart{\'\i}nez}, H{\'e}ctor J. and {Coenda}, Valeria and {Muriel}, Hern{\'a}n},
        title = "{The environmental dependence of the red galaxy sequence}",
      journal = {\mnras},
         year = 2010,
        month = apr,
       volume = {403},
       number = {2},
        pages = {748-754},
          doi = {10.1111/j.1365-2966.2009.16186.x},
archivePrefix = {arXiv},
       eprint = {0912.1789},
 primaryClass = {astro-ph.CO},
       adsurl = {https://ui.adsabs.harvard.edu/abs/2010MNRAS.403..748M}
}

@ARTICLE{Gladders2000,
       author = {{Gladders}, Michael D. and {Yee}, H.~K.~C.},
        title = "{A New Method For Galaxy Cluster Detection. I. The Algorithm}",
      journal = {\aj},
         year = 2000,
        month = oct,
       volume = {120},
       number = {4},
        pages = {2148-2162},
          doi = {10.1086/301557},
archivePrefix = {arXiv},
       eprint = {astro-ph/0004092},
 primaryClass = {astro-ph},
       adsurl = {https://ui.adsabs.harvard.edu/abs/2000AJ....120.2148G}
}

@ARTICLE{Oguri2014,
       author = {{Oguri}, Masamune},
        title = "{A cluster finding algorithm based on the multiband identification of red sequence galaxies}",
      journal = {\mnras},
         year = 2014,
        month = oct,
       volume = {444},
       number = {1},
        pages = {147-161},
          doi = {10.1093/mnras/stu1446},
archivePrefix = {arXiv},
       eprint = {1407.4693},
 primaryClass = {astro-ph.CO},
       adsurl = {https://ui.adsabs.harvard.edu/abs/2014MNRAS.444..147O}
}

@ARTICLE{Euclid_mission_intro,
       author = {{Euclid Collaboration: Mellier} and {Abdurro'uf} and {Acevedo Barroso}, J.~A. and {Ach{\'u}carro}, A. and {Adamek}, J. and {Adam}, R. and {Addison}, G.~E. and {Aghanim}, N. and {Aguena}, M. and {Ajani}, V. and {Akrami}, Y. and {Al-Bahlawan}, A. and {Alavi}, A. and {Albuquerque}, I.~S. and {Alestas}, G. and {Alguero}, G. and {Allaoui}, A. and {Allen}, S.~W. and {Allevato}, V. and {Alonso-Tetilla}, A.~V. and {Altieri}, B. and {Alvarez-Candal}, A. and {Alvi}, S. and {Amara}, A. and {Amendola}, L. and {Amiaux}, J. and {Andika}, I.~T. and {Andreon}, S. and {Andrews}, A. and {Angora}, G. and {Angulo}, R.~E. and {Annibali}, F. and {Anselmi}, A. and {Anselmi}, S. and {Arcari}, S. and {Archidiacono}, M. and {Aric{\`o}}, G. and {Arnaud}, M. and {Arnouts}, S. and {Asgari}, M. and {Asorey}, J. and {Atayde}, L. and {Atek}, H. and {Atrio-Barandela}, F. and {Aubert}, M. and {Aubourg}, E. and {Auphan}, T. and {Auricchio}, N. and {Aussel}, B. and {Aussel}, H. and {Avelino}, P.~P. and {Avgoustidis}, A. and {Avila}, S. and {Awan}, S. and {Azzollini}, R. and {Baccigalupi}, C. and {Bachelet}, E. and {Bacon}, D. and {Baes}, M. and {Bagley}, M.~B. and {Bahr-Kalus}, B. and {Balaguera-Antolinez}, A. and {Balbinot}, E. and {Balcells}, M. and {Baldi}, M. and {Baldry}, I. and {Balestra}, A. and {Ballardini}, M. and {Ballester}, O. and {Balogh}, M. and {Ba{\~n}ados}, E. and {Barbier}, R. and {Bardelli}, S. and {Baron}, M. and {Barreiro}, T. and {Barrena}, R. and {Barriere}, J.-C. and {Barros}, B.~J. and {Barthelemy}, A. and {Bartolo}, N. and {Basset}, A. and {Battaglia}, P. and {Battisti}, A.~J. and {Baugh}, C.~M. and {Baumont}, L. and {Bazzanini}, L. and {Beaulieu}, J.-P. and {Beckmann}, V. and {Belikov}, A.~N. and {Bel}, J. and {Bellagamba}, F. and {Bella}, M. and {Bellini}, E. and {Benabed}, K. and {Bender}, R. and {Benevento}, G. and {Bennett}, C.~L. and {Benson}, K. and {Bergamini}, P. and {Bermejo-Climent}, J.~R. and {Bernardeau}, F. and {Bertacca}, D. and {Berthe}, M. and {Berthier}, J. and {Bethermin}, M. and {Beutler}, F. and {Bevillon}, C. and {Bhargava}, S. and {Bhatawdekar}, R. and {Bianchi}, D. and {Bisigello}, L. and {Biviano}, A. and {Blake}, R.~P. and {Blanchard}, A. and {Blazek}, J. and {Blot}, L. and {Bosco}, A. and {Bodendorf}, C. and {Boenke}, T. and {B{\"o}hringer}, H. and {Boldrini}, P. and {Bolzonella}, M. and {Bonchi}, A. and {Bonici}, M. and {Bonino}, D. and {Bonino}, L. and {Bonvin}, C. and {Bon}, W. and {Booth}, J.~T. and {Borgani}, S. and {Borlaff}, A.~S. and {Borsato}, E. and {Bose}, B. and {Botticella}, M.~T. and {Boucaud}, A. and {Bouche}, F. and {Boucher}, J.~S. and {Boutigny}, D. and {Bouvard}, T. and {Bouwens}, R. and {Bouy}, H. and {Bowler}, R.~A.~A. and {Bozza}, V. and {Bozzo}, E. and {Branchini}, E. and {Brando}, G. and {Brau-Nogue}, S. and {Brekke}, P. and {Bremer}, M.~N. and {Brescia}, M. and {Breton}, M.-A. and {Brinchmann}, J. and {Brinckmann}, T. and {Brockley-Blatt}, C. and {Brodwin}, M. and {Brouard}, L. and {Brown}, M.~L. and {Bruton}, S. and {Bucko}, J. and {Buddelmeijer}, H. and {Buenadicha}, G. and {Buitrago}, F. and {Burger}, P. and {Burigana}, C. and {Busillo}, V. and {Busonero}, D. and {Cabanac}, R. and {Cabayol-Garcia}, L. and {Cagliari}, M.~S. and {Caillat}, A. and {Caillat}, L. and {Calabrese}, M. and {Calabro}, A. and {Calderone}, G. and {Calura}, F. and {Camacho Quevedo}, B. and {Camera}, S. and {Campos}, L. and {Ca{\~n}as-Herrera}, G. and {Candini}, G.~P. and {Cantiello}, M. and {Capobianco}, V. and {Cappellaro}, E. and {Cappelluti}, N. and {Cappi}, A. and {Caputi}, K.~I. and {Cara}, C. and {Carbone}, C. and {Cardone}, V.~F. and {Carella}, E. and {Carlberg}, R.~G. and {Carle}, M. and {Carminati}, L. and {Caro}, F. and {Carrasco}, J.~M. and {Carretero}, J. and {Carrilho}, P. and {Carron Duque}, J. and {Carry}, B.},
        title = "{Euclid: I. Overview of the Euclid mission}",
      journal = {\aap},
         year = 2025,
        month = may,
       volume = {697},
          eid = {A1},
        pages = {A1},
          doi = {10.1051/0004-6361/202450810},
archivePrefix = {arXiv},
       eprint = {2405.13491},
 primaryClass = {astro-ph.CO},
       adsurl = {https://ui.adsabs.harvard.edu/abs/2025A&A...697A...1E}
}

@ARTICLE{Gladders2005,
       author = {{Gladders}, Michael D. and {Yee}, H.~K.~C.},
        title = "{The Red-Sequence Cluster Survey. I. The Survey and Cluster Catalogs for Patches RCS 0926+37 and RCS 1327+29}",
      journal = {\apjs},
         year = 2005,
        month = mar,
       volume = {157},
       number = {1},
        pages = {1-29},
          doi = {10.1086/427327},
archivePrefix = {arXiv},
       eprint = {astro-ph/0411075},
 primaryClass = {astro-ph},
       adsurl = {https://ui.adsabs.harvard.edu/abs/2005ApJS..157....1G}
}

@ARTICLE{redmapper_2014,
       author = {{Rykoff}, E.~S. and {Rozo}, E. and {Busha}, M.~T. and {Cunha}, C.~E. and {Finoguenov}, A. and {Evrard}, A. and {Hao}, J. and {Koester}, B.~P. and {Leauthaud}, A. and {Nord}, B. and {Pierre}, M. and {Reddick}, R. and {Sadibekova}, T. and {Sheldon}, E.~S. and {Wechsler}, R.~H.},
        title = "{redMaPPer. I. Algorithm and SDSS DR8 Catalog}",
      journal = {\apj},
         year = 2014,
        month = apr,
       volume = {785},
       number = {2},
          eid = {104},
        pages = {104},
          doi = {10.1088/0004-637X/785/2/104},
archivePrefix = {arXiv},
       eprint = {1303.3562},
 primaryClass = {astro-ph.CO},
       adsurl = {https://ui.adsabs.harvard.edu/abs/2014ApJ...785..104R}
}

@ARTICLE{Loebman2016,
       author = {{Loebman}, Sarah R. and {Debattista}, Victor P. and {Nidever}, David L. and {Hayden}, Michael R. and {Holtzman}, Jon A. and {Clarke}, Adam J. and {Ro{\v{s}}kar}, Rok and {Valluri}, Monica},
        title = "{Imprints of Radial Migration on the Milky Way{\textquoteright}s Metallicity Distribution Functions}",
      journal = {\apjl},
         year = 2016,
        month = feb,
       volume = {818},
       number = {1},
          eid = {L6},
        pages = {L6},
          doi = {10.3847/2041-8205/818/1/L6},
archivePrefix = {arXiv},
       eprint = {1511.06369},
 primaryClass = {astro-ph.GA},
       adsurl = {https://ui.adsabs.harvard.edu/abs/2016ApJ...818L...6L}
}

@ARTICLE{kcorrect_package,
       author = {{Blanton}, Michael R. and {Roweis}, Sam},
        title = "{K-Corrections and Filter Transformations in the Ultraviolet, Optical, and Near-Infrared}",
      journal = {\aj},
         year = 2007,
        month = feb,
       volume = {133},
       number = {2},
        pages = {734-754},
          doi = {10.1086/510127},
archivePrefix = {arXiv},
       eprint = {astro-ph/0606170},
 primaryClass = {astro-ph},
       adsurl = {https://ui.adsabs.harvard.edu/abs/2007AJ....133..734B}
}

@ARTICLE{Chilingarian2010-kcorrect,
       author = {{Chilingarian}, Igor V. and {Melchior}, Anne-Laure and {Zolotukhin}, Ivan Yu.},
        title = "{Analytical approximations of K-corrections in optical and near-infrared bands}",
      journal = {\mnras},
         year = 2010,
        month = jul,
       volume = {405},
       number = {3},
        pages = {1409-1420},
          doi = {10.1111/j.1365-2966.2010.16506.x},
archivePrefix = {arXiv},
       eprint = {1002.2360},
 primaryClass = {astro-ph.IM},
       adsurl = {https://ui.adsabs.harvard.edu/abs/2010MNRAS.405.1409C}
}

@ARTICLE{Aihara2019-PDR2,
       author = {{Aihara}, Hiroaki and {AlSayyad}, Yusra and {Ando}, Makoto and {Armstrong}, Robert and {Bosch}, James and {Egami}, Eiichi and {Furusawa}, Hisanori and {Furusawa}, Junko and {Goulding}, Andy and {Harikane}, Yuichi and {Hikage}, Chiaki and {Ho}, Paul T.~P. and {Hsieh}, Bau-Ching and {Huang}, Song and {Ikeda}, Hiroyuki and {Imanishi}, Masatoshi and {Ito}, Kei and {Iwata}, Ikuru and {Jaelani}, Anton T. and {Kakuma}, Ryota and {Kawana}, Kojiro and {Kikuta}, Satoshi and {Kobayashi}, Umi and {Koike}, Michitaro and {Komiyama}, Yutaka and {Li}, Xiangchong and {Liang}, Yongming and {Lin}, Yen-Ting and {Luo}, Wentao and {Lupton}, Robert and {Lust}, Nate B. and {MacArthur}, Lauren A. and {Matsuoka}, Yoshiki and {Mineo}, Sogo and {Miyatake}, Hironao and {Miyazaki}, Satoshi and {More}, Surhud and {Murata}, Ryoma and {Namiki}, Shigeru V. and {Nishizawa}, Atsushi J. and {Oguri}, Masamune and {Okabe}, Nobuhiro and {Okamoto}, Sakurako and {Okura}, Yuki and {Ono}, Yoshiaki and {Onodera}, Masato and {Onoue}, Masafusa and {Osato}, Ken and {Ouchi}, Masami and {Shibuya}, Takatoshi and {Strauss}, Michael A. and {Sugiyama}, Naoshi and {Suto}, Yasushi and {Takada}, Masahiro and {Takagi}, Yuhei and {Takata}, Tadafumi and {Takita}, Satoshi and {Tanaka}, Masayuki and {Terai}, Tsuyoshi and {Toba}, Yoshiki and {Uchiyama}, Hisakazu and {Utsumi}, Yousuke and {Wang}, Shiang-Yu and {Wang}, Wenting and {Yamada}, Yoshihiko},
        title = "{Second data release of the Hyper Suprime-Cam Subaru Strategic Program}",
      journal = {\pasj},
         year = 2019,
        month = dec,
       volume = {71},
       number = {6},
          eid = {114},
        pages = {114},
          doi = {10.1093/pasj/psz103},
archivePrefix = {arXiv},
       eprint = {1905.12221},
 primaryClass = {astro-ph.IM},
       adsurl = {https://ui.adsabs.harvard.edu/abs/2019PASJ...71..114A}
}

@ARTICLE{Omori2023,
       author = {{Omori}, Kiyoaki Christopher and {Bottrell}, Connor and {Walmsley}, Mike and {Yesuf}, Hassen M. and {Goulding}, Andy D. and {Ding}, Xuheng and {Popping}, Gerg{\"o} and {Silverman}, John D. and {Takeuchi}, Tsutomu T. and {Toba}, Yoshiki},
        title = "{Galaxy mergers in Subaru HSC-SSP: A deep representation learning approach for identification, and the role of environment on merger incidence}",
      journal = {\aap},
         year = 2023,
        month = nov,
       volume = {679},
          eid = {A142},
        pages = {A142},
          doi = {10.1051/0004-6361/202346743},
archivePrefix = {arXiv},
       eprint = {2309.15539},
 primaryClass = {astro-ph.GA},
       adsurl = {https://scixplorer.org/abs/2023A&A...679A.142O}
}

@ARTICLE{Davison2020,
       author = {{Davison}, Thomas A. and {Norris}, Mark A. and {Pfeffer}, Joel L. and {Davies}, Jonathan J. and {Crain}, Robert A.},
        title = "{An EAGLE's view of ex situ galaxy growth}",
      journal = {\mnras},
         year = 2020,
        month = sep,
       volume = {497},
       number = {1},
        pages = {81-93},
          doi = {10.1093/mnras/staa1816},
archivePrefix = {arXiv},
       eprint = {2006.08590},
 primaryClass = {astro-ph.GA},
       adsurl = {https://ui.adsabs.harvard.edu/abs/2020MNRAS.497...81D}
}

@ARTICLE{Silva1994_degen,
       author = {{Silva}, David R. and {Elston}, Richard},
        title = "{Probing Radial Age/Metallicity Degeneracy in Early-Type Galaxies}",
      journal = {\apj},
         year = 1994,
        month = jun,
       volume = {428},
        pages = {511},
          doi = {10.1086/174263},
       adsurl = {https://scixplorer.org/abs/1994ApJ...428..511S}
}

@ARTICLE{Wetzel2012,
       author = {{Wetzel}, Andrew R. and {Tinker}, Jeremy L. and {Conroy}, Charlie},
        title = "{Galaxy evolution in groups and clusters: star formation rates, red sequence fractions and the persistent bimodality}",
      journal = {\mnras},
         year = 2012,
        month = jul,
       volume = {424},
       number = {1},
        pages = {232-243},
          doi = {10.1111/j.1365-2966.2012.21188.x},
archivePrefix = {arXiv},
       eprint = {1107.5311},
 primaryClass = {astro-ph.CO},
       adsurl = {https://scixplorer.org/abs/2012MNRAS.424..232W}
}

@INPROCEEDINGS{Worthey1999_degen,
       author = {{Worthey}, G.},
        title = "{The Age-Metallicity Degeneracy}",
    booktitle = {\href{https://scixplorer.org/abs/1999ASPC..192..283W}{ASPC Series}},
         year = 1999,
       volume = {192},
        month = jan,
        pages = {283},
       adsurl = {https://scixplorer.org/abs/1999ASPC..192..283W}
}

@ARTICLE{Taylor2023,
       author = {{Taylor}, Elizabeth and {Almaini}, Omar and {Merrifield}, Michael and {Maltby}, David and {Wild}, Vivienne and {Hartley}, William G. and {Rowlands}, Kate},
        title = "{The role of mass and environment in the build-up of the quenched galaxy population since cosmic noon}",
      journal = {\mnras},
         year = 2023,
        month = jun,
       volume = {522},
       number = {2},
        pages = {2297-2306},
          doi = {10.1093/mnras/stad1098},
archivePrefix = {arXiv},
       eprint = {2304.09169},
 primaryClass = {astro-ph.GA},
       adsurl = {https://scixplorer.org/abs/2023MNRAS.522.2297T}
}

@ARTICLE{Hasan2023,
       author = {{Hasan}, Farhanul and {Burchett}, Joseph N. and {Abeyta}, Alyssa and {Hellinger}, Douglas and {Mandelker}, Nir and {Primack}, Joel R. and {Faber}, S.~M. and {Koo}, David C. and {Elek}, Oskar and {Nagai}, Daisuke},
        title = "{The Evolving Effect of Cosmic Web Environment on Galaxy Quenching}",
      journal = {\apj},
         year = 2023,
        month = jun,
       volume = {950},
       number = {2},
          eid = {114},
        pages = {114},
          doi = {10.3847/1538-4357/acd11c},
archivePrefix = {arXiv},
       eprint = {2303.08088},
 primaryClass = {astro-ph.GA},
       adsurl = {https://scixplorer.org/abs/2023ApJ...950..114H}
}

@ARTICLE{Boecker2023,
       author = {{Boecker}, Alina and {Neumayer}, Nadine and {Pillepich}, Annalisa and {Frankel}, Neige and {Ramesh}, Rahul and {Leaman}, Ryan and {Hernquist}, Lars},
        title = "{The origin of stars in the inner 500 parsecs in TNG50 galaxies}",
      journal = {\mnras},
         year = 2023,
        month = mar,
       volume = {519},
       number = {4},
        pages = {5202-5235},
          doi = {10.1093/mnras/stac3759},
archivePrefix = {arXiv},
       eprint = {2301.11942},
 primaryClass = {astro-ph.GA},
       adsurl = {https://ui.adsabs.harvard.edu/abs/2023MNRAS.519.5202B}
}

@ARTICLE{Dsouza2014,
       author = {{D'Souza}, Richard and {Kauffman}, Guinevere and {Wang}, Jing and {Vegetti}, Simona},
        title = "{Parametrizing the stellar haloes of galaxies}",
      journal = {\mnras},
         year = 2014,
        month = sep,
       volume = {443},
       number = {2},
        pages = {1433-1450},
          doi = {10.1093/mnras/stu1194},
archivePrefix = {arXiv},
       eprint = {1404.2123},
 primaryClass = {astro-ph.GA},
       adsurl = {https://ui.adsabs.harvard.edu/abs/2014MNRAS.443.1433D}
}

@ARTICLE{Pillepich2014,
       author = {{Pillepich}, Annalisa and {Vogelsberger}, Mark and {Deason}, Alis and {Rodriguez-Gomez}, Vicente and {Genel}, Shy and {Nelson}, Dylan and {Torrey}, Paul and {Sales}, Laura V. and {Marinacci}, Federico and {Springel}, Volker and {Sijacki}, Debora and {Hernquist}, Lars},
        title = "{Halo mass and assembly history exposed in the faint outskirts: the stellar and dark matter haloes of Illustris galaxies}",
      journal = {\mnras},
         year = 2014,
        month = oct,
       volume = {444},
       number = {1},
        pages = {237-249},
          doi = {10.1093/mnras/stu1408},
archivePrefix = {arXiv},
       eprint = {1406.1174},
 primaryClass = {astro-ph.GA},
       adsurl = {https://ui.adsabs.harvard.edu/abs/2014MNRAS.444..237P}
}

@ARTICLE{Carollo-PB,
       author = {{Carollo}, C.~M. and {Bschorr}, T.~J. and {Renzini}, A. and {Lilly}, S.~J. and {Capak}, P. and {Cibinel}, A. and {Ilbert}, O. and {Onodera}, M. and {Scoville}, N. and {Cameron}, E. and {Mobasher}, B. and {Sanders}, D. and {Taniguchi}, Y.},
        title = "{Newly Quenched Galaxies as the Cause for the Apparent Evolution in Average Size of the Population}",
      journal = {\apj},
         year = 2013,
        month = aug,
       volume = {773},
       number = {2},
          eid = {112},
        pages = {112},
          doi = {10.1088/0004-637X/773/2/112},
archivePrefix = {arXiv},
       eprint = {1302.5115},
 primaryClass = {astro-ph.CO},
       adsurl = {https://ui.adsabs.harvard.edu/abs/2013ApJ...773..112C}
}

@ARTICLE{Mowla-pivot,
       author = {{Mowla}, Lamiya and {van der Wel}, Arjen and {van Dokkum}, Pieter and {Miller}, Tim B.},
        title = "{A Mass-dependent Slope of the Galaxy Size-Mass Relation out to z {\ensuremath{\sim}} 3: Further Evidence for a Direct Relation between Median Galaxy Size and Median Halo Mass}",
      journal = {\apjl},
         year = 2019,
        month = feb,
       volume = {872},
       number = {1},
          eid = {L13},
        pages = {L13},
          doi = {10.3847/2041-8213/ab0379},
archivePrefix = {arXiv},
       eprint = {1901.05014},
 primaryClass = {astro-ph.GA},
       adsurl = {https://ui.adsabs.harvard.edu/abs/2019ApJ...872L..13M}
}

@ARTICLE{Trujillo2016,
       author = {{Trujillo}, Ignacio and {Fliri}, J{\"u}ergen},
        title = "{Beyond 31 mag arcsec$^{-2}$: The Frontier of Low Surface Brightness Imaging with the Largest Optical Telescopes}",
      journal = {\apj},
         year = 2016,
        month = jun,
       volume = {823},
       number = {2},
          eid = {123},
        pages = {123},
          doi = {10.3847/0004-637X/823/2/123},
archivePrefix = {arXiv},
       eprint = {1510.04696},
 primaryClass = {astro-ph.GA},
       adsurl = {https://ui.adsabs.harvard.edu/abs/2016ApJ...823..123T}
}

@ARTICLE{Hopkins2010-sizemass,
       author = {{Hopkins}, Philip F. and {Bundy}, Kevin and {Hernquist}, Lars and {Wuyts}, Stijn and {Cox}, Thomas J.},
        title = "{Discriminating between the physical processes that drive spheroid size evolution}",
      journal = {\mnras},
         year = 2010,
        month = jan,
       volume = {401},
       number = {2},
        pages = {1099-1117},
          doi = {10.1111/j.1365-2966.2009.15699.x},
archivePrefix = {arXiv},
       eprint = {0909.2039},
 primaryClass = {astro-ph.CO},
       adsurl = {https://ui.adsabs.harvard.edu/abs/2010MNRAS.401.1099H}
}

@ARTICLE{Hilz2013,
       author = {{Hilz}, Michael and {Naab}, Thorsten and {Ostriker}, J.~P.},
        title = "{How do minor mergers promote inside-out growth of ellipticals, transforming the size, density profile and dark matter fraction?}",
      journal = {\mnras},
         year = 2013,
        month = mar,
       volume = {429},
       number = {4},
        pages = {2924-2933},
          doi = {10.1093/mnras/sts501},
archivePrefix = {arXiv},
       eprint = {1206.5004},
 primaryClass = {astro-ph.GA},
       adsurl = {https://ui.adsabs.harvard.edu/abs/2013MNRAS.429.2924H}
}

@ARTICLE{Kawin2021,
       author = {{Kawinwanichakij}, Lalitwadee and {Silverman}, John D. and {Ding}, Xuheng and {George}, Angelo and {Damjanov}, Ivana and {Sawicki}, Marcin and {Tanaka}, Masayuki and {Taranu}, Dan S. and {Birrer}, Simon and {Huang}, Song and {Li}, Junyao and {Onodera}, Masato and {Shibuya}, Takatoshi and {Yasuda}, Naoki},
        title = "{Hyper Suprime-Cam Subaru Strategic Program: A Mass-dependent Slope of the Galaxy Size-Mass Relation at z < 1}",
      journal = {\apj},
         year = 2021,
        month = nov,
       volume = {921},
       number = {1},
          eid = {38},
        pages = {38},
          doi = {10.3847/1538-4357/ac1f21},
archivePrefix = {arXiv},
       eprint = {2109.09766},
 primaryClass = {astro-ph.GA},
       adsurl = {https://ui.adsabs.harvard.edu/abs/2021ApJ...921...38K}
}

@ARTICLE{Hickson1997_nature,
       author = {{Hickson}, Paul},
        title = "{Compact Groups of Galaxies}",
      journal = {\araa},
         year = 1997,
        month = jan,
       volume = {35},
        pages = {357-388},
          doi = {10.1146/annurev.astro.35.1.357},
archivePrefix = {arXiv},
       eprint = {astro-ph/9710289},
 primaryClass = {astro-ph},
       adsurl = {https://ui.adsabs.harvard.edu/abs/1997ARA&A..35..357H}
}

@ARTICLE{Lucia2019_nature,
       author = {{De Lucia}, Gabriella and {Hirschmann}, Michaela and {Fontanot}, Fabio},
        title = "{Nature versus nurture: what regulates star formation in satellite galaxies?}",
      journal = {\mnras},
         year = 2019,
        month = feb,
       volume = {482},
       number = {4},
        pages = {5041-5051},
          doi = {10.1093/mnras/sty3059},
archivePrefix = {arXiv},
       eprint = {1806.00484},
 primaryClass = {astro-ph.GA},
       adsurl = {https://ui.adsabs.harvard.edu/abs/2019MNRAS.482.5041D}
}

@ARTICLE{Shi2024_nature,
       author = {{Shi}, Ke and {Malavasi}, Nicola and {Toshikawa}, Jun and {Zheng}, Xianzhong},
        title = "{Nature versus Nurture: Revisiting the Environmental Impact on Star Formation Activities of Galaxies}",
      journal = {\apj},
         year = 2024,
        month = jan,
       volume = {961},
       number = {1},
          eid = {39},
        pages = {39},
          doi = {10.3847/1538-4357/ad11d7},
archivePrefix = {arXiv},
       eprint = {2311.18427},
 primaryClass = {astro-ph.GA},
       adsurl = {https://ui.adsabs.harvard.edu/abs/2024ApJ...961...39S}
}

@ARTICLE{LEPHARE_1_1999,
       author = {{Arnouts}, S. and {Cristiani}, S. and {Moscardini}, L. and {Matarrese}, S. and {Lucchin}, F. and {Fontana}, A. and {Giallongo}, E.},
        title = "{Measuring and modelling the redshift evolution of clustering: the Hubble Deep Field North}",
      journal = {\mnras},
         year = 1999,
        month = dec,
       volume = {310},
       number = {2},
        pages = {540-556},
          doi = {10.1046/j.1365-8711.1999.02978.x},
archivePrefix = {arXiv},
       eprint = {astro-ph/9902290},
 primaryClass = {astro-ph},
       adsurl = {https://scixplorer.org/abs/1999MNRAS.310..540A}
}

@ARTICLE{LEPHARE_2_2006,
       author = {{Ilbert}, O. and {Arnouts}, S. and {McCracken}, H.~J. and {Bolzonella}, M. and {Bertin}, E. and {Le F{\`e}vre}, O. and {Mellier}, Y. and {Zamorani}, G. and {Pell{\`o}}, R. and {Iovino}, A. and et al.},
        title = "{Accurate photometric redshifts for the CFHT legacy survey calibrated using the VIMOS VLT deep survey}",
      journal = {\aap},
         year = 2006,
        month = oct,
       volume = {457},
       number = {3},
        pages = {841-856},
          doi = {10.1051/0004-6361:20065138},
archivePrefix = {arXiv},
       eprint = {astro-ph/0603217},
 primaryClass = {astro-ph},
       adsurl = {https://scixplorer.org/abs/2006A&A...457..841I}
}

@MISC{LEPHARE,
       author = {{Arnouts}, S. and {Ilbert}, O.},
        title = "{LePHARE: Photometric Analysis for Redshift Estimate}",
 howpublished = {Astrophysics Source Code Library, record ascl:1108.009},
         year = 2011,
        month = aug,
          eid = {ascl:1108.009},
        pages = {ascl:1108.009},
archivePrefix = {ascl},
       eprint = {1108.009},
       adsurl = {https://ui.adsabs.harvard.edu/abs/2011ascl.soft08009A}
}

@ARTICLE{Noordeh2021,
       author = {{Noordeh}, E. and {Canning}, R.~E.~A. and {Willis}, J.~P. and {Allen}, S.~W. and {Mantz}, A. and {Stanford}, S.~A. and {Brammer}, G.},
        title = "{Quiescent galaxies in a virialized cluster at redshift 2: evidence for accelerated size growth}",
      journal = {\mnras},
         year = 2021,
        month = nov,
       volume = {507},
       number = {4},
        pages = {5272-5280},
          doi = {10.1093/mnras/stab2459},
archivePrefix = {arXiv},
       eprint = {2109.02200},
 primaryClass = {astro-ph.GA},
       adsurl = {https://ui.adsabs.harvard.edu/abs/2021MNRAS.507.5272N}
}

@ARTICLE{Cooper2013,
       author = {{Cooper}, Andrew P. and {D'Souza}, Richard and {Kauffmann}, Guinevere and {Wang}, Jing and {Boylan-Kolchin}, Michael and {Guo}, Qi and {Frenk}, Carlos S. and {White}, Simon D.~M.},
        title = "{Galactic accretion and the outer structure of galaxies in the CDM model}",
      journal = {\mnras},
         year = 2013,
        month = oct,
       volume = {434},
       number = {4},
        pages = {3348-3367},
          doi = {10.1093/mnras/stt1245},
archivePrefix = {arXiv},
       eprint = {1303.6283},
 primaryClass = {astro-ph.CO},
       adsurl = {https://ui.adsabs.harvard.edu/abs/2013MNRAS.434.3348C}
}

@ARTICLE{Wang2022,
       author = {{Wang}, Bitao},
        title = "{Cluster environment quenches the star formation of low-mass satellite galaxies from the inside-out}",
      journal = {\mnras},
         year = 2022,
        month = nov,
       volume = {516},
       number = {3},
        pages = {4293-4306},
          doi = {10.1093/mnras/stac2473},
archivePrefix = {arXiv},
       eprint = {2208.14004},
 primaryClass = {astro-ph.GA},
       adsurl = {https://ui.adsabs.harvard.edu/abs/2022MNRAS.516.4293W}
}

@ARTICLE{Astropy,
       author = {{Astropy Collaboration} and {Robitaille}, Thomas P. and {Tollerud}, Erik J. and {Greenfield}, Perry and {Droettboom}, Michael and {Bray}, Erik and {Aldcroft}, Tom and {Davis}, Matt and {Ginsburg}, Adam and {Price-Whelan}, Adrian M. and {Kerzendorf}, Wolfgang E. and {Conley}, Alexander and {Crighton}, Neil and {Barbary}, Kyle and {Muna}, Demitri and {Ferguson}, Henry and {Grollier}, Fr{\'e}d{\'e}ric and {Parikh}, Madhura M. and {Nair}, Prasanth H. and {Unther}, Hans M. and {Deil}, Christoph and {Woillez}, Julien and {Conseil}, Simon and {Kramer}, Roban and {Turner}, James E.~H. and {Singer}, Leo and {Fox}, Ryan and {Weaver}, Benjamin A. and {Zabalza}, Victor and {Edwards}, Zachary I. and {Azalee Bostroem}, K. and {Burke}, D.~J. and {Casey}, Andrew R. and {Crawford}, Steven M. and {Dencheva}, Nadia and {Ely}, Justin and {Jenness}, Tim and {Labrie}, Kathleen and {Lim}, Pey Lian and {Pierfederici}, Francesco and {Pontzen}, Andrew and {Ptak}, Andy and {Refsdal}, Brian and {Servillat}, Mathieu and {Streicher}, Ole},
        title = "{Astropy: A community Python package for astronomy}",
      journal = {\aap},
         year = 2013,
        month = oct,
       volume = {558},
          eid = {A33},
        pages = {A33},
          doi = {10.1051/0004-6361/201322068},
archivePrefix = {arXiv},
       eprint = {1307.6212},
 primaryClass = {astro-ph.IM},
       adsurl = {https://ui.adsabs.harvard.edu/abs/2013A&A...558A..33A}
}

@ARTICLE{Jarvis2013-VIDEO,
       author = {{Jarvis}, Matt J. and {Bonfield}, D.~G. and {Bruce}, V.~A. and {Geach}, J.~E. and {McAlpine}, K. and {McLure}, R.~J. and {Gonz{\'a}lez-Solares}, E. and {Irwin}, M. and {Lewis}, J. and {Yoldas}, A. Kupcu and {Andreon}, S. and {Cross}, N.~J.~G. and {Emerson}, J.~P. and {Dalton}, G. and {Dunlop}, J.~S. and {Hodgkin}, S.~T. and {Le}, F{\`e}vre O. and {Karouzos}, M. and {Meisenheimer}, K. and {Oliver}, S. and {Rawlings}, S. and {Simpson}, C. and {Smail}, I. and {Smith}, D.~J.~B. and {Sullivan}, M. and {Sutherland}, W. and {White}, S.~V. and {Zwart}, J.~T.~L.},
        title = "{The VISTA Deep Extragalactic Observations (VIDEO) survey}",
      journal = {\mnras},
         year = 2013,
        month = jan,
       volume = {428},
       number = {2},
        pages = {1281-1295},
          doi = {10.1093/mnras/sts118},
archivePrefix = {arXiv},
       eprint = {1206.4263},
 primaryClass = {astro-ph.CO},
       adsurl = {https://ui.adsabs.harvard.edu/abs/2013MNRAS.428.1281J}
}

@ARTICLE{UltraVISTA,
       author = {{McCracken}, H.~J. and {Milvang-Jensen}, B. and {Dunlop}, J. and {Franx}, M. and {Fynbo}, J.~P.~U. and {Le F{\`e}vre}, O. and {Holt}, J. and {Caputi}, K.~I. and {Goranova}, Y. and {Buitrago}, F. and {Emerson}, J.~P. and {Freudling}, W. and {Hudelot}, P. and {L{\'o}pez-Sanjuan}, C. and {Magnard}, F. and {Mellier}, Y. and {M{\o}ller}, P. and {Nilsson}, K.~K. and {Sutherland}, W. and {Tasca}, L. and {Zabl}, J.},
        title = "{UltraVISTA: a new ultra-deep near-infrared survey in COSMOS}",
      journal = {\aap},
         year = 2012,
        month = aug,
       volume = {544},
          eid = {A156},
        pages = {A156},
          doi = {10.1051/0004-6361/201219507},
archivePrefix = {arXiv},
       eprint = {1204.6586},
 primaryClass = {astro-ph.CO},
       adsurl = {https://ui.adsabs.harvard.edu/abs/2012A&A...544A.156M}
}

@ARTICLE{numpy,
       author = {{Harris}, Charles R. and {Millman}, K. Jarrod and {van der Walt}, St{\'e}fan J. and {Gommers}, Ralf and {Virtanen}, Pauli and {Cournapeau}, David and {Wieser}, Eric and {Taylor}, Julian and {Berg}, Sebastian and {Smith}, Nathaniel J. and {Kern}, Robert and {Picus}, Matti and {Hoyer}, Stephan and {van Kerkwijk}, Marten H. and {Brett}, Matthew and {Haldane}, Allan and {del R{\'\i}o}, Jaime Fern{\'a}ndez and {Wiebe}, Mark and {Peterson}, Pearu and {G{\'e}rard-Marchant}, Pierre and {Sheppard}, Kevin and {Reddy}, Tyler and {Weckesser}, Warren and {Abbasi}, Hameer and {Gohlke}, Christoph and {Oliphant}, Travis E.},
        title = "{Array programming with NumPy}",
      journal = {\nat},
         year = 2020,
        month = sep,
       volume = {585},
       number = {7825},
        pages = {357-362},
          doi = {10.1038/s41586-020-2649-2},
archivePrefix = {arXiv},
       eprint = {2006.10256},
 primaryClass = {cs.MS},
       adsurl = {https://ui.adsabs.harvard.edu/abs/2020Natur.585..357H}
}

@ARTICLE{Iodice2016,
       author = {{Iodice}, E. and {Capaccioli}, M. and {Grado}, A. and {Limatola}, L. and {Spavone}, M. and {Napolitano}, N.~R. and {Paolillo}, M. and {Peletier}, R.~F. and {Cantiello}, M. and {Lisker}, T. and {Wittmann}, C. and {Venhola}, A. and {Hilker}, M. and {D'Abrusco}, R. and {Pota}, V. and {Schipani}, P.},
        title = "{The Fornax Deep Survey with VST. I. The Extended and Diffuse Stellar Halo of NGC 1399 out to 192 kpc}",
      journal = {\apj},
         year = 2016,
        month = mar,
       volume = {820},
       number = {1},
          eid = {42},
        pages = {42},
          doi = {10.3847/0004-637X/820/1/42},
archivePrefix = {arXiv},
       eprint = {1602.02149},
 primaryClass = {astro-ph.GA},
       adsurl = {https://ui.adsabs.harvard.edu/abs/2016ApJ...820...42I}
}

@article{petrofit,
    doi = {10.3847/1538-3881/ac5908},
    url = {https://doi.org/10.3847/1538-3881/ac5908},
    year = 2022,
    month = {apr},
    publisher = {American Astronomical Society},
    volume = {163},
    number = {5},
    pages = {202},
    author = {Robel Geda and Steven M. Crawford and Lucas Hunt and Matthew Bershady and Erik Tollerud and Solohery Randriamampandry},
    title = {{PetroFit}: A Python Package for Computing Petrosian Radii and Fitting Galaxy Light Profiles},
    journal = {AJ}
}

@ARTICLE{Ellison2013,
       author = {{Ellison}, Sara L. and {Mendel}, J. Trevor and {Patton}, David R. and {Scudder}, Jillian M.},
        title = "{Galaxy pairs in the Sloan Digital Sky Survey - VIII. The observational properties of post-merger galaxies}",
      journal = {\mnras},
         year = 2013,
        month = nov,
       volume = {435},
       number = {4},
        pages = {3627-3638},
          doi = {10.1093/mnras/stt1562},
archivePrefix = {arXiv},
       eprint = {1308.3707},
 primaryClass = {astro-ph.CO},
       adsurl = {https://ui.adsabs.harvard.edu/abs/2013MNRAS.435.3627E}
}

@ARTICLE{Ellison2020,
       author = {{Ellison}, Sara L. and {Thorp}, Mallory D. and {Pan}, Hsi-An and {Lin}, Lihwai and {Scudder}, Jillian M. and {Bluck}, Asa F.~L. and {S{\'a}nchez}, Sebastian F. and {Sargent}, Mark},
        title = "{The ALMaQUEST Survey - II. What drives central starbursts at z {\ensuremath{\sim}} 0?}",
      journal = {\mnras},
         year = 2020,
        month = mar,
       volume = {492},
       number = {4},
        pages = {6027-6041},
          doi = {10.1093/mnras/staa001},
archivePrefix = {arXiv},
       eprint = {2001.05003},
 primaryClass = {astro-ph.GA},
       adsurl = {https://ui.adsabs.harvard.edu/abs/2020MNRAS.492.6027E}
}

@ARTICLE{Dokkum-2001-PB,
       author = {{van Dokkum}, Pieter G. and {Franx}, Marijn},
        title = "{Morphological Evolution and the Ages of Early-Type Galaxies in Clusters}",
      journal = {\apj},
         year = 2001,
        month = may,
       volume = {553},
       number = {1},
        pages = {90-102},
          doi = {10.1086/320645},
archivePrefix = {arXiv},
       eprint = {astro-ph/0501236},
 primaryClass = {astro-ph},
       adsurl = {https://ui.adsabs.harvard.edu/abs/2001ApJ...553...90V}
}

@ARTICLE{sun-filters,
       author = {{Willmer}, Christopher N.~A.},
        title = "{The Absolute Magnitude of the Sun in Several Filters}",
      journal = {\apjs},
         year = 2018,
        month = jun,
       volume = {236},
       number = {2},
          eid = {47},
        pages = {47},
          doi = {10.3847/1538-4365/aabfdf},
archivePrefix = {arXiv},
       eprint = {1804.07788},
 primaryClass = {astro-ph.SR},
       adsurl = {https://ui.adsabs.harvard.edu/abs/2018ApJS..236...47W}
}

@ARTICLE{Szomoru2012,
       author = {{Szomoru}, Daniel and {Franx}, Marijn and {van Dokkum}, Pieter G.},
        title = "{Sizes and Surface Brightness Profiles of Quiescent Galaxies at z \raisebox{-0.5ex}\textasciitilde 2}",
      journal = {\apj},
         year = 2012,
        month = apr,
       volume = {749},
       number = {2},
          eid = {121},
        pages = {121},
          doi = {10.1088/0004-637X/749/2/121},
archivePrefix = {arXiv},
       eprint = {1111.3361},
 primaryClass = {astro-ph.CO},
       adsurl = {https://ui.adsabs.harvard.edu/abs/2012ApJ...749..121S}
}

@ARTICLE{Trujillo-PSF-2001,
       author = {{Trujillo}, I. and {Aguerri}, J.~A.~L. and {Cepa}, J. and {Guti{\'e}rrez}, C.~M.},
        title = "{The effects of seeing on S{\`e}rsic profiles}",
      journal = {\mnras},
         year = 2001,
        month = feb,
       volume = {321},
       number = {2},
        pages = {269-276},
          doi = {10.1046/j.1365-8711.2001.03987.x},
archivePrefix = {arXiv},
       eprint = {astro-ph/0009097},
 primaryClass = {astro-ph},
       adsurl = {https://ui.adsabs.harvard.edu/abs/2001MNRAS.321..269T}
}

@ARTICLE{Dejong2008,
       author = {{de Jong}, Roelof S.},
        title = "{Point spread function tails and the measurements of diffuse stellar halo light around edge-on disc galaxies}",
      journal = {\mnras},
         year = 2008,
        month = aug,
       volume = {388},
       number = {4},
        pages = {1521-1527},
          doi = {10.1111/j.1365-2966.2008.13505.x},
archivePrefix = {arXiv},
       eprint = {0807.0229},
 primaryClass = {astro-ph},
       adsurl = {https://ui.adsabs.harvard.edu/abs/2008MNRAS.388.1521D}
}

@ARTICLE{Borlaff2017,
       author = {{Borlaff}, Alejandro and {Eliche-Moral}, M. Carmen and {Beckman}, John E. and {Ciambur}, Bogdan C. and {P{\'e}rez-Gonz{\'a}lez}, Pablo G. and {Barro}, Guillermo and {Cava}, Antonio and {Cardiel}, Nicolas},
        title = "{Evolution of the anti-truncated stellar profiles of S0 galaxies since z = 0.6 in the SHARDS survey. I. Sample and methods}",
      journal = {\aap},
         year = 2017,
        month = aug,
       volume = {604},
          eid = {A119},
        pages = {A119},
          doi = {10.1051/0004-6361/201630282},
archivePrefix = {arXiv},
       eprint = {1705.05850},
 primaryClass = {astro-ph.GA},
       adsurl = {https://ui.adsabs.harvard.edu/abs/2017A&A...604A.119B}
}

@ARTICLE{Lange-pivot,
       author = {{Lange}, Rebecca and {Driver}, Simon P. and {Robotham}, Aaron S.~G. and {Kelvin}, Lee S. and {Graham}, Alister W. and {Alpaslan}, Mehmet and {Andrews}, Stephen K. and {Baldry}, Ivan K. and {Bamford}, Steven and {Bland-Hawthorn}, Joss and {Brough}, Sarah and {Cluver}, Michelle E. and {Conselice}, Christopher J. and {Davies}, Luke J.~M. and {Haeussler}, Boris and {Konstantopoulos}, Iraklis S. and {Loveday}, Jon and {Moffett}, Amanda J. and {Norberg}, Peder and {Phillipps}, Steven and {Taylor}, Edward N. and {L{\'o}pez-S{\'a}nchez}, {\'A}ngel R. and {Wilkins}, Stephen M.},
        title = "{Galaxy And Mass Assembly (GAMA): mass-size relations of z < 0.1 galaxies subdivided by S{\'e}rsic index, colour and morphology}",
      journal = {\mnras},
         year = 2015,
        month = mar,
       volume = {447},
       number = {3},
        pages = {2603-2630},
          doi = {10.1093/mnras/stu2467},
archivePrefix = {arXiv},
       eprint = {1411.6355},
 primaryClass = {astro-ph.GA},
       adsurl = {https://ui.adsabs.harvard.edu/abs/2015MNRAS.447.2603L}
}

@ARTICLE{Iodice2017,
       author = {{Iodice}, E. and {Spavone}, M. and {Capaccioli}, M. and {Peletier}, R.~F. and {Richtler}, T. and {Hilker}, M. and {Mieske}, S. and {Limatola}, L. and {Grado}, A. and {Napolitano}, N.~R. and {Cantiello}, M. and {D'Abrusco}, R. and {Paolillo}, M. and {Venhola}, A. and {Lisker}, T. and {Van de Ven}, G. and {Falcon-Barroso}, J. and {Schipani}, P.},
        title = "{The Fornax Deep Survey with VST. II. Fornax A: A Two-phase Assembly Caught in the Act}",
      journal = {\apj},
         year = 2017,
        month = apr,
       volume = {839},
       number = {1},
          eid = {21},
        pages = {21},
          doi = {10.3847/1538-4357/aa6846},
archivePrefix = {arXiv},
       eprint = {1703.07989},
 primaryClass = {astro-ph.GA},
       adsurl = {https://ui.adsabs.harvard.edu/abs/2017ApJ...839...21I}
}

@ARTICLE{sklearn,
       author = {{Pedregosa}, Fabian and {Varoquaux}, Ga{\"e}l and {Gramfort}, Alexandre and {Michel}, Vincent and {Thirion}, Bertrand and {Grisel}, Olivier and {Blondel}, Mathieu and {M{\"u}ller}, Andreas and {Nothman}, Joel and {Louppe}, Gilles and {Prettenhofer}, Peter and {Weiss}, Ron and {Dubourg}, Vincent and {Vanderplas}, Jake and {Passos}, Alexandre and {Cournapeau}, David and {Brucher}, Matthieu and {Perrot}, Matthieu and {Duchesnay}, {\'E}douard},
        title = "{Scikit-learn: Machine Learning in Python}",
      journal = {arXiv e-prints},
         year = 2012,
        month = jan,
          eid = {arXiv:1201.0490},
        pages = {arXiv:1201.0490},
archivePrefix = {arXiv},
       eprint = {1201.0490},
 primaryClass = {cs.LG},
       adsurl = {https://ui.adsabs.harvard.edu/abs/2012arXiv1201.0490P}
}

@ARTICLE{Angelo2024,
       author = {{George}, Angelo and {Damjanov}, Ivana and {Sawicki}, Marcin and {Arnouts}, St{\'e}phane and {Desprez}, Guillaume and {Gwyn}, Stephen and {Picouet}, Vincent and {Birrer}, Simon and {Silverman}, John},
        title = "{Two rest-frame wavelength measurements of galaxy sizes at z < 1: the evolutionary effects of emerging bulges and quenched newcomers}",
      journal = {\mnras},
         year = 2024,
        month = mar,
       volume = {528},
       number = {3},
        pages = {4797-4828},
          doi = {10.1093/mnras/stae154},
archivePrefix = {arXiv},
       eprint = {2401.06842},
 primaryClass = {astro-ph.GA},
       adsurl = {https://ui.adsabs.harvard.edu/abs/2024MNRAS.528.4797G}
}

@ARTICLE{scipy,
       author = {{Virtanen}, Pauli and {Gommers}, Ralf and {Oliphant}, Travis E. and {Haberland}, Matt and {Reddy}, Tyler and {Cournapeau}, David and {Burovski}, Evgeni and {Peterson}, Pearu and {Weckesser}, Warren and {Bright}, Jonathan and {van der Walt}, St{\'e}fan J. and {Brett}, Matthew and {Wilson}, Joshua and {Millman}, K. Jarrod and {Mayorov}, Nikolay and {Nelson}, Andrew R.~J. and {Jones}, Eric and {Kern}, Robert and {Larson}, Eric and {Carey}, C.~J. and {Polat}, {\.I}lhan and {Feng}, Yu and {Moore}, Eric W. and {VanderPlas}, Jake and {Laxalde}, Denis and {Perktold}, Josef and {Cimrman}, Robert and {Henriksen}, Ian and {Quintero}, E.~A. and {Harris}, Charles R. and {Archibald}, Anne M. and {Ribeiro}, Ant{\^o}nio H. and {Pedregosa}, Fabian and {van Mulbregt}, Paul and {SciPy 1. 0 Contributors}},
        title = "{SciPy 1.0: fundamental algorithms for scientific computing in Python}",
      journal = {Nature Methods},
         year = 2020,
        month = feb,
       volume = {17},
        pages = {261-272},
          doi = {10.1038/s41592-019-0686-2},
archivePrefix = {arXiv},
       eprint = {1907.10121},
 primaryClass = {cs.MS},
       adsurl = {https://ui.adsabs.harvard.edu/abs/2020NatMe..17..261V}
}

@ARTICLE{Amorisco2017,
       author = {{Amorisco}, N.~C.},
        title = "{Contributions to the accreted stellar halo: an atlas of stellar deposition}",
      journal = {\mnras},
         year = 2017,
        month = jan,
       volume = {464},
       number = {3},
        pages = {2882-2895},
          doi = {10.1093/mnras/stw2229},
archivePrefix = {arXiv},
       eprint = {1511.08806},
 primaryClass = {astro-ph.GA},
       adsurl = {https://ui.adsabs.harvard.edu/abs/2017MNRAS.464.2882A}
}

@ARTICLE{Whitney2020,
       author = {{Whitney}, A. and {Conselice}, C.~J. and {Duncan}, K. and {Spitler}, L.~R.},
        title = "{Surface Brightness Evolution of Galaxies in the CANDELS GOODS Fields up to z {\ensuremath{\sim}} 6: High-z Galaxies Are Unique or Remain Undetected}",
      journal = {\apj},
         year = 2020,
        month = nov,
       volume = {903},
       number = {1},
          eid = {14},
        pages = {14},
          doi = {10.3847/1538-4357/abb824},
archivePrefix = {arXiv},
       eprint = {2009.07295},
 primaryClass = {astro-ph.GA},
       adsurl = {https://ui.adsabs.harvard.edu/abs/2020ApJ...903...14W}
}

@ARTICLE{Ellison2009_MZmatch,
       author = {{Ellison}, Sara L. and {Simard}, Luc and {Cowan}, Nicolas B. and {Baldry}, Ivan K. and {Patton}, David R. and {McConnachie}, Alan W.},
        title = "{The mass-metallicity relation in galaxy clusters: the relative importance of cluster membership versus local environment}",
      journal = {\mnras},
         year = 2009,
        month = jul,
       volume = {396},
       number = {3},
        pages = {1257-1272},
          doi = {10.1111/j.1365-2966.2009.14817.x},
archivePrefix = {arXiv},
       eprint = {0903.4684},
 primaryClass = {astro-ph.CO},
       adsurl = {https://ui.adsabs.harvard.edu/abs/2009MNRAS.396.1257E}
}

@ARTICLE{Guo2009_MZmatch,
       author = {{Guo}, Yicheng and {McIntosh}, Daniel H. and {Mo}, H.~J. and {Katz}, Neal and {Van Den Bosch}, Frank C. and {Weinberg}, Martin and {Weinmann}, Simone M. and {Pasquali}, Anna and {Yang}, Xiaohu},
        title = "{Structural properties of central galaxies in groups and clusters}",
      journal = {\mnras},
         year = 2009,
        month = sep,
       volume = {398},
       number = {3},
        pages = {1129-1149},
          doi = {10.1111/j.1365-2966.2009.15223.x},
archivePrefix = {arXiv},
       eprint = {0901.1150},
 primaryClass = {astro-ph.CO},
       adsurl = {https://ui.adsabs.harvard.edu/abs/2009MNRAS.398.1129G}
}

@ARTICLE{Bahe2015_MZmatch,
       author = {{Bah{\'e}}, Yannick M. and {McCarthy}, Ian G.},
        title = "{Star formation quenching in simulated group and cluster galaxies: when, how, and why?}",
      journal = {\mnras},
         year = 2015,
        month = feb,
       volume = {447},
       number = {1},
        pages = {969-992},
          doi = {10.1093/mnras/stu2293},
archivePrefix = {arXiv},
       eprint = {1410.8161},
 primaryClass = {astro-ph.GA},
       adsurl = {https://ui.adsabs.harvard.edu/abs/2015MNRAS.447..969B}
}

@ARTICLE{Chen2024_MZmatch,
       author = {{Chen}, Zhaobin and {Gu}, Yizhou and {Zou}, Hu and {Yuan}, Qirong},
        title = "{Galaxy Clusters from the DESI Legacy Imaging Surveys. II. Environmental Effects on the Size─Mass Relation}",
      journal = {\apj},
         year = 2024,
        month = feb,
       volume = {961},
       number = {2},
          eid = {253},
        pages = {253},
          doi = {10.3847/1538-4357/ad15fd},
archivePrefix = {arXiv},
       eprint = {2312.17075},
 primaryClass = {astro-ph.GA},
       adsurl = {https://ui.adsabs.harvard.edu/abs/2024ApJ...961..253C}
}

@ARTICLE{Gnedin2003,
       author = {{Gnedin}, Oleg Y.},
        title = "{Tidal Effects in Clusters of Galaxies}",
      journal = {\apj},
         year = 2003,
        month = jan,
       volume = {582},
       number = {1},
        pages = {141-161},
          doi = {10.1086/344636},
archivePrefix = {arXiv},
       eprint = {astro-ph/0302497},
 primaryClass = {astro-ph},
       adsurl = {https://ui.adsabs.harvard.edu/abs/2003ApJ...582..141G}
}

@ARTICLE{Golden-Marx2025,
       author = {{Golden-Marx}, Jesse B. and {Zhang}, Y. and {Ogando}, R.~L.~C. and {Yanny}, B. and {da Silva Pereira}, M.~E. and {Hilton}, M. and {Aguena}, M. and {Allam}, S. and {Andrade-Oliveira}, F. and {Bacon}, D. and {Brooks}, D. and {Carnero Rosell}, A. and {Carretero}, J. and {Cheng}, T.-Y. and {da Costa}, L.~N. and {De Vicente}, J. and {Desai}, S. and {Doel}, P. and {Everett}, S. and {Ferrero}, I. and {Frieman}, J. and {Garc{\'\i}a-Bellido}, J. and {Gatti}, M. and {Giannini}, G. and {Gruen}, D. and {Gruendl}, R.~A. and {Gutierrez}, G. and {Hinton}, S.~R. and {Hollowood}, D.~L. and {Honscheid}, K. and {James}, D.~J. and {Kuehn}, K. and {Lee}, S. and {Mena-Fern{\'a}ndez}, J. and {Menanteau}, F. and {Miquel}, R. and {Mohr}, J. and {Palmese}, A. and {Pieres}, A. and {Plazas Malag{\'o}n}, A.~A. and {Samuroff}, S. and {Sanchez}, E. and {Schubnell}, M. and {Sevilla-Noarbe}, I. and {Smith}, M. and {Suchyta}, E. and {Tarle}, G. and {Vikram}, V. and {Walker}, A.~R. and {Weaverdyck}, N. and {Wiseman}, P.},
        title = "{The hierarchical growth of bright central galaxies and intracluster light as traced by the magnitude gap}",
      journal = {\mnras},
         year = 2025,
        month = apr,
       volume = {538},
       number = {2},
        pages = {622-638},
          doi = {10.1093/mnras/staf277},
archivePrefix = {arXiv},
       eprint = {2409.02184},
 primaryClass = {astro-ph.GA},
       adsurl = {https://ui.adsabs.harvard.edu/abs/2025MNRAS.538..622G}
}

@ARTICLE{Kravtsov2012_AA_ICM_clusters,
       author = {{Kravtsov}, Andrey V. and {Borgani}, Stefano},
        title = "{Formation of Galaxy Clusters}",
      journal = {\araa},
         year = 2012,
        month = sep,
       volume = {50},
        pages = {353-409},
          doi = {10.1146/annurev-astro-081811-125502},
archivePrefix = {arXiv},
       eprint = {1205.5556},
 primaryClass = {astro-ph.CO},
       adsurl = {https://ui.adsabs.harvard.edu/abs/2012ARA&A..50..353K}
}

@ARTICLE{Golden-Marx2023,
       author = {{Golden-Marx}, Jesse B. and {Zhang}, Y. and {Ogando}, R.~L.~C. and {Allam}, S. and {Tucker}, D.~L. and {Miller}, C.~J. and {Hilton}, M. and {Mutlu-Pakdil}, B. and {Abbott}, T.~M.~C. and {Aguena}, M. and {Alves}, O. and {Andrade-Oliveira}, F. and {Annis}, J. and {Bacon}, D. and {Bertin}, E. and {Bocquet}, S. and {Brooks}, D. and {Burke}, D.~L. and {Carnero Rosell}, A. and {Carrasco Kind}, M. and {Castander}, F.~J. and {Conselice}, C. and {Costanzi}, M. and {da Costa}, L.~N. and {Pereira}, M.~E.~S. and {De Vicente}, J. and {Desai}, S. and {Doel}, P. and {Everett}, S. and {Ferrero}, I. and {Flaugher}, B. and {Frieman}, J. and {Garc{\'\i}a-Bellido}, J. and {Gerdes}, D.~W. and {Gruen}, D. and {Gruendl}, R.~A. and {Gutierrez}, G. and {Hinton}, S.~R. and {Hollowood}, D.~L. and {Honscheid}, K. and {James}, D.~J. and {Kuehn}, K. and {Kuropatkin}, N. and {Lahav}, O. and {Marshall}, J.~L. and {Melchior}, P. and {Mena-Fern{\'a}ndez}, J. and {Miquel}, R. and {Mohr}, J.~J. and {Palmese}, A. and {Paz-Chinch{\'o}n}, F. and {Pieres}, A. and {Plazas Malag{\'o}n}, A.~A. and {Prat}, J. and {Raveri}, M. and {Rodriguez-Monroy}, M. and {Romer}, A.~K. and {Sanchez}, E. and {Scarpine}, V. and {Sevilla-Noarbe}, I. and {Sif{\'o}n}, C. and {Smith}, M. and {Suchyta}, E. and {Swanson}, M.~E.~C. and {Tarle}, G. and {Vincenzi}, M. and {Weaverdyck}, N. and {Yanny}, B. and {DES Collaboration}},
        title = "{Characterizing the intracluster light over the redshift range 0.2 < z < 0.8 in the DES-ACT overlap}",
      journal = {\mnras},
         year = 2023,
        month = may,
       volume = {521},
       number = {1},
        pages = {478-496},
          doi = {10.1093/mnras/stad469},
archivePrefix = {arXiv},
       eprint = {2209.05519},
 primaryClass = {astro-ph.GA},
       adsurl = {https://ui.adsabs.harvard.edu/abs/2023MNRAS.521..478G}
}

@ARTICLE{Pozzetti2010,
       author = {{Pozzetti}, L. and {Bolzonella}, M. and {Zucca}, E. and {Zamorani}, G. and {Lilly}, S. and {Renzini}, A. and {Moresco}, M. and {Mignoli}, M. and {Cassata}, P. and {Tasca}, L. and {Lamareille}, F. and {Maier}, C. and {Meneux}, B. and {Halliday}, C. and {Oesch}, P. and {Vergani}, D. and {Caputi}, K. and {Kova{\v{c}}}, K. and {Cimatti}, A. and {Cucciati}, O. and {Iovino}, A. and {Peng}, Y. and {Carollo}, M. and {Contini}, T. and {Kneib}, J.-P. and {Le F{\'e}vre}, O. and {Mainieri}, V. and {Scodeggio}, M. and {Bardelli}, S. and {Bongiorno}, A. and {Coppa}, G. and {de la Torre}, S. and {de Ravel}, L. and {Franzetti}, P. and {Garilli}, B. and {Kampczyk}, P. and {Knobel}, C. and {Le Borgne}, J.-F. and {Le Brun}, V. and {Pell{\`o}}, R. and {Perez Montero}, E. and {Ricciardelli}, E. and {Silverman}, J.~D. and {Tanaka}, M. and {Tresse}, L. and {Abbas}, U. and {Bottini}, D. and {Cappi}, A. and {Guzzo}, L. and {Koekemoer}, A.~M. and {Leauthaud}, A. and {Maccagni}, D. and {Marinoni}, C. and {McCracken}, H.~J. and {Memeo}, P. and {Porciani}, C. and {Scaramella}, R. and {Scarlata}, C. and {Scoville}, N.},
        title = "{zCOSMOS - 10k-bright spectroscopic sample. The bimodality in the galaxy stellar mass function: exploring its evolution with redshift}",
      journal = {\aap},
         year = 2010,
        month = nov,
       volume = {523},
          eid = {A13},
        pages = {A13},
          doi = {10.1051/0004-6361/200913020},
archivePrefix = {arXiv},
       eprint = {0907.5416},
 primaryClass = {astro-ph.CO},
       adsurl = {https://ui.adsabs.harvard.edu/abs/2010A&A...523A..13P}
}

@ARTICLE{Kouroumpatzakis2023,
       author = {{Kouroumpatzakis}, K. and {Zezas}, A. and {Kyritsis}, E. and {Salim}, S. and {Svoboda}, J.},
        title = "{Star formation rate and stellar mass calibrations based on infrared photometry and their dependence on stellar population age and extinction}",
      journal = {\aap},
         year = 2023,
        month = may,
       volume = {673},
          eid = {A16},
        pages = {A16},
          doi = {10.1051/0004-6361/202346054},
archivePrefix = {arXiv},
       eprint = {2303.10013},
 primaryClass = {astro-ph.GA},
       adsurl = {https://ui.adsabs.harvard.edu/abs/2023A&A...673A..16K}
}

@ARTICLE{Wen2013,
       author = {{Wen}, Xiao-Qing and {Wu}, Hong and {Zhu}, Yi-Nan and {Lam}, Man I. and {Wu}, Chao-Jian and {Wicker}, James and {Zhao}, Yong-Heng},
        title = "{The stellar masses of galaxies from the 3.4 {\ensuremath{\mu}}m band of the WISE All-Sky Survey}",
      journal = {\mnras},
         year = 2013,
        month = aug,
       volume = {433},
       number = {4},
        pages = {2946-2957},
          doi = {10.1093/mnras/stt939},
       adsurl = {https://ui.adsabs.harvard.edu/abs/2013MNRAS.433.2946W}
}

@ARTICLE{Zibetti2009,
       author = {{Zibetti}, Stefano and {Charlot}, St{\'e}phane and {Rix}, Hans-Walter},
        title = "{Resolved stellar mass maps of galaxies - I. Method and implications for global mass estimates}",
      journal = {\mnras},
         year = 2009,
        month = dec,
       volume = {400},
       number = {3},
        pages = {1181-1198},
          doi = {10.1111/j.1365-2966.2009.15528.x},
archivePrefix = {arXiv},
       eprint = {0904.4252},
 primaryClass = {astro-ph.CO},
       adsurl = {https://ui.adsabs.harvard.edu/abs/2009MNRAS.400.1181Z}
}

@ARTICLE{Nantais2016_MZmatch,
       author = {{Nantais}, Julie B. and {van der Burg}, Remco F.~J. and {Lidman}, Chris and {Demarco}, Ricardo and {Noble}, Allison and {Wilson}, Gillian and {Muzzin}, Adam and {Foltz}, Ryan and {DeGroot}, Andrew and {Cooper}, Michael C.},
        title = "{Stellar mass function of cluster galaxies at z \raisebox{-0.5ex}\textasciitilde 1.5: evidence for reduced quenching efficiency at high redshift}",
      journal = {\aap},
         year = 2016,
        month = aug,
       volume = {592},
          eid = {A161},
        pages = {A161},
          doi = {10.1051/0004-6361/201628663},
archivePrefix = {arXiv},
       eprint = {1606.07832},
 primaryClass = {astro-ph.GA},
       adsurl = {https://ui.adsabs.harvard.edu/abs/2016A&A...592A.161N}
}

@ARTICLE{Vaughan2020_MZmatch,
       author = {{Vaughan}, Sam P. and {Tiley}, Alfred L. and {Davies}, Roger L. and {Prichard}, Laura J. and {Croom}, Scott M. and {Bureau}, Martin and {Stott}, John P. and {Bunker}, Andrew and {Cappellari}, Michele and {Ansarinejad}, Behzad and {Jarvis}, Matt J.},
        title = "{K-CLASH: Strangulation and ram pressure stripping in galaxy cluster members at 0.3 < z < 0.6}",
      journal = {\mnras},
         year = 2020,
        month = aug,
       volume = {496},
       number = {3},
        pages = {3841-3861},
          doi = {10.1093/mnras/staa1837},
archivePrefix = {arXiv},
       eprint = {2006.12802},
 primaryClass = {astro-ph.GA},
       adsurl = {https://ui.adsabs.harvard.edu/abs/2020MNRAS.496.3841V}
}

@MISC{new-harrison,
        author = {{Souchereau}, Harrison and {Damjanov}, Ivana and {Sawicki}, Marcin and {Williams}, Devin J.},
        title="{GalPRIME: Automated Quality-Assessed 1-D Light Profile Extraction for Large Galaxy Surveys}",
        year = "{submitted}",
        journal= {\apj},
        url="https://zenodo.org/records/21039867"
}

@TECHREPORT{RUBIN_2025,
       author = {{Vera C. Rubin Observatory Team} and {Acero-Cuellar}, Tatiana and {Acosta}, Emily and {Adair}, Christina L. and {Adari}, Prakruth and {Adelman-McCarthy}, Jennifer K. and {Alexov}, Anastasia and {Allbery}, Russ and {Allsman}, Robyn and {AlSayyad}, Yusra and et al.},
        title = "{\href{https://scixplorer.org/abs/2025rubn.rept...31N}{Data Preview 1}}",
  institution = {NSF-DOE Vera C. Rubin Observatory},
         year = 2025,
          doi = {10.71929/RUBIN/2570536},
       adsurl = {https://scixplorer.org/abs/2025rubn.rept...31N}
}

@INPROCEEDINGS{Schlieder2024_ROMAN,
       author = {{Schlieder}, Joshua E. and {Barclay}, Thomas and {Barnes}, Amethyst and {Bray}, Evan and {Choi}, Ami and {Cromey}, Benjamin and {Delker}, Thomas and {Finch}, Timothy and {Frater}, Eric H. and {Hill}, Robert J. and et al.},
        title = "{Survey science with the Nancy Grace Roman Space Telescope Wide Field Instrument}",
        booktitle = {Proc. SPIE},
        year = 2024,
       volume = {13092},
        month = aug,
          eid = {130920S},
        pages = {130920S},
          doi = {10.1117/12.3020622},
       adsurl = {https://scixplorer.org/abs/2024SPIE13092E..0SS}
}

@MISC{LJ_prep,
        author = {{Chen et al.}},
        year = "{in prep.}",
}

@phdthesis{LJ_PHD,
  author       = {Lingjian Chen},
  title        = {Galaxy evolution in 0.2 < z < 1.5: stellar mass function and environmental effects on satellite galaxies},
  school       = {Saint Mary's University},
  year         = {2025},
  type         = {PhD thesis},
  address      = {Halifax, NS, Canada},
  url          = {https://library2.smu.ca/handle/01/32620}
}

@ARTICLE{Iodice2020-exsitu,
       author = {{Iodice}, Enrichetta and {Spavone}, Marilena and {Cattapan}, Arianna and {Bannikova}, Elena and {Forbes}, Duncan A. and {Rampazzo}, Roberto and {Ciroi}, Stefano and {Corsini}, Enrico Maria and {D'Ago}, Giuseppe and {Oosterloo}, Tom and {Schipani}, Pietro and {Capaccioli}, Massimo},
        title = "{VEGAS: a VST Early-type GAlaxy Survey. V. IC 1459 group: Mass assembly history in low-density environments}",
      journal = {\aap},
         year = 2020,
        month = mar,
       volume = {635},
          eid = {A3},
        pages = {A3},
          doi = {10.1051/0004-6361/201936435},
archivePrefix = {arXiv},
       eprint = {1912.07452},
 primaryClass = {astro-ph.GA},
       adsurl = {https://ui.adsabs.harvard.edu/abs/2020A&A...635A...3I}
}

@ARTICLE{Spavone2020,
       author = {{Spavone}, M. and {Iodice}, E. and {van de Ven}, G. and {Falc{\'o}n-Barroso}, J. and {Raj}, M.~A. and {Hilker}, M. and {Peletier}, R.~P. and {Capaccioli}, M. and {Mieske}, S. and {Venhola}, A. and {Napolitano}, N.~R. and {Cantiello}, M. and {Paolillo}, M. and {Schipani}, P.},
        title = "{The Fornax Deep Survey with VST. VIII. Connecting the accretion history with the cluster density}",
      journal = {\aap},
         year = 2020,
        month = jul,
       volume = {639},
          eid = {A14},
        pages = {A14},
          doi = {10.1051/0004-6361/202038015},
archivePrefix = {arXiv},
       eprint = {2005.00025},
 primaryClass = {astro-ph.GA},
       adsurl = {https://ui.adsabs.harvard.edu/abs/2020A&A...639A..14S}
}

@ARTICLE{Desprez2023,
       author = {{Desprez}, G. and {Picouet}, V. and {Moutard}, T. and {Arnouts}, S. and {Sawicki}, M. and {Coupon}, J. and {Gwyn}, S. and {Chen}, L. and {Huang}, J. and {Golob}, A. and {Furusawa}, H. and {Ikeda}, H. and {Paltani}, S. and {Cheng}, C. and {Hartley}, W. and {Hsieh}, B.~C. and {Ilbert}, O. and {Kauffmann}, O.~B. and {McCracken}, H.~J. and {Shuntov}, M. and {Tanaka}, M. and {Toft}, S. and {Tresse}, L. and {Weaver}, J.~R.},
        title = "{Combining the CLAUDS and HSC-SSP surveys. U + grizy(+YJHK$_{s}$) photometry and photometric redshifts for 18M galaxies in the 20 deg$^{2}$ of the HSC-SSP Deep and ultraDeep fields}",
      journal = {\aap},
         year = 2023,
        month = feb,
       volume = {670},
          eid = {A82},
        pages = {A82},
          doi = {10.1051/0004-6361/202243363},
archivePrefix = {arXiv},
       eprint = {2301.13750},
 primaryClass = {astro-ph.GA},
       adsurl = {https://ui.adsabs.harvard.edu/abs/2023A&A...670A..82D}
}

@ARTICLE{Fabian2012_AA,
       author = {{Fabian}, A.~C.},
        title = "{Observational Evidence of Active Galactic Nuclei Feedback}",
      journal = {\araa},
         year = 2012,
        month = sep,
       volume = {50},
        pages = {455-489},
          doi = {10.1146/annurev-astro-081811-125521},
archivePrefix = {arXiv},
       eprint = {1204.4114},
 primaryClass = {astro-ph.CO},
       adsurl = {https://ui.adsabs.harvard.edu/abs/2012ARA&A..50..455F}
}

@ARTICLE{Driver-cosmic-var,
       author = {{Driver}, Simon P. and {Robotham}, Aaron S.~G.},
        title = "{Quantifying cosmic variance}",
      journal = {\mnras},
         year = 2010,
        month = oct,
       volume = {407},
       number = {4},
        pages = {2131-2140},
          doi = {10.1111/j.1365-2966.2010.17028.x},
archivePrefix = {arXiv},
       eprint = {1005.2538},
 primaryClass = {astro-ph.CO},
       adsurl = {https://ui.adsabs.harvard.edu/abs/2010MNRAS.407.2131D}
}

@INPROCEEDINGS{Trujillo2012,
       author = {{Trujillo}, Ignacio},
        title = "{The size and mass evolution of the massive galaxies over cosmic time}",
    booktitle = {IAU Symposium},
         year = 2013,
       volume = {295},
        month = jul,
        pages = {27-36},
          doi = {10.1017/S1743921313004201},
archivePrefix = {arXiv},
       eprint = {1211.3771},
 primaryClass = {astro-ph.CO},
       adsurl = {https://scixplorer.org/abs/2013IAUS..295...27T}
}

@ARTICLE{Cooper2010,
       author = {{Cooper}, A.~P. and {Cole}, S. and {Frenk}, C.~S. and {White}, S.~D.~M. and {Helly}, J. and {Benson}, A.~J. and {De Lucia}, G. and {Helmi}, A. and {Jenkins}, A. and {Navarro}, J.~F. and {Springel}, V. and {Wang}, J.},
        title = "{Galactic stellar haloes in the CDM model}",
      journal = {\mnras},
         year = 2010,
        month = aug,
       volume = {406},
       number = {2},
        pages = {744-766},
          doi = {10.1111/j.1365-2966.2010.16740.x},
archivePrefix = {arXiv},
       eprint = {0910.3211},
 primaryClass = {astro-ph.GA},
       adsurl = {https://ui.adsabs.harvard.edu/abs/2010MNRAS.406..744C}
}

@ARTICLE{Bell1995-shellstream,
       author = {{Lynden-Bell}, D. and {Lynden-Bell}, R.~M.},
        title = "{Ghostly streams from the formation of the Galaxy's halo}",
      journal = {\mnras},
         year = 1995,
        month = jul,
       volume = {275},
       number = {2},
        pages = {429-442},
          doi = {10.1093/mnras/275.2.429},
       adsurl = {https://ui.adsabs.harvard.edu/abs/1995MNRAS.275..429L}
}

@ARTICLE{Delgado2015-shellstream,
       author = {{Mart{\'\i}nez-Delgado}, David and {D'Onghia}, Elena and {Chonis}, Taylor S. and {Beaton}, Rachael L. and {Teuwen}, Karel and {GaBany}, R. Jay and {Grebel}, Eva K. and {Morales}, Gustavo},
        title = "{A Stellar Tidal Stream Around the Whale Galaxy, NGC 4631}",
      journal = {\aj},
         year = 2015,
        month = oct,
       volume = {150},
       number = {4},
          eid = {116},
        pages = {116},
          doi = {10.1088/0004-6256/150/4/116},
archivePrefix = {arXiv},
       eprint = {1410.6368},
 primaryClass = {astro-ph.GA},
       adsurl = {https://ui.adsabs.harvard.edu/abs/2015AJ....150..116M}
}

@ARTICLE{Delgado2008-shellstream,
       author = {{Mart{\'\i}nez-Delgado}, David and {Pe{\~n}arrubia}, Jorge and {Gabany}, R. Jay and {Trujillo}, Ignacio and {Majewski}, Steven R. and {Pohlen}, M.},
        title = "{The Ghost of a Dwarf Galaxy: Fossils of the Hierarchical Formation of the Nearby Spiral Galaxy NGC 5907}",
      journal = {\apj},
         year = 2008,
        month = dec,
       volume = {689},
       number = {1},
        pages = {184-193},
          doi = {10.1086/592555},
archivePrefix = {arXiv},
       eprint = {0805.1137},
 primaryClass = {astro-ph},
       adsurl = {https://ui.adsabs.harvard.edu/abs/2008ApJ...689..184M}
}

@INPROCEEDINGS{Kormendy1993-bulge,
       author = {{Kormendy}, J.},
        title = "{Kinematics of extragalactic bulges: evidence that some bulges are really disks}",
    booktitle = {Galactic Bulges},
         year = 1993,
       editor = {{Dejonghe}, Herwig and {Habing}, Harm Jan},
       series = {IAU Symposium},
       volume = {153},
        month = jan,
        pages = {209},
       adsurl = {https://ui.adsabs.harvard.edu/abs/1993IAUS..153..209K}
}

@INPROCEEDINGS{Franx2000-passiveEVO,
       author = {{Franx}, M. and {van Dokkum}, P.~G. and {Kelson}, D. and {Illingworth}, G.~D.},
        title = "{Passive Evolution, or the Evolution of the M/L Ratio of Early-type Galaxies to z = 0.83}",
    booktitle = {Dynamics of Galaxies: from the Early Universe to the Present},
         year = 2000,
       editor = {{Combes}, Francoise and {Mamon}, Gary A. and {Charmandaris}, Vassilis},
       series = {ASP Conf. Ser.},
       volume = {197},
        month = jan,
        pages = {231},
       adsurl = {https://scixplorer.org/abs/2000ASPC..197..231F}
}

@ARTICLE{Damjanov2022-pivot-PB,
       author = {{Damjanov}, Ivana and {Sohn}, Jubee and {Geller}, Margaret J. and {Utsumi}, Yousuke and {Dell'Antonio}, Ian},
        title = "{Size and Spectroscopic Evolution of HectoMAP Quiescent Galaxies}",
      journal = {\apj},
         year = 2023,
        month = feb,
       volume = {943},
       number = {2},
          eid = {149},
        pages = {149},
          doi = {10.3847/1538-4357/aca88f},
archivePrefix = {arXiv},
       eprint = {2210.01129},
 primaryClass = {astro-ph.GA},
       adsurl = {https://scixplorer.org/abs/2023ApJ...943..149D}
}

@ARTICLE{Miller2023,
       author = {{Miller}, Tim B. and {van Dokkum}, Pieter and {Mowla}, Lamiya},
        title = "{Color Gradients and Half-mass Radii of Galaxies Out to z = 2 in the CANDELS/3D-HST Fields: Further Evidence for Important Differences in the Evolution of Mass-weighted and Light-weighted Sizes}",
      journal = {\apj},
         year = 2023,
        month = mar,
       volume = {945},
       number = {2},
          eid = {155},
        pages = {155},
          doi = {10.3847/1538-4357/acbc74},
archivePrefix = {arXiv},
       eprint = {2207.05895},
 primaryClass = {astro-ph.GA},
       adsurl = {https://ui.adsabs.harvard.edu/abs/2023ApJ...945..155M}
}

@ARTICLE{Husko2023,
       author = {{Hu{\v{s}}ko}, Filip and {Lacey}, Cedric G. and {Baugh}, Carlton M.},
        title = "{The buildup of galaxies and their spheroids: The contributions of mergers, disc instabilities, and star formation}",
      journal = {\mnras},
         year = 2023,
        month = feb,
       volume = {518},
       number = {4},
        pages = {5323-5339},
          doi = {10.1093/mnras/stac3152},
archivePrefix = {arXiv},
       eprint = {2207.07139},
 primaryClass = {astro-ph.GA},
       adsurl = {https://scixplorer.org/abs/2023MNRAS.518.5323H}
}

@ARTICLE{Boylan-Kolchin-mergers,
       author = {{Boylan-Kolchin}, Michael and {Ma}, Chung-Pei and {Quataert}, Eliot},
        title = "{Dissipationless mergers of elliptical galaxies and the evolution of the fundamental plane}",
      journal = {\mnras},
         year = 2005,
        month = sep,
       volume = {362},
       number = {1},
        pages = {184-196},
          doi = {10.1111/j.1365-2966.2005.09278.x},
archivePrefix = {arXiv},
       eprint = {astro-ph/0502495},
 primaryClass = {astro-ph},
       adsurl = {https://ui.adsabs.harvard.edu/abs/2005MNRAS.362..184B}
}

@ARTICLE{Cannarozzo2023,
       author = {{Cannarozzo}, Carlo and {Leauthaud}, Alexie and {Oyarz{\'u}n}, Grecco A. and {Nipoti}, Carlo and {Diemer}, Benedikt and {Huang}, Song and {Rodriguez-Gomez}, Vicente and {Sonnenfeld}, Alessandro and {Bundy}, Kevin},
        title = "{The contribution of in situ and ex situ star formation in early-type galaxies: MaNGA versus IllustrisTNG}",
      journal = {\mnras},
         year = 2023,
        month = apr,
       volume = {520},
       number = {4},
        pages = {5651-5670},
          doi = {10.1093/mnras/stac3023},
archivePrefix = {arXiv},
       eprint = {2210.08109},
 primaryClass = {astro-ph.GA},
       adsurl = {https://scixplorer.org/abs/2023MNRAS.520.5651C}
}

@ARTICLE{Merritt2020,
       author = {{Merritt}, Allison and {Pillepich}, Annalisa and {van Dokkum}, Pieter and {Nelson}, Dylan and {Hernquist}, Lars and {Marinacci}, Federico and {Vogelsberger}, Mark},
        title = "{A missing outskirts problem? Comparisons between stellar haloes in the Dragonfly Nearby Galaxies Survey and the TNG100 simulation}",
      journal = {\mnras},
         year = 2020,
        month = jul,
       volume = {495},
       number = {4},
        pages = {4570-4604},
          doi = {10.1093/mnras/staa1164},
archivePrefix = {arXiv},
       eprint = {2004.11402},
 primaryClass = {astro-ph.GA},
       adsurl = {https://ui.adsabs.harvard.edu/abs/2020MNRAS.495.4570M}
}

@ARTICLE{Peng2015_strangulation,
       author = {{Peng}, Y. and {Maiolino}, R. and {Cochrane}, R.},
        title = "{Strangulation as the primary mechanism for shutting down star formation in galaxies}",
      journal = {\nat},
         year = 2015,
        month = may,
       volume = {521},
       number = {7551},
        pages = {192-195},
          doi = {10.1038/nature14439},
archivePrefix = {arXiv},
       eprint = {1505.03143},
 primaryClass = {astro-ph.GA},
       adsurl = {https://ui.adsabs.harvard.edu/abs/2015Natur.521..192P}
}

@ARTICLE{Trussler2020,
       author = {{Trussler}, James and {Maiolino}, Roberto and {Maraston}, Claudia and {Peng}, Yingjie and {Thomas}, Daniel and {Goddard}, Daniel and {Lian}, Jianhui},
        title = "{Both starvation and outflows drive galaxy quenching}",
      journal = {\mnras},
         year = 2020,
        month = feb,
       volume = {491},
       number = {4},
        pages = {5406-5434},
          doi = {10.1093/mnras/stz3286},
archivePrefix = {arXiv},
       eprint = {1811.09283},
 primaryClass = {astro-ph.GA},
       adsurl = {https://ui.adsabs.harvard.edu/abs/2020MNRAS.491.5406T}
}

@ARTICLE{Rodriguez2024,
       author = {{Rodr{\'\i}guez-Mart{\'\i}n}, Julio E.},
        title = "{The environment as a driver of galaxy evolution with the miniJPAS survey}",
      journal = {arXiv e-prints},
         year = 2024,
        month = oct,
          eid = {arXiv:2410.09931},
        pages = {arXiv:2410.09931},
          doi = {10.48550/arXiv.2410.09931},
archivePrefix = {arXiv},
       eprint = {2410.09931},
 primaryClass = {astro-ph.GA},
       adsurl = {https://ui.adsabs.harvard.edu/abs/2024arXiv241009931R}
}

@ARTICLE{Blanton2009,
       author = {{Blanton}, Michael R. and {Moustakas}, John},
        title = "{Physical Properties and Environments of Nearby Galaxies}",
      journal = {\araa},
         year = 2009,
        month = sep,
       volume = {47},
       number = {1},
        pages = {159-210},
          doi = {10.1146/annurev-astro-082708-101734},
archivePrefix = {arXiv},
       eprint = {0908.3017},
 primaryClass = {astro-ph.GA},
       adsurl = {https://ui.adsabs.harvard.edu/abs/2009ARA&A..47..159B}
}

@ARTICLE{Contini2021_ICL_AA,
       author = {{Contini}, Emanuele},
        title = "{On the Origin and Evolution of the Intra-Cluster Light: A Brief Review of the Most Recent Developments}",
      journal = {Galaxies},
         year = 2021,
        month = aug,
       volume = {9},
       number = {3},
          eid = {60},
        pages = {60},
          doi = {10.3390/galaxies9030060},
archivePrefix = {arXiv},
       eprint = {2107.04180},
 primaryClass = {astro-ph.GA},
       adsurl = {https://ui.adsabs.harvard.edu/abs/2021Galax...9...60C}
}

@ARTICLE{Afanasiev2023,
       author = {{Afanasiev}, Anton V. and {Mei}, Simona and {Fu}, Hao and {Shankar}, Francesco and {Amodeo}, Stefania and {Stern}, Daniel and {Cooke}, Elizabeth A. and {Gonzalez}, Anthony H. and {Noirot}, Ga{\"e}l and {Rettura}, Alessandro and {Wylezalek}, Dominika and {De Breuck}, Carlos and {Hatch}, Nina A. and {Stanford}, Spencer A. and {Vernet}, Jo{\"e}l},
        title = "{The galaxy mass-size relation in CARLA clusters and proto-clusters at 1.4 < z < 2.8: Larger cluster galaxy sizes}",
      journal = {\aap},
         year = 2023,
        month = feb,
       volume = {670},
          eid = {A95},
        pages = {A95},
          doi = {10.1051/0004-6361/202244634},
archivePrefix = {arXiv},
       eprint = {2212.00031},
 primaryClass = {astro-ph.GA},
       adsurl = {https://ui.adsabs.harvard.edu/abs/2023A&A...670A..95A}
}

@ARTICLE{Figueira2024_cluster_QG_sizes,
       author = {{Figueira}, M. and {Siudek}, M. and {Pollo}, A. and {Krywult}, J. and {Vergani}, D. and {Bolzonella}, M. and {Cucciati}, O. and {Iovino}, A.},
        title = "{The quiescent population at 0.5 {\ensuremath{\leq}} z {\ensuremath{\leq}} 0.9: Environmental impact on the mass-size relation}",
      journal = {\aap},
         year = 2024,
        month = jul,
       volume = {687},
          eid = {A117},
        pages = {A117},
          doi = {10.1051/0004-6361/202347774},
archivePrefix = {arXiv},
       eprint = {2404.14103},
 primaryClass = {astro-ph.GA},
       adsurl = {https://ui.adsabs.harvard.edu/abs/2024A&A...687A.117F}
}

@ARTICLE{Matharu2020_cluster_QG_sizes,
       author = {{Matharu}, J. and {Muzzin}, A. and {Brammer}, G.~B. and {van der Burg}, R.~F.~J. and {Auger}, M.~W. and {Hewett}, P.~C. and {Chan}, J.~C.~C. and {Demarco}, R. and {van Dokkum}, P. and {Marchesini}, D. and {Nelson}, E.~J. and {Noble}, A.~G. and {Wilson}, G.},
        title = "{HST/WFC3 grism observations of z {\ensuremath{\sim}} 1 clusters: evidence for evolution in the mass-size relation of quiescent galaxies from post-starburst galaxies}",
      journal = {\mnras},
         year = 2020,
        month = apr,
       volume = {493},
       number = {4},
        pages = {6011-6032},
          doi = {10.1093/mnras/staa610},
archivePrefix = {arXiv},
       eprint = {1912.05551},
 primaryClass = {astro-ph.GA},
       adsurl = {https://ui.adsabs.harvard.edu/abs/2020MNRAS.493.6011M}
}

@ARTICLE{Hunter-matplotlib,
       author = {{Hunter}, John D.},
        title = "{Matplotlib: A 2D Graphics Environment}",
      journal = {Computing in Science and Engineering},
         year = 2007,
        month = may,
       volume = {9},
       number = {3},
        pages = {90-95},
          doi = {10.1109/MCSE.2007.55},
       adsurl = {https://ui.adsabs.harvard.edu/abs/2007CSE.....9...90H}
}

@ARTICLE{Yoon2024,
       author = {{Yoon}, Yongmin and {Kim}, Jae-Woo and {Ko}, Jongwan},
        title = "{The Most Massive Early-type Galaxies Exhibit Tidal Features More Frequently in Lower-density Environments}",
      journal = {\apj},
         year = 2024,
        month = oct,
       volume = {974},
       number = {2},
          eid = {299},
        pages = {299},
          doi = {10.3847/1538-4357/ad7816},
archivePrefix = {arXiv},
       eprint = {2410.17862},
 primaryClass = {astro-ph.GA},
       adsurl = {https://ui.adsabs.harvard.edu/abs/2024ApJ...974..299Y}
}

@MISC{Bradley2022-photutils,
       author = {{Bradley}, Larry and {Sip{\H{o}}cz}, Brigitta and {Robitaille}, Thomas and {Tollerud}, Erik and {Vin{\'\i}cius}, Z{\'e} and {Deil}, Christoph and {Barbary}, Kyle and {Wilson}, Tom J and {Busko}, Ivo and {Donath}, Axel and {G{\"u}nther}, Hans Moritz and {Cara}, Mihai and {Lim}, P.~L. and {Me{\ss}linger}, Sebastian and {Conseil}, Simon and {Bostroem}, Azalee and {Droettboom}, Michael and {Bray}, E.~M. and {Andersen Bratholm}, Lars and {Barentsen}, Geert and {Craig}, Matt and {Rathi}, Shivangee and {Pascual}, Sergio and {Perren}, Gabriel and {Georgiev}, Iskren Y. and {De Val-Borro}, Miguel and {Kerzendorf}, Wolfgang and {Bach}, Yoonsoo P. and {Quint}, Bruno and {Souchereau}, Harrison},
        title = "{astropy/photutils: 1.5.0}",
         year = 2022,
        month = jul,
          eid = {10.5281/zenodo.6825092},
          doi = {10.5281/zenodo.6825092},
      version = {1.5.0},
    publisher = {Zenodo},
       adsurl = {https://ui.adsabs.harvard.edu/abs/2022zndo...6825092B}
}

@ARTICLE{Daddi2005-sizeevo,
       author = {{Daddi}, E. and {Renzini}, A. and {Pirzkal}, N. and {Cimatti}, A. and {Malhotra}, S. and {Stiavelli}, M. and {Xu}, C. and {Pasquali}, A. and {Rhoads}, J.~E. and {Brusa}, M. and {di Serego Alighieri}, S. and {Ferguson}, H.~C. and {Koekemoer}, A.~M. and {Moustakas}, L.~A. and {Panagia}, N. and {Windhorst}, R.~A.},
        title = "{Passively Evolving Early-Type Galaxies at 1.4 <\raisebox{-0.5ex}\textasciitilde z <\raisebox{-0.5ex}\textasciitilde 2.5 in the Hubble Ultra Deep Field}",
      journal = {\apj},
         year = 2005,
        month = jun,
       volume = {626},
       number = {2},
        pages = {680-697},
          doi = {10.1086/430104},
archivePrefix = {arXiv},
       eprint = {astro-ph/0503102},
 primaryClass = {astro-ph},
       adsurl = {https://ui.adsabs.harvard.edu/abs/2005ApJ...626..680D}
}

@ARTICLE{Kormendy2004,
       author = {{Kormendy}, John and {Kennicutt}, Robert C., Jr.},
        title = "{Secular Evolution and the Formation of Pseudobulges in Disk Galaxies}",
      journal = {\araa},
         year = 2004,
        month = sep,
       volume = {42},
       number = {1},
        pages = {603-683},
          doi = {10.1146/annurev.astro.42.053102.134024},
archivePrefix = {arXiv},
       eprint = {astro-ph/0407343},
 primaryClass = {astro-ph},
       adsurl = {https://ui.adsabs.harvard.edu/abs/2004ARA&A..42..603K}
}
\bibliographystyle{aasjournal}
\end{document}